\documentclass[12pt]{article}
\ifdefined\pdfoutput\pdfoutput=1\fi

\usepackage{reference-template}
\usepackage{hyperref}
\usepackage[nosort]{cite}
\usepackage{mathrsfs}
\usepackage{float}
\usepackage{tikz}
\usepackage{tikz-cd}
\usepackage{braket}
\usepackage{xcolor}
\usetikzlibrary{decorations.markings}

\tikzset{line/.style={line width=0.25mm},
curve/.style={line,smooth,tension=1},
->-/.style={decoration={
  markings,
  mark=at position #1 with {\arrow[>=stealth]{>}}},postaction={decorate}},
-<-/.style={decoration={
  markings,
  mark=at position #1 with {\arrow[>=stealth]{<}}},postaction={decorate}},
}

\allowdisplaybreaks
\begin{document}

\begin{titlepage}
\vspace*{-2.5cm}
\noindent\hfill USTC-ICTS/PCFT-26-102\par
\vspace{\baselineskip}

\begin{center}
\title{Subsystem $\mathbb{Z}_N$ boson--parafermion duality, Arf-type phases, and non-invertible Kramers--Wannier defects in $(2+1)$d}

\author{Jing-Hao Jin$^{1}$, Jin Chen$^{2,3,\dagger}$, Qiang Jia$^{4,\dagger}$}

\address{\small
$^{1}$State Key Laboratory of Surface Physics and Department of Physics,\\
Fudan University, Shanghai 200433, China\\[1mm]
$^{2}$Department of Physics, Xiamen University, Xiamen 361005, China\\[1mm]
$^{3}$Peng Huanwu Center for Fundamental Theory, Hefei, Anhui 230026, China\\[1mm]
$^{4}$Department of Physics, Korea Advanced Institute of Science \& Technology,\\
Daejeon 34141, Korea}

\email{\small jinghaojin520923@gmail.com, zenofox@gmail.com, qjia1993@kaist.ac.kr}
\end{center}
\begingroup
  \renewcommand{\thefootnote}{\ensuremath{\dagger}}
  \footnotetext[2]{\enspace Corresponding author.}
\endgroup

\vfill

\begin{abstract}
We construct a Fradkin--Kadanoff map for $(2+1)$d clock models with $\mathbb Z_N$ row and column symmetries.
The row-wise map $\mathrm{FK}_x$ parafermionizes the row symmetries and leaves the column symmetries bosonic. Exchanging the axes gives $\mathrm{FK}_y$.
On a finite spatial torus, $\mathrm{FK}_x$ preserves the charges and the column twist differences, while neighboring row charges shift the row twist differences. The matched sectors have equal partition functions.
With flat subsystem backgrounds, the parafermionic partition function is a weighted sum of bosonic partition functions. Its phase is a sum of $(1+1)$d phases, one per row, on the holonomies allowed by the global subsystem constraints.
We then study the Kramers--Wannier duality obtained by gauging the row and column subsystem symmetries and derive the fusion rules of its non-invertible operators and defects.
We apply these constructions to plaquette clock and quartic parafermion models and analyze the self-duality of the latter.
At the self-dual point of the plaquette clock model, the lowest charged gap equals the minimum cost of a nonzero twist. If this sector exchange persists in the infrared, a gapped phase with invertible response cannot preserve the subsystem symmetries, Kramers--Wannier duality and site-centered inversion together on a torus with an even side.
In the subsystem symmetry topological field theory, Kramers--Wannier duality changes the symmetry boundary. With the physical boundary fixed, the Fradkin--Kadanoff boundary states reproduce the lattice partition-function relation.
\end{abstract}

\vfill
\end{titlepage}

\tableofcontents
\newpage

\section{Introduction and summary}
\label{sec:intro}

Subsystem symmetries extend the notion of global symmetry~\cite{Gaiotto:2014,Cordova:2022,Schafer-Nameki:2023jdn,Bhardwaj:2023kri} by allowing transformations on selected spatial subsystems, such as individual rows and columns of a square lattice or planes of a cubic lattice. Their generators are tied to this spatial structure, imposing symmetry constraints on local interactions on each subsystem. Early examples arise in models of superconducting arrays and orbital degrees of freedom~\cite{Xu:2004selfduality,Batista:2005}, where the subsystem symmetries constrain the possible patterns of order. Subsystem symmetries can also protect nontrivial gapped quantum phases, known as subsystem symmetry protected topological phases~\cite{You:2018SSPT,Devakul:2018fhz}. These phases preserve the symmetry and cannot be continuously deformed into a trivial symmetric product state while maintaining the symmetry and the bulk gap.
Subsystem SPT phases generalize the symmetry protected topological phases of global symmetries, whose classification and anomalies have been studied for both bosonic and fermionic systems~\cite{Chen:2011pg,Wang:2018vfy,Ren:2023kik,Kapustin:2014gua}. Examples in two spatial dimensions exhibit projective symmetry actions at their boundaries and boundary degeneracies protected by the subsystem symmetries~\cite{You:2018SSPT}. The transition between such a phase and the trivial paramagnet has been studied numerically using strange correlators~\cite{Zhou:2022eig}. Gauging subsystem symmetries connects this phase structure to gauge theories
and lattice dualities. In three spatial dimensions, gauging suitable planar
symmetries can produce fracton phases with immobile excitations and
excitations whose motion is restricted to lines or
planes~\cite{Vijay:2016,Shirley:2019Gauging,Devakul:2019duj,Nandkishore:2019,Pretko:2017vok,Pretko:2020cko}. A continuum realization of $U(1)$
subsystem symmetry is provided by the compact scalar theory describing the
XY-plaquette model in $(2+1)$d, whose subsystem symmetry shifts the scalar field by a sum of functions of the individual spatial coordinates. Gauging this symmetry introduces tensor gauge fields~\cite{Seiberg:2020,Seiberg:2020ZN3d,Gorantla:2020jpy,Gorantla:2021villain}.
In two spatial dimensions, subsystem symmetry also enters familiar lattice
duality constructions. For the plaquette Ising model, a duality exchanges the
plaquette interaction and the transverse field~\cite{Xu:2004selfduality},
while gauging its row and column $\mathbb Z_2$ symmetries exchanges the trivial
paramagnetic and symmetry breaking phases~\cite{Shirley:2019Gauging}.

A related question is how bosonic lattice models with subsystem symmetry
admit fermionic or parafermionic descriptions. Jordan--Wigner and
Fradkin--Kadanoff transformations~\cite{Jordan:1928wi,Fradkin:1980,Fendley:2012vv} provide such descriptions through nonlocal
strings. In $(1+1)$d continuum field theory, the corresponding boson--fermion correspondence goes back to~\cite{Luther:1974,Mattis:1975,Coleman:1975pw,Mandelstam:1975hb} (see also~\cite{Fradkin:2013}). In modern language, fermionizing a theory with a non-anomalous $\mathbb Z_2$ symmetry amounts to summing over $\mathbb Z_2$ background fields weighted by the Arf invariant of the spin structure~\cite{Gaiotto:2017yup,Thorngren:2018bhj,Karch:2019lnn,Ji:2019ugf}, and related bosonization dualities exist in $(2+1)$d continuum theories~\cite{Aharony:2016,Karch:2016sxi}. In more than one spatial dimension, defining these strings requires a choice of site ordering~\cite{Fradkin:1989,Chen:2018}. The exchange phase of two parafermion operators depends on their relative position in this ordering~\cite{Radicevic:2018}. For models with $\mathbb Z_2$ subsystem symmetry, an exact duality between bosonic and fermionic descriptions in $(2+1)$d was constructed using a generalized Jordan--Wigner transformation~\cite{Cao:2022lig}. In terms of torus partition functions, this construction matches the bosonic and fermionic symmetry and twist sectors. In addition, in the presence of background gauge fields, the relation between partition functions involves a subsystem Arf invariant with a foliation structure~\cite{Cao:2022lig}. In one spatial dimension, $\mathbb Z_N$ parafermionization and its dependence
on boundary conditions have been studied on the spacetime
torus~\cite{Yao:2020dqx,Duan:2023ZN}. A systematic framework for lattice
dualities also includes maps between bosonic and parafermionic descriptions
in two spatial dimensions~\cite{Radicevic:2018}. For $N>2$, the parafermion
exchange relations distinguish the phases $\omega=e^{2\pi i/N}$ and
$\omega^{-1}$, depending on the relative order of the
operators~\cite{Yao:2020dqx}. A subsystem construction on a finite torus must
therefore track this ordering when relating interactions across the periodic
boundaries and when matching the twisted boundary conditions of the bosonic and parafermionic descriptions. The distinction is visible in three results. Reversing the order
at the $x$ seam corrects the bulk plaquette formula by $\omega^{-2}$.
On the untwisted neutral sector the normalized subsystem KW operator
squares to a diagonal translation times charge conjugation. In the
quartic model the half-translation requires a factor $\gamma_{1,j}^{-2}$
and produces a quadratic charge phase after a full circuit.

On a finite torus with $\mathbb Z_N$ row and column symmetries, we
construct the row-wise Fradkin--Kadanoff map $\mathrm{FK}_x$ and its
inverse. The row charges shift the row twist differences, while the
column symmetries remain bosonic and their twist differences are fixed.
The column-wise map $\mathrm{FK}_y$ has the same derivation with
$x\leftrightarrow y$ and $L_x\leftrightarrow L_y$. The partition
functions of dual Hamiltonians agree in the matched sectors. Coupling the two descriptions to flat subsystem background gauge fields expresses this correspondence as a finite Fourier transform between their partition functions. Its phase defines the subsystem $\mathbb Z_N$
parafermionization kernel, which reduces at $N=2$ to the subsystem Arf phase
in~\cite{Cao:2022lig}. For the chosen ordering, this kernel factorizes into a
product of $(1+1)$d parafermionization phases, one for each row, with the
background data of different rows linked by the global subsystem constraints. We also study the Kramers--Wannier duality, obtained by gauging the $\mathbb Z_N$ symmetries along both rows and columns, following~\cite{Cao:2023doz,Mana:2024KT,Maity:2025web} (see also~\cite{Aasen:2016dop,Seiberg2024,Shao:2023gho,Chang:2022hud,Chang:2018} for the one-dimensional background). We determine its
action on symmetry and twist sectors and derive the fusion relations of the
corresponding non-invertible operators and defects. Li, Oshikawa and
Yan~\cite{Li:2026BPM} derive fusion rules from bilinear phase maps
for qudit chains. Here the bilinear form involves the two-dimensional
mixed difference, whose row and column zero modes and torus seam
terms determine the sector projectors and fusion phases.
As applications, we
consider the $\mathbb Z_N$ plaquette clock model and a quartic parafermion
model, extending the $N=2$ examples in~\cite{Cao:2022lig}. For the quartic
model, gauging only the row symmetries becomes an invertible transformation
of the parafermion algebra that exchanges the two couplings. We identify the
boundary twists for which the model is self-dual at equal couplings. In the subsystem symmetry topological field theory (SymTFT),
KW changes the symmetry boundary of the foliated $\mathbb Z_N$ gauge
theory. With the physical boundary fixed, the Fradkin--Kadanoff
boundary states reproduce the lattice partition-function relation.

\subsection{Summary of results}
\label{sec:summary}

Our main results are the following.
\begin{enumerate}
\item \textbf{$\mathbb Z_N$ subsystem boson--parafermion duality.}
We construct the Fradkin--Kadanoff map and its inverse on a finite torus,
determining how bosonic symmetry charges and boundary twists specify the
parafermionic sectors. For Hamiltonians related by this map, the partition
functions agree in corresponding sectors. With flat subsystem background
fields, this correspondence becomes a finite Fourier transform. For the
chosen row ordering, its phase factorizes into $(1+1)$d parafermionization
phases, with the background data of different rows linked by global
constraints. At $N=2$, it reduces to the subsystem Arf phase
in~\cite{Cao:2022lig}. For $N>2$, the phase is a quadratic refinement of a
pairing that remains nondegenerate for every $N$, including even and
composite $N$, but it is no longer the Arf invariant of a spin structure
(section~\ref{sec:duality_2d}).

\item \textbf{Subsystem Kramers--Wannier duality.}
We formulate the duality obtained by gauging the $\mathbb Z_N$ row and column
symmetries, following~\cite{Cao:2023doz,Mana:2024KT}. We determine its action on
charge and twist sectors and derive fusion relations for the non-invertible
operators and defects. Applying the duality map and then its adjoint gives
a sum over products of row and column symmetry operators, with phases fixed
by the boundary twists of the dual model. Up to normalization, this sum
projects onto the charge sectors selected by those boundary conditions.
On the same lattice, the square contains charge conjugation and a
diagonal translation. With twists, the translation uses the twisted
extension and the symmetry sum acquires twist-dependent weights and
a boundary phase (section~\ref{sec:KW_symmetry}).

\item \textbf{Lattice models and self-duality.}
We derive the parafermionic image of the plaquette clock Hamiltonian,
including its torus boundary terms. For the quartic parafermion model on
the finite torus, we construct an invertible transformation of the
parafermion operators that preserves their defining relations. It
corresponds to gauging the row $\mathbb Z_N$ symmetries in the bosonic
description, exchanges the two couplings and maps the row charge sector
$u^x_{f,j}$ to $\omega^{t^x_{f,j}}(u^x_{f,j})^{-1}$; for $N>2$ these sectors
generically differ. The transformation requires a reference factor
$\gamma_{1,j}^{-2}$, which is trivial only for $N=2$. Applying it twice
shifts operators that commute with all row symmetry generators by one
lattice spacing along the rows. Applying it $2L_x$ times gives a phase
quadratic in the row charges, which for $N=2$ reduces to the fermion parity
or the identity, depending on the boundary condition. We allow
vertical boundary twists in both types of interaction. Under the duality,
the Hamiltonian retains its form, with the two couplings exchanged and the
vertical boundary twists transformed accordingly. At equal couplings, the
Hamiltonian is self-dual when the two sets of twists are equal and uniform
across columns. Finally, we use the dualities to relate the phases of the bosonic and parafermionic models and to locate their possible transitions at the self-dual points (section~\ref{sec:application}). At the self-dual point of the plaquette clock model, the KW sector exchange
relates the lowest charged gap to the minimum energy cost of a nonzero twist.
Assuming that gauging retains this sector exchange in the infrared,
we test subsystem SPT responses, including weak layers, for
self-duality. If row and column charges respond linearly and
separately to twists, self-duality requires the row response to
square to a translation by one row combined with charge conjugation.
No finite-range linear map can do so on sufficiently large tori.
For an arbitrary response, counting
inversion-fixed charges and twists on tori with an even side gives
a Lieb--Schultz--Mattis-type obstruction to an invertible gapped phase
preserving the subsystem symmetries, KW duality and site-centered
inversion together (section~\ref{sec:phases}).

\item \textbf{SymTFT interpretation.}
In the foliated $\mathbb Z_N$ gauge theory, KW exchanges the Dirichlet
and Neumann symmetry boundaries. The Fradkin--Kadanoff boundary states
on the discrete torus recover the lattice parafermionization kernel
with the physical boundary fixed (section~\ref{sec:SymTFT}).
\end{enumerate}

\subsection{Organization of the paper}

The paper is organized as follows. Section~\ref{sec:duality_1d} reviews the
$(1+1)$d $\mathbb Z_N$ boson--parafermion duality and its description in terms
of symmetry sectors, twists and background fields.
Section~\ref{sec:duality_2d} extends the construction to a finite torus with
subsystem symmetry and derives the partition function relation and the
associated parafermionization kernel. Section~\ref{sec:KW_duality}
constructs the subsystem Kramers--Wannier duality operators and defects
and derives their fusion relations. Section~\ref{sec:application} derives
the parafermionic descriptions of the plaquette clock model and full
subsystem Kramers--Wannier duality. It then studies the quartic model and
its duality under gauging the row symmetries, including the transformation
of boundary twists, and discusses the consequences of the dualities for the
phase diagrams. Section~\ref{sec:SymTFT} describes Kramers--Wannier
duality and the Fradkin--Kadanoff boundary states in the subsystem
SymTFT. Appendix~\ref{app:fourier} derives the sector--background Fourier
transform, and Appendix~\ref{app:twisted_kw_square} derives the phase
in the twisted KW square.

\section{Warm-up: \texorpdfstring{$\mathbb{Z}_N$}{ZN} boson--parafermion duality in \texorpdfstring{$(1+1)$d}{(1+1)d}}
\label{sec:duality_1d}

We first review the boson--parafermion duality of a $(1+1)$d $\mathbb{Z}_N$ clock chain~\cite{Fradkin:1980,Fendley:2012vv,Yao:2020dqx,Duan:2023ZN}. The material is standard. We present it mainly to fix the conventions for the Weyl algebra, the parafermion operators, the twist labels and the background-field Fourier transform used in the rest of the paper. The ingredients that change in the subsystem setting are collected in section~\ref{subsec:1d_to_2d}.

\subsection{Clock chain and parafermions}
\label{subsec:1d_bosonic}
\label{subsec:1d_parafermion}

Consider a chain of $L$ sites. Each site carries an $N$-dimensional Hilbert space with basis $\{|s\rangle_i\}$, $s\in\mathbb{Z}_N$, and the clock operators obey
\begin{equation}\label{eq:1d_weyl}
    X_iZ_i=\omega^{-1}Z_iX_i\,,\qquad X_i^N=Z_i^N=1\,,\qquad X_i|s\rangle_i=|s+1\rangle_i\,,\qquad Z_i|s\rangle_i=\omega^{s}|s\rangle_i\,,
\end{equation}
with $\omega=e^{2\pi i/N}$. Operators on different sites commute. The global $\mathbb{Z}_N$ symmetry is generated by $U=\prod_{i=1}^{L}X_i$, with $UZ_iU^{-1}=\omega^{-1}Z_i$. A twisted boundary condition $|s\rangle_{i+L}=|s-t\rangle_i$ with $t\in\mathbb{Z}_N$ gives $Z_{i+L}=\omega^{t}Z_i$ and $X_{i+L}=X_i$, and the clock chain reads
\begin{equation}\label{eq:1d_H_bos}
    H_{\mathrm{bos}}=-\sum_{i=1}^{L-1}\left(J\,Z_iZ_{i+1}^\dagger+\text{h.c.}\right)-\left(J\,\omega^{-t}Z_LZ_1^\dagger+\text{h.c.}\right)-\sum_{i=1}^{L}\left(f\,X_i+\text{h.c.}\right).
\end{equation}
The couplings $J$ and $f$ may be complex, which includes chiral clock chains. For $N=2$ this is the transverse-field Ising chain, and for $N=3$ with $J,f>0$ it is the three-state Potts chain. The construction below applies to any Hamiltonian built from local symmetric operators. For each $t$, the Hilbert space splits into $N$ charge sectors labeled by the eigenvalue $u\in\mu_N:=\{1,\omega,\dots,\omega^{N-1}\}$ of $U$, and we write $Z_{\mathrm{bos}}[u,t]:=\operatorname{Tr}_{\mathcal{H}_t}[P_u\,e^{-\beta H_{\mathrm{bos}}}]$ with $P_u=\frac{1}{N}\sum_{W=0}^{N-1}(u^{-1}U)^W$.

The dual theory is a chain of $\mathbb Z_N$ Fock parafermions~\cite{Cobanera:2013pua}. Each site carries occupation states $|n\rangle_i$, $n\in\mathbb{Z}_N$, and Fock operators $c_i^\dagger$ and $c_i$ that raise and lower $n$, with $c_i^N=(c_i^\dagger)^N=0$, and para-commute with the operators on other sites. The unitary parafermion operators
\begin{equation}\label{eq:1d_gamma_def}
 \gamma_i=c_i^\dagger+c_i^{N-1}\,,\qquad
 \gamma'_i=\omega^{\frac{N-1}{2}}\big(c_i^\dagger+c_i^{N-1}\big)\omega^{-\hat n_i}\,,
\end{equation}
with the branch $\omega^{m/2}:=e^{\pi im/N}$ for integer $m$, act on a single site as $\gamma_i|n\rangle_i=|n+1\rangle_i$ and $\gamma'_i|n\rangle_i=\omega^{\frac{N-1}{2}-n}|n+1\rangle_i$, with $n$ taken mod $N$. They satisfy $\gamma_i^N=(\gamma'_i)^N=1$ and
\begin{equation}\label{eq:1d_gamma_relations}
\begin{gathered}
 \gamma_i\gamma'_i=\omega\,\gamma'_i\gamma_i\,,\\
 \gamma_i\gamma_j=\omega\,\gamma_j\gamma_i\,,\quad
 \gamma'_i\gamma'_j=\omega\,\gamma'_j\gamma'_i\,,\quad
 \gamma_i\gamma'_j=\omega\,\gamma'_j\gamma_i\,,\quad
 \gamma'_i\gamma_j=\omega\,\gamma_j\gamma'_i\,,\qquad(i<j)\,.
\end{gathered}
\end{equation}
The on-site parity and the global $\mathbb Z_N^F$ parity are $p_i:=\omega^{-\hat n_i}=\omega^{\frac{1-N}{2}}\gamma_i^\dagger\gamma'_i$ and $Q_f:=\prod_{i}p_i$. For $N=2$, $\gamma_i$ and $\gamma'_i$ are the two Majorana operators at site $i$ and $Q_f$ is the fermion parity. The many-body Fock basis for a general site ordering is written out in section~\ref{sec:parafermion_system}.

\subsection{Fradkin--Kadanoff transformation}
\label{subsec:1d_FK}

The Fradkin--Kadanoff transformation~\cite{Fradkin:1980} realizes the parafermion algebra on the clock Hilbert space. It attaches to the clock operators at site $i$ the string of all shift operators to its left (see Figure~\ref{Fig_1d_tail}):
\begin{equation}\label{eq:1d_FK}
    \gamma_i\equiv\left(\prod_{k=1}^{i-1}X_k\right)Z_i\,,\qquad
    \gamma'_i\equiv\omega^{(N-1)/2}\left(\prod_{k=1}^{i-1}X_k\right)Z_iX_i\,.
\end{equation}
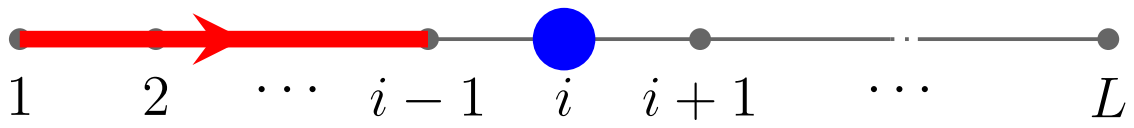
\begin{figure}[!h]
\centering
\begin{tikzpicture}[scale=0.9, transform shape]
    \draw[line, draw=black!60] (0,0) -- (2.4,0);
    \draw[line, draw=black!60, dotted] (2.4,0) -- (2.6,0);
    \draw[line, draw=black!60] (2.6,0) -- (6.4,0);
    \draw[line, draw=black!60, dotted] (6.4,0) -- (6.6,0);
    \draw[line, draw=black!60] (6.6,0) -- (8,0);
    \foreach \x/\lab in {0/1, 1/2, 3/{i-1}, 4/i, 5/{i+1}, 8/L} {
        \fill[black!60] (\x,0) circle[radius=0.8mm];
        \node[below=4pt] at (\x,0) {$\lab$};
    }
    \node[below=4pt] at (2,0) {$\cdots$};
    \node[below=4pt] at (6.5,0) {$\cdots$};
    \draw[red, line width=1.1mm, ->-=0.55] (0,0) -- (3,0);
    \fill[blue] (4,0) circle[radius=2.3mm];
\end{tikzpicture}
\caption{The Fradkin--Kadanoff string in one dimension. The parafermion operators at site $i$ (blue) carry the string $\prod_{k<i}X_k$ (red) of all shift operators to their left. Each row of the left diagram in Figure~\ref{Fig_Tails} contains a copy of this string.}
\label{Fig_1d_tail}
\end{figure}
These operators obey the relations~\eqref{eq:1d_gamma_relations}. Local symmetric operators map to local parafermion bilinears,
\begin{equation}\label{eq:1d_dictionary}
    X_i=\omega^{(1-N)/2}\gamma_i^\dagger\gamma'_i=\omega^{-\hat n_i}\,,\qquad
    Z_iZ_{i+1}^\dagger=\omega^{(1-N)/2}\gamma'_i\gamma_{i+1}^\dagger\,,\qquad (i=1,\dots,L-1)\,,
\end{equation}
whereas the charged operator $Z_i$ becomes nonlocal. The symmetry generator $U$ becomes the parity $Q_f$, under which $\gamma_i$ and $\gamma'_i$ carry charge $-1$. Attaching the strings to the right gives the reflected construction.

\subsection{Boundary conditions and the symmetry--twist sector map}
\label{subsec:1d_sector_map}

When a parafermion operator is translated once around the chain, its string produces the symmetry generator, $\gamma_{i+L}=\omega^{t}\,U\gamma_i$. Since $U\gamma_i=\omega^{-1}\gamma_iU$, on the source sector of charge $u$ this gives
\begin{equation}\label{eq:1d_mapped_bc}
    \gamma_{i+L}P_u=\omega^{t-1}u\,\gamma_iP_u\,,\qquad
    \gamma'_{i+L}P_u=\omega^{t-1}u\,\gamma'_iP_u\,.
\end{equation}
A parafermionic twisted boundary condition with label $t_f\in\mathbb{Z}_N$, $|n\rangle_{i+L}=\omega^{n(t_f-1)}|n\rangle_i$, is equivalent to
\begin{equation}\label{eq:1d_parafermion_bc}
    \gamma_{i+L}=\omega^{t_f-1}\gamma_i\,,\qquad \gamma'_{i+L}=\omega^{t_f-1}\gamma'_i\,.
\end{equation}
For $N=2$, $t_f=0$ and $t_f=1$ are the antiperiodic (NS) and periodic (R) boundary conditions. Comparing eqs.~\eqref{eq:1d_mapped_bc} and~\eqref{eq:1d_parafermion_bc} gives the symmetry--twist sector map
\begin{equation}\label{eq:1d_sector_map}
    \operatorname{FK}:\qquad u_f=u\,,\qquad \omega^{t_f}=u\,\omega^{t}\,,
\end{equation}
where $u_f$ is the eigenvalue of $Q_f$. For $N=2$ and the periodic spin chain ($t=0$), this is the familiar statement that the charge-even sector maps to NS and the charge-odd sector to R fermions.

The boundary bond requires care. A direct computation gives
\begin{equation}\label{eq:1d_seam}
    Z_LZ_{L+1}^\dagger=\omega^{-t}Z_LZ_1^\dagger
    =\omega^{(1-N)/2}\,\omega^{-t-1}\,Q_f^{-1}\,\gamma'_L\gamma_1^\dagger\,,
    \qquad
    Z_LZ_{L+1}^\dagger P_u=\omega^{(1-N)/2}\,\omega^{-t_f-1}\,\gamma'_L\gamma_1^\dagger P_u\,,
\end{equation}
where $Q_f$ commutes with the neutral bilinear $\gamma'_L\gamma_1^\dagger$ and the last line uses eq.~\eqref{eq:1d_sector_map}. Inserting the boundary condition~\eqref{eq:1d_parafermion_bc} into the bulk identity~\eqref{eq:1d_dictionary} at $i=L$ would instead give the coefficient $\omega^{1-t_f}$, which differs by $\omega^{2}$. One factor $\omega^{-1}$ is missed because the string of $\gamma'_L$ contains $X_1$, which does not commute with $Z_{L+1}\propto Z_1$. The other is missed because $t_f$ depends on the charge sector: $\gamma_{L+1}^\dagger P_u=(P_u\gamma_{L+1})^\dagger$ involves $\gamma_{L+1}$ acting on the sector $u\omega$, whose label is $t_f+1$. The product $\omega^{2}$ of the two factors is invisible for $N=2$. The matched parafermionic Hamiltonian $H_{\mathrm{fer}}:=\operatorname{FK}(H_{\mathrm{bos}})$ on the parity sector $u_f$ is therefore
\begin{equation}\label{eq:1d_H_fer}
    H_{\mathrm{fer}}=-\sum_{i=1}^{L-1}\left(J\,\omega^{\frac{1-N}{2}}\gamma'_i\gamma_{i+1}^\dagger+\text{h.c.}\right)
    -\left(J\,\omega^{\frac{1-N}{2}}\,\omega^{-t_f-1}\gamma'_L\gamma_1^\dagger+\text{h.c.}\right)
    -\sum_{i=1}^{L}\left(f\,\omega^{\frac{1-N}{2}}\gamma_i^\dagger\gamma'_i+\text{h.c.}\right)\,,
\end{equation}
which is the $\mathbb{Z}_N$ parafermion chain of~\cite{Fendley:2012vv} and reduces to the Kitaev--Majorana chain for $N=2$. It depends on the bosonic data $(u,t)$ only through $t_f$, and the sector-resolved partition functions obey
\begin{equation}\label{eq:1d_Z_sector}
    Z_{\mathrm{bos}}[u,t]=Z_{\mathrm{fer}}[u_f,t_f]\,,\qquad
    Z_{\mathrm{fer}}[u_f,t_f]:=\operatorname{Tr}_{\mathcal{H}_{t_f}}\left[\Pi_{f,u_f}\,e^{-\beta H_{\mathrm{fer}}}\right]\,,
\end{equation}
for any finite chain length $L$, with $\Pi_{f,u_f}$ the projector onto $Q_f=u_f$.

\subsection{Background fields and the \texorpdfstring{$(1+1)$d}{(1+1)d} Arf-type phase}
\label{subsec:1d_arf}

On a periodic $T\times L$ Euclidean lattice, a flat $\mathbb{Z}_N$ background field $B$ for the symmetry $U$ is determined up to gauge transformations by its holonomies $W^B_t$ and $W^B_x$ around the two cycles. Gauge-fixing the spatial holonomy to the boundary link reproduces eq.~\eqref{eq:1d_H_bos} with $t=W^B_x$, while the temporal holonomy inserts $U^{W^B_t}$ into the trace. The projector $P_u$ then implements the finite Fourier transform
\begin{equation}\label{eq:1d_fourier}
    Z_{\mathrm{bos}}(B):=\operatorname{Tr}_{\mathcal{H}_t}\left[U^{W^B_t}e^{-\beta H_{\mathrm{bos}}}\right]=\sum_{u\in\mu_N}u^{W^B_t}\,Z_{\mathrm{bos}}[u,t]\,,\qquad t=W^B_x\,.
\end{equation}
The parafermionic theory is coupled in the same way to a background $A$ for the $\mathbb{Z}_N^F$ parity, with $Z_{\mathrm{fer}}(A):=\operatorname{Tr}_{\mathcal{H}_{t_f}}[Q_f^{W^A_t}e^{-\beta H_{\mathrm{fer}}}]$ and $t_f=W^A_x$. Combining the two Fourier relations with the sector identity~\eqref{eq:1d_Z_sector} and labeling the bosonic twist by $W^b_x:=W^A_x-\log_\omega u$ gives
\begin{equation}\label{eq:1d_duality}
    Z_{\mathrm{fer}}(A)=\frac{1}{N}\sum_{b\in\mathbb{Z}_N\times\mathbb{Z}_N}\omega^{\operatorname{Arf}_L(A-b)}\,Z_{\mathrm{bos}}(b)\,,\qquad
    Z_{\mathrm{bos}}(b)=\frac{1}{N}\sum_{A\in\mathbb{Z}_N\times\mathbb{Z}_N}\omega^{-\operatorname{Arf}_L(A-b)}\,Z_{\mathrm{fer}}(A)\,,
\end{equation}
where $b=(W^b_x,W^b_t)$ runs over all $N^2$ flat bosonic backgrounds and the $(1+1)$d $\mathbb{Z}_N$ Arf-type phase is
\begin{equation}\label{eq:1d_arf_def}
    \operatorname{Arf}_L(C):=W^C_x\,W^C_t\pmod N\,.
\end{equation}
The second relation in eq.~\eqref{eq:1d_duality} follows from the first by character orthogonality. The function $\mathcal Q_1(x,\tau)=x\tau$ on $\mathsf V_1:=\mathbb{Z}_N\oplus\mathbb{Z}_N$ is a quadratic refinement of the hyperbolic form, which is nondegenerate for every $N$, including even and composite $N$; this makes the transform invertible. For $N=2$, $(-1)^{W_xW_t}$ equals $-1$ only for the RR background, so the kernel is the Arf invariant of the spin structure and eq.~\eqref{eq:1d_duality} is the standard bosonization--fermionization formula. For $N>2$, $\operatorname{Arf}_L$ is not the Arf invariant of a spin structure, and we call it an Arf-type phase. Unlike in the subsystem case, the sum is unconstrained, the normalization is $1/N$, and the kernel does not depend on $L$.

Equation~\eqref{eq:1d_duality} coincides with the torus parafermionization formulas of refs.~\cite{Yao:2020dqx,Duan:2023ZN}, with the following dictionaries. Reference~\cite{Yao:2020dqx} uses the same Fradkin--Kadanoff string~\eqref{eq:1d_FK} (with $\sigma_j\leftrightarrow Z_j$ and $\tau_j\leftrightarrow X_j$), the same $\omega=e^{2\pi i/N}$ and the same parity $Q_f$. It writes
\begin{equation*}
    Z_{s_1,s_2}=\frac{1}{N}\sum_{a_1,a_2\in\mathbb Z_N}\omega^{(1+s_1-a_1)(1+s_2-a_2)}\,Z_{a_1,a_2}\,,
\end{equation*}
where $Z_{a_1,a_2}=\operatorname{Tr}[U^{a_2}e^{-\beta H_{\mathrm{bos}}}]$ in the sector with bosonic twist $t=a_1$, and $Z_{s_1,s_2}=\operatorname{Tr}[Q_f^{1+s_2}e^{-\beta H_{\mathrm{fer}}}]$. Its Hamiltonian identity $H_{\mathrm f}(s_1)|_{Q_f=\omega^q}=H_{\mathrm b}(1+s_1-q)$ is the sector map~\eqref{eq:1d_sector_map} with $t_f=1+s_1$. Hence
\begin{equation*}
    (W^A_x,W^A_t)=(1+s_1,\,1+s_2)\,,\qquad (W^b_x,W^b_t)=(a_1,a_2)\,,
\end{equation*}
and $\omega^{\operatorname{Arf}_L(A-b)}$ equals their kernel term by term. The shift by one is the offset $t_f-1$ in the parafermionic boundary condition~\eqref{eq:1d_parafermion_bc}. With it, $s_1=s_2=-1$ is the NS--NS structure for $N=2$, which is our $A=0$. Reference~\cite{Duan:2023ZN} writes $Z_{\mathrm{PF}}[s;k]=\frac1N\sum_{a}\omega^{k\operatorname{Arf}_N(s+a)}Z_{\mathrm B}[a]$, with $\operatorname{Arf}_N(s)=s_1s_2$ and $\gcd(k,N)=1$. For $k=1$ this is eq.~\eqref{eq:1d_duality} with $s=-A$ and $a=b$, since $\operatorname{Arf}_L(-C)=\operatorname{Arf}_L(C)$; for $N=2$, $s=0$ and $s=1$ are again NS and R. The other values of $k$ replace $\omega$ by the primitive root $\omega^k$ in the kernel. In the SymTFT of section~\ref{sec:symtft_FK}, they correspond to the Fradkin--Kadanoff boundaries $|\mathbf s\rangle_{x,k'}$ with $k'=k^{-1}\bmod N$, whose amplitudes carry $\omega^{k'^{-1}}$ in place of $\omega$.

\section{Boson--parafermion duality with \texorpdfstring{$\mathbb{Z}_N$}{ZN} subsystem symmetry in \texorpdfstring{$(2+1)$d}{(2+1)d}}
\label{sec:duality_2d}

In this section, we first introduce the two-dimensional lattice system with $\mathbb{Z}_N$ subsystem symmetry and construct the corresponding generalized Fradkin--Kadanoff transformation. We then couple the system to background gauge fields and consider the background-coupled partition functions. Finally, we express the boson--parafermion duality in terms of these backgrounds and identify the associated subsystem $\mathbb{Z}_N$ Arf-type phase.

\subsection{Exact duality from the generalized Fradkin--Kadanoff map}
\label{sec.1}

\subsubsection{Bosonic system}

Consider an $L_x\times L_y$ square lattice $\Lambda$ with sites labeled by $(i,j)$, where $i=1,\dots,L_x$ and $j=1,\dots,L_y$. Each site carries an $N$-dimensional Hilbert space $\mathcal{H}_{i,j}$ with basis $\{|s_{i,j}\rangle\}$, where $s_{i,j}=0,1,\dots,N-1$ is $\mathbb{Z}_N$-valued so that $s_{i,j}+N\sim s_{i,j}$. The generalized Pauli operators $X_{i,j}$ and $Z_{i,j}$ act on $\mathcal{H}_{i,j}$ and satisfy the $\mathbb{Z}_N$ Weyl algebra
\begin{equation}
    X_{i,j}Z_{i,j}=\omega^{-1}Z_{i,j}X_{i,j}, \qquad X_{i,j}^N=Z_{i,j}^N=1\,,
\end{equation}
where $\omega=\exp(2\pi i/N)$ is a primitive $N$th root of unity. In the basis $\{|s_{i,j}\rangle\}$, they are represented by the $N\times N$ matrices embedded in the full tensor-product Hilbert space
\begin{equation}
X_{i,j} = \cdots \otimes \mathbf{1} \otimes \begin{pmatrix}
0 & 0 & 0 & \cdots & 1 \\
1 & 0 & 0 & \cdots & 0 \\
0 & 1 & 0 & \cdots & 0 \\
\vdots & \vdots & \ddots & \vdots & \vdots \\
0 & 0 & \cdots & 1 & 0
\end{pmatrix} \otimes \mathbf{1} \otimes \cdots, \quad
Z_{i,j} = \cdots \otimes \mathbf{1} \otimes \begin{pmatrix}
1 & 0 & \cdots & 0 \\
0 & \omega & \cdots & 0 \\
\vdots & \vdots & \ddots & \vdots \\
0 & 0 & \cdots & \omega^{N-1}
\end{pmatrix} \otimes \mathbf{1} \otimes \cdots\,,
\end{equation}
and their action on the basis are
\begin{equation}
    X_{i,j}|s\rangle_{i,j}=|s+1\rangle_{i,j}, \qquad Z_{i,j}|s\rangle_{i,j}=\omega^{s}|s\rangle_{i,j}\,,
\label{eq:ZN_operators}
\end{equation}
with $|s+N\rangle_{i,j} = |s\rangle_{i,j}$. Both $X$ and $Z$ are unitary with $X^\dagger=X^{-1}$ and $Z^\dagger=Z^{-1}$, but are not Hermitian for $N>2$.

We impose twisted boundary conditions parameterized by additive labels $t_j^x,t_i^y,t^{xy}\in\mathbb Z_N$, which satisfy
\begin{equation}\label{eq:bosonic_twisted_bc}
    |s\rangle_{i+L_x,j} = |s-t_j^x\rangle_{i,j}, \quad |s\rangle_{i,j+L_y} = |s-t_i^y \rangle_{i,j}, \quad |s\rangle_{i+L_x,j+L_y} = |s-t^{xy}-t_j^x-t_i^y\rangle_{i,j}\,,
\end{equation}
where the corner twist $t^{xy}$ is the common monodromy of the row- and column-dependent twists
\begin{equation}\label{eq:bosonic_twist_cocycle}
    t_{j+L_y}^x=t_j^x+t^{xy},\qquad
    t_{i+L_x}^y=t_i^y+t^{xy}\,,
\end{equation}
and is required for consistency in $(2+1)$d subsystem-symmetric models. Indeed, translating first by $L_x$ and then by $L_y$ gives $t_j^x+t_{i+L_x}^y$, whereas the opposite order gives $t_i^y+t_{j+L_y}^x$. Equation~\eqref{eq:bosonic_twist_cocycle} makes the two paths equal and reproduces the corner condition in eq.~\eqref{eq:bosonic_twisted_bc}. The operator boundary relations follow from the state identifications in eq.~\eqref{eq:bosonic_twisted_bc} and the operator action in eq.~\eqref{eq:ZN_operators}. For example, the $x$-cycle identification gives
\begin{equation*}
  Z_{i+L_x,j}|s\rangle_{i+L_x,j}
  =\omega^{s}|s-t^x_j\rangle_{i,j}\,,
  \qquad
  X_{i+L_x,j}|s\rangle_{i+L_x,j}
  =|s-t_j^x+1\rangle_{i,j}\,.
\end{equation*}
After identifying the translated basis with the original basis, these equations give $Z_{i+L_x,j}=\omega^{t_j^x}Z_{i,j}$ and $X_{i+L_x,j}=X_{i,j}$. Applying the same argument to the $y$ cycle and to the combined translation gives
\begin{align}
    Z_{i+L_x, j} &= \omega^{t_j^x} Z_{i,j}, & Z_{i, j+L_y} &= \omega^{t_i^y} Z_{i,j}, \nonumber \\
    Z_{i+L_x, j+L_y} &= \omega^{t^{xy}+t_j^x+t_i^y} Z_{i,j}, & X_{i+L_x, j} &= X_{i, j+L_y} = X_{i,j}.
\end{align}

The generators for the $\mathbb{Z}_N$ subsystem global symmetry along the rows and columns are
\begin{equation}
    U_j^x = \prod_{i=1}^{L_x} X_{i,j}, \quad U_i^y = \prod_{j=1}^{L_y} X_{i,j}\,,
\end{equation}
and they are not independent due to the constraint~\cite{Cao:2022lig}
\begin{equation}\label{eq.2a}
    \prod_{j=1}^{L_y} U_j^x = \prod_{i=1}^{L_x} U_i^y\,.
\end{equation}
Thus, there are $L_x+L_y-1$ independent symmetry generators, and the Hilbert space decomposes into $N^{L_x+L_y-1}$ symmetry sectors, distinguished by their $\mathbb{Z}_N$ charges under the $L_x+L_y-1$ symmetries. This number matches the number of physically distinguishable twist sectors once the subsystem-symmetry invariance of the Hamiltonian is taken into account, as we will see below.

The raw data $\{t_j^x,t_i^y,t^{xy}\}$ have $N^{L_x+L_y+1}$ possible values, but a subsystem-symmetric Hamiltonian is insensitive to the two independent constant shifts $t_j^x\mapsto t_j^x+a$ and $t_i^y\mapsto t_i^y+b$~\cite{Cao:2022lig}. Equivalently, it depends only on the gauge-invariant twist differences
\begin{equation}\label{eq:bosonic_twist_gradients}
\mathfrak t_{j+\frac{1}{2}}^x:=t_{j+1}^x-t_j^x,\qquad
\mathfrak t_{i+\frac{1}{2}}^y:=t_{i+1}^y-t_i^y.
\end{equation}
The half-integer labels locate these differences between adjacent rows or columns of the original lattice. They obey
\begin{equation}\label{eq:bosonic_twist_sum}
    \sum_{j=1}^{L_y}\mathfrak t_{j+\frac{1}{2}}^x
    =\sum_{i=1}^{L_x}\mathfrak t_{i+\frac{1}{2}}^y
    =t^{xy}\pmod N.
\end{equation}
Therefore only $L_x+L_y-1$ gauge invariant twist variables are independent, and they also generate $N^{L_x+L_y-1}$ physically distinguishable twist sectors.

This reduction can also be seen directly from a boundary plaquette. In a $(2+1)$d subsystem-symmetric system, the minimal invariant coupling is a plaquette rather than a nearest-neighbor bond. For example, a plaquette crossing the boundary at $i=L_x$ is
$Z_{L_x,j}Z_{L_x+1,j}^\dagger Z_{L_x,j+1}^\dagger Z_{L_x+1,j+1}$. Using $Z_{L_x+1,j}=\omega^{t_j^x}Z_{1,j}$ and $Z_{L_x+1,j}^\dagger=\omega^{-t_j^x}Z_{1,j}^\dagger$ it becomes
\begin{equation}
    \omega^{\,t_{j+1}^x - t_j^x} \left( Z_{L_x,j}Z_{1,j}^\dagger Z_{L_x,j+1}^\dagger Z_{1,j+1} \right).
\end{equation}
Thus the boundary coupling depends only on $\mathfrak t_{j+\frac{1}{2}}^x$, and the analogous plaquette in the other direction depends only on $\mathfrak t_{i+\frac{1}{2}}^y$. They agree with the cocycle count above and with the number of independent symmetry sectors.

To construct the partition function, we introduce projectors onto the $\mathbb{Z}_N$ subsystem-symmetry sectors. For a $\mathbb{Z}_N$ symmetry generator $U$ with eigenvalue $u\in\{1,\omega,\dots,\omega^{N-1}\}$, the corresponding projector is a discrete Fourier transform over $\mathbb{Z}_N$
\begin{equation}\label{eq:projector_group}
  P_u=\frac{1}{N}\sum_{W=0}^{N-1}(u^{-1}U)^W\,,
\end{equation}
which projects onto the symmetry sector with $\mathbb{Z}_N$ charge $\frac{N}{2\pi i} \log u$. We write $P_j^x$ and $P_i^y$ for the projectors associated with the row and column generators $U_j^x$ and $U_i^y$, respectively. The partition function of the $(2+1)$d bosonic model in symmetry sector $\mathbf{u}:=(u^x_j,u^y_i)$ and twist sector $\mathbf{t}:=(\mathfrak t_{j+\frac{1}{2}}^x,\mathfrak t_{i+\frac{1}{2}}^y)$ is then
\begin{equation}\label{eq:partition_boson}
Z_{\mathrm{bos}}[\mathbf{u},\mathbf{t}]=\operatorname{Tr}_{\mathcal{H}_{\mathbf{t}}}\left[\prod_{i=1}^{L_x}P_i^y\prod_{j=1}^{L_y}P_j^x e^{-\beta H_{\mathrm{bos}}}\right]\,,
\end{equation}
here and in the following, we use $\mathbf{u}$ and $\mathbf{t}$ as shorthand for the whole collections of $L_x+L_y$ symmetry and twist parameters. Due to the constraint~\eqref{eq.2a} on the symmetry operators, their eigenvalues should satisfy the same relation
    \begin{equation}
        \prod_{j=1}^{L_y}u_j^x=\prod_{i=1}^{L_x}u_i^y\,.
    \end{equation}

\subsubsection{Parafermionic dual system}
\label{sec:parafermion_system}

We now introduce the parafermionic dual on the same spatial lattice $\Lambda$ and construct the parafermion Fock space, applying the construction of section~\ref{subsec:1d_parafermion} to every site with the order $\prec$ specified below. For $N\geq 2$, each site carries an $N$-dimensional Hilbert space $\mathcal{H}^f_{i,j}$ spanned by generalized occupation-number states $\{|n\rangle_{i,j}\}$, with $n=0,\cdots,N-1$ valued in $\mathbb{Z}_N$. These states describe parafermionic degrees of freedom and reduce to ordinary fermionic ones when $N=2$. Denoting the site by $a=(i,j)$, the parafermion creation and annihilation operators $c_a^{\dagger},c_a$ act on site $a$ according to
    \begin{equation}\label{eq:parafermion_creation_annihilation_operator}
        c_a^{\dagger}|n\rangle_a = \left\{ \begin{array}{l}
        |n+1\rangle_a\,,\quad n<N-1\,,\\
        0\,,\quad \qquad \quad n=N-1\,,
        \end{array}\right.\quad c_a|n\rangle_a =  \left\{ \begin{array}{l}
        |n-1\rangle_a\,,\quad n>0\,,\\
        0\,,\quad \qquad \quad n=0\,.
        \end{array}\right.
    \end{equation}
and they satisfy
    \begin{equation}
        c_a^N=(c_a^{\dagger})^N=0\,,\quad (c_a^{\dagger})^m c_a^m + c_a^{N-m}(c_a^{\dagger})^{N-m} = 1\,,\quad (m=1,\cdots,N-1)\,,
    \end{equation}
where the second relation reduces to $\{ c_a,c_a^{\dagger}\}=1$ for $N=2$. For each pair of sites $a=(i,j)$ and $b=(i',j')$ on the lattice, we assign an ordering operation $\prec$ so that $a \prec b$ if site $a$ comes before site $b$. The parafermion statistics require
    \begin{equation}\label{eq:parafermion_statistics_1}
        c_{a} c_b = \omega c_b c_a\,,\quad c_{a}^{\dagger} c_b^{\dagger} = \omega c_b^{\dagger} c_a^{\dagger}\,,\quad  (\text{if }a\prec b)
    \end{equation}
and also
    \begin{equation}\label{eq:parafermion_statistics_2}
        c_a c_b^{\dagger} = \omega^{-1} c_b^{\dagger} c_a\,,\quad c_a^{\dagger} c_b = \omega^{-1} c_b c_a^{\dagger}\,,\quad (\text{if }a\prec b)
    \end{equation}
The occupation number operator $\hat{n}_a$ on site $a$ is defined by
    \begin{equation}
        \hat{n}_a = \sum_{m=1}^{N-1} (c_a^{\dagger})^m c_a^m\,,
    \end{equation}
and from \eqref{eq:parafermion_creation_annihilation_operator} and \eqref{eq:parafermion_statistics_1}, it is straightforward to check the standard relations
    \begin{equation}
        \hat{n}_a|n\rangle_a=n|n\rangle_a\,,\quad [\hat{n}_a,c_a]=-c_a\,,\quad [\hat{n}_a,c^{\dagger}_a]=c_a^{\dagger}\,.
    \end{equation}
For two different sites $a,b$ we also have
    \begin{equation}
        [\hat{n}_a,c_b]=[\hat{n}_a,c_b^{\dagger}]=0\,,\quad (a\neq b)
    \end{equation}
from \eqref{eq:parafermion_statistics_2}, as expected.

In the following, we fix the branch
$\omega^{m/2}:=e^{\pi i m/N}$ for integer $m$. Following Cobanera and Ortiz~\cite{Cobanera:2013pua}, we introduce a pair of parafermion operators $\gamma_a$ and $\gamma'_{a}$ defined by
    \begin{equation}\label{eq:parafermion_operators}
        \gamma_a = c_a^{\dagger}+c_a^{N-1}\,,\quad \gamma'_a= \omega^{\frac{N-1}{2}} (c_a^{\dagger} + c_a^{N-1})\omega^{-\hat{n}_a}\,.
    \end{equation}
In particular, when $N=2$ one has $(-1)^{-\hat{n}_a}=1-2 c_a^{\dagger}c_a$, and $\gamma,\gamma'$ are the pair of real fermions introduced in \cite{Cao:2022lig}. However, when $N>2$ neither of them is Hermitian, and they are unitary operators of order $N$
    \begin{equation}
        \gamma_a^N=(\gamma'_a)^N=1\,,\quad \gamma_a^{\dagger}=\gamma_a^{-1}=\gamma_a^{N-1}\,,\quad (\gamma_a')^{\dagger}=(\gamma_a')^{-1} = (\gamma_a')^{N-1}\,.
    \end{equation}
They act on the Hilbert space as
    \begin{equation}\label{eq:parafermion_operators_action}
        \gamma_a |n_a\rangle = |n_a+1\ (\text{mod}\ N)\rangle\,,\qquad \gamma'_a |n_a\rangle =  \omega^{\frac{N-1}{2}} \omega^{-n_a}|n_a+1\ (\text{mod}\ N)\rangle\,.
    \end{equation}
Using the properties of $c_a$ and $c_a^{\dagger}$ given above, one can further check that
    \begin{equation}
        \gamma_a \gamma'_a = \omega \gamma_a' \gamma_a\,,
    \end{equation}
for $\gamma$ and $\gamma'$ on the same site, and also
    \begin{equation}\label{eq:gamma_commutator}
        \gamma_a \gamma_b = \omega \gamma_b \gamma_a\,,\quad \gamma'_a \gamma'_b = \omega \gamma'_b \gamma'_a\,,\quad \gamma_a \gamma'_b = \omega \gamma'_b \gamma_a\,,\quad \gamma'_a \gamma_b = \omega \gamma_b \gamma'_a\,,\quad
    \end{equation}
when $a \prec b$.

From \eqref{eq:parafermion_operators}, we see that the occupation number operator $\hat{n}_a$ is related to the parafermion operators by
    \begin{equation}
        p_a:=\omega^{-\hat{n}_a} = \omega^{\frac{1-N}{2}} \gamma_a^{\dagger}\gamma'_a\,,
    \end{equation}
with 
    \begin{equation}
        p_a \gamma_a p_a^{-1}=\omega^{-1}\gamma_a\,,\quad p_a \gamma_a'p_a^{-1} = \omega^{-1} \gamma'_a\,,
    \end{equation}
which agrees with the fact that both $\gamma$ and $\gamma'$ raise $n$ to $n+1\ (\text{mod}\ N)$ in \eqref{eq:parafermion_operators_action}. Therefore the $\mathbb{Z}_N^F$ subsystem parafermion-parity symmetry is generated by 
    \begin{equation}\label{eq:parafermion_charge_operators}
    \begin{split}
    Q_{f,j}^x =&\,\exp \left(-\frac{2\pi i}{N}\sum_{i=1}^{L_x} \hat{n}_{i,j} \right) =\prod_{i=1}^{L_x} \omega^{(1-N)/2} \gamma_{i,j}^\dagger \gamma'_{i,j}\,,\\
    Q_{f,i}^y=&\,\exp \left(-\frac{2\pi i}{N}\sum_{j=1}^{L_y} \hat{n}_{i,j} \right) =\prod_{j=1}^{L_y} \omega^{(1-N)/2} \gamma_{i,j}^\dagger \gamma'_{i,j}\,,
    \end{split}
    \end{equation}
for each row and each column. They are also constrained by
    \begin{equation}\label{eq:parafermion_generator_constraint}
        \prod_{j=1}^{L_y} Q^x_{f,j} = \prod_{i=1}^{L_x} Q^y_{f,i}\,,
    \end{equation}
so that there are $L_x+L_y-1$ independent symmetry generators, and the Hilbert space decomposes into $N^{L_x+L_y-1}$ symmetry sectors as before.

The parafermionic system requires generalized boundary conditions analogous to the Neveu--Schwarz (NS) and Ramond (R) spin structures. We introduce twist labels $t_{f,j}^x,t_{f,i}^y,t_f^{xy}\in\mathbb{Z}_N$ such that
\begin{equation}\label{eq:state_boundary}
\begin{aligned}
    |n\rangle_{i+L_x, j} &= \omega^{\,n(t_{f,j}^x-1)} |n\rangle_{i,j}, \\
    |n\rangle_{i, j+L_y} &= \omega^{\,n(t_{f,i}^y-1)} |n\rangle_{i,j}, \\
    |n\rangle_{i+L_x, j+L_y} &= \omega^{\,n(t_f^{xy} + t_{f,j}^x + t_{f,i}^y-2)} |n\rangle_{i,j}\,.
\end{aligned}
\end{equation}
To derive the twisted boundary conditions for $\gamma$ and $\gamma'$, we act with $\gamma_{i+L_x,j}$ on $|n\rangle_{i+L_x,j}$, which gives, for example,
    \begin{equation}
    \begin{split}
        &\gamma_{i+L_x,j}|n\rangle_{i+L_x,j} =  \omega^{\,n(t_{f,j}^x-1)}\gamma_{i+L_x,j} |n\rangle_{i,j}\\
        =&|n+1\ (\text{mod}\ N)\rangle_{i+L_x,j} = \omega^{(n+1)(t_{f,j}^x-1)}|n+1\ (\text{mod}\ N)\rangle_{i,j}\,,
    \end{split}
    \end{equation}
and one can read off $\gamma_{i+L_x,j}=\omega^{t_{f,j}^x-1}\gamma_{i,j}$. Following a similar procedure, we find
\begin{equation}\label{eq:operator_boundary}
\begin{aligned}
    \gamma_{i+L_x, j} &= \omega^{\,t_{f,j}^x-1} \gamma_{i,j}, \\
    \gamma_{i, j+L_y} &= \omega^{\,t_{f,i}^y-1} \gamma_{i,j}, \\
    \gamma_{i+L_x, j+L_y} &= \omega^{\,t_f^{xy} + t_{f,j}^x + t_{f,i}^y-2} \gamma_{i,j},
\end{aligned}
\end{equation}
and the same holds for $\gamma'$. As in the bosonic case, only the differences of the twist labels
\begin{equation}
    \mathfrak{t}^x_{f,j+\frac{1}{2}} : =t^x_{f,j+1}-t^x_{f,j}\,,\quad \mathfrak{t}^y_{f,i+\frac{1}{2}}:=t^y_{f,i+1}-t^y_{f,i}\,,
\end{equation}
are physical twist variables. Consistency of the three relations in eq.~\eqref{eq:operator_boundary} extends the labels by $t^x_{f,j+L_y}=t^x_{f,j}+t^{xy}_f$ and $t^y_{f,i+L_x}=t^y_{f,i}+t^{xy}_f$, so the differences are constrained by
\begin{equation}\label{eq:parafermionic_twist_sum}
    \sum_{j=1}^{L_y}\mathfrak t_{f,j+\frac{1}{2}}^x
    =\sum_{i=1}^{L_x}\mathfrak t_{f,i+\frac{1}{2}}^y
    =t^{xy}_f\pmod N.
\end{equation}
Therefore we still have $L_x+L_y-1$ independent gauge invariant twist variables, which generate $N^{L_x+L_y-1}$ physically distinguishable twist sectors.

The projector onto a parafermion-parity eigenspace is
\begin{equation}
    \Pi_{f,u_f}=\frac{1}{N}\sum_{W=0}^{N-1}(u_f^{-1}Q_f)^W,
\end{equation}
where $Q_f$ denotes the relevant $\mathbb{Z}_N^F$ generator and $u_f\in\{1,\omega,\dots,\omega^{N-1}\}$ its eigenvalue. We denote the complete parafermion-parity sectors for $Q^x_{f,j}$ and $Q^y_{f,i}$ by $\mathbf{u}_f:=\{u_{f,j}^x,u_{f,i}^y\}$. The partition function in symmetry sector $\mathbf{u}_f$ and twist sector $\mathbf{t}_f=\{\mathfrak{t}^x_{f,j+\frac{1}{2}},\mathfrak{t}^y_{f,i+\frac{1}{2}}\}$ is therefore
\begin{equation}\label{eq:partition_parafermion}
    Z_{\mathrm{fer}}[\mathbf{u}_f,\mathbf{t}_f]=\operatorname{Tr}_{\mathcal{H}_{\mathbf{t}_f}}\left[\prod_{i=1}^{L_x}\Pi_{f,i}^y\prod_{j=1}^{L_y}\Pi_{f,j}^x e^{-\beta H_{\mathrm{fer}}}\right]\,,
\end{equation}
where $\mathbf{u}_f$ satisfies
    \begin{equation}
        \prod_{j=1}^{L_y}u_{f,j}^x=\prod_{i=1}^{L_x}u_{f,i}^y\,,
    \end{equation}
due to~\eqref{eq:parafermion_generator_constraint}.

\subsubsection{The generalized Fradkin--Kadanoff transformation in \texorpdfstring{$(2+1)$d}{(2+1)d}}\label{sec:JW_map}

In one spatial dimension, the Jordan--Wigner transformation attaches a tail of shift operators $X_i$ to each local degree of freedom (see section~\ref{subsec:1d_FK}). The tail can extend either to the left or to the right, and the two choices are related by reflection. To generalize the Jordan--Wigner transformation to higher dimensions, one needs to choose a path for the nonlocal tail, and the resulting spatial order should reproduce the correct fermionic statistics for each site. In the following, we review the choice of tails on the two-dimensional square lattice and generalize the Jordan--Wigner transformation to its $\mathbb{Z}_N$ analog, the Fradkin--Kadanoff transformation, on this lattice.

\begin{figure}[!h]
\begin{equation}
\begin{gathered}
\begin{tikzpicture}[scale=0.8, transform shape]

    \foreach \pos in {0,1,3,4,6,7} {
        \draw[line, draw=black!60] (0,\pos) -- (7,\pos);
        \draw[line, draw=black!60] (\pos,0) -- (\pos,7);
    }

    \foreach \pos/\lab in {
        0/1, 1/2, 3/{i-1}, 4/i, 6/{L_x-1}, 7/L_x
    } {
        \node[below=3pt] at (\pos,0) {$\lab$};
    }

    \foreach \pos/\lab in {
        0/1, 1/2, 3/{j-1}, 4/j, 6/{L_y-1}, 7/L_y
    } {
        \node[left=3pt] at (0,\pos) {$\lab$};
    }

    \foreach \x in {2,5} {
        \foreach \y in {0.5,3.5,6.5} {
            \node at (\x,\y) {$\cdots$};
        }
    }

    \foreach \x in {0.5,3.5,6.5} {
        \foreach \y in {2,5} {
            \node at (\x,\y) {$\vdots$};
        }
    }

    \foreach \x in {2,5} {
        \foreach \y in {2,5} {
            \node at (\x,\y) {$\ddots$};
        }
    }

    \foreach \y in {0,1,3} {
        \draw[red, line width=1.1mm, ->-=0.55]
            (0,\y) -- (7,\y);
    }

    \draw[red, line width=1.1mm, ->-=0.55]
        (0,4) -- (3,4);

    \fill[blue] (4,4) circle[radius=2.3mm];
    \node at (4.7,4.3) {$(i,j)$};

\end{tikzpicture}
\end{gathered}\quad
\begin{gathered}
\begin{tikzpicture}[scale=0.8, transform shape]

    \foreach \pos in {0,1,3,4,6,7} {
        \draw[line, draw=black!60] (0,\pos) -- (7,\pos);
        \draw[line, draw=black!60] (\pos,0) -- (\pos,7);
    }

    \foreach \pos/\lab in {
        0/1, 1/2, 3/{i-1}, 4/i, 6/{L_x-1}, 7/L_x
    } {
        \node[below=3pt] at (\pos,0) {$\lab$};
    }

    \foreach \pos/\lab in {
        0/1, 1/2, 3/{j-1}, 4/j, 6/{L_y-1}, 7/L_y
    } {
        \node[left=3pt] at (0,\pos) {$\lab$};
    }

    \foreach \x in {2,5} {
        \foreach \y in {0.5,3.5,6.5} {
            \node at (\x,\y) {$\cdots$};
        }
    }

    \foreach \x in {0.5,3.5,6.5} {
        \foreach \y in {2,5} {
            \node at (\x,\y) {$\vdots$};
        }
    }

    \foreach \x in {2,5} {
        \foreach \y in {2,5} {
            \node at (\x,\y) {$\ddots$};
        }
    }

    \foreach \x in {0,1,3} {
        \draw[red, line width=1.1mm, ->-=0.55]
            (\x,0) -- (\x,7);
    }

    \draw[red, line width=1.1mm, ->-=0.55]
        (4,0) -- (4,3);

    \fill[blue] (4,4) circle[radius=2.3mm];
    \node at (4.7,4.3) {$(i,j)$};
\end{tikzpicture}
\end{gathered}\nonumber
\end{equation}
\caption{Two orientations of the Jordan--Wigner string. In the left diagram, the string of shift operators (red) starts at $(1,1)$, covers every row with $j'<j$, and continues along row $j$ to $(i,j)$. In the right diagram, the string instead covers every column with $i'<i$ and continues along column $i$ to $(i,j)$. The panels are related by exchanging $x$ and $y$.}
\label{Fig_Tails}
\end{figure}
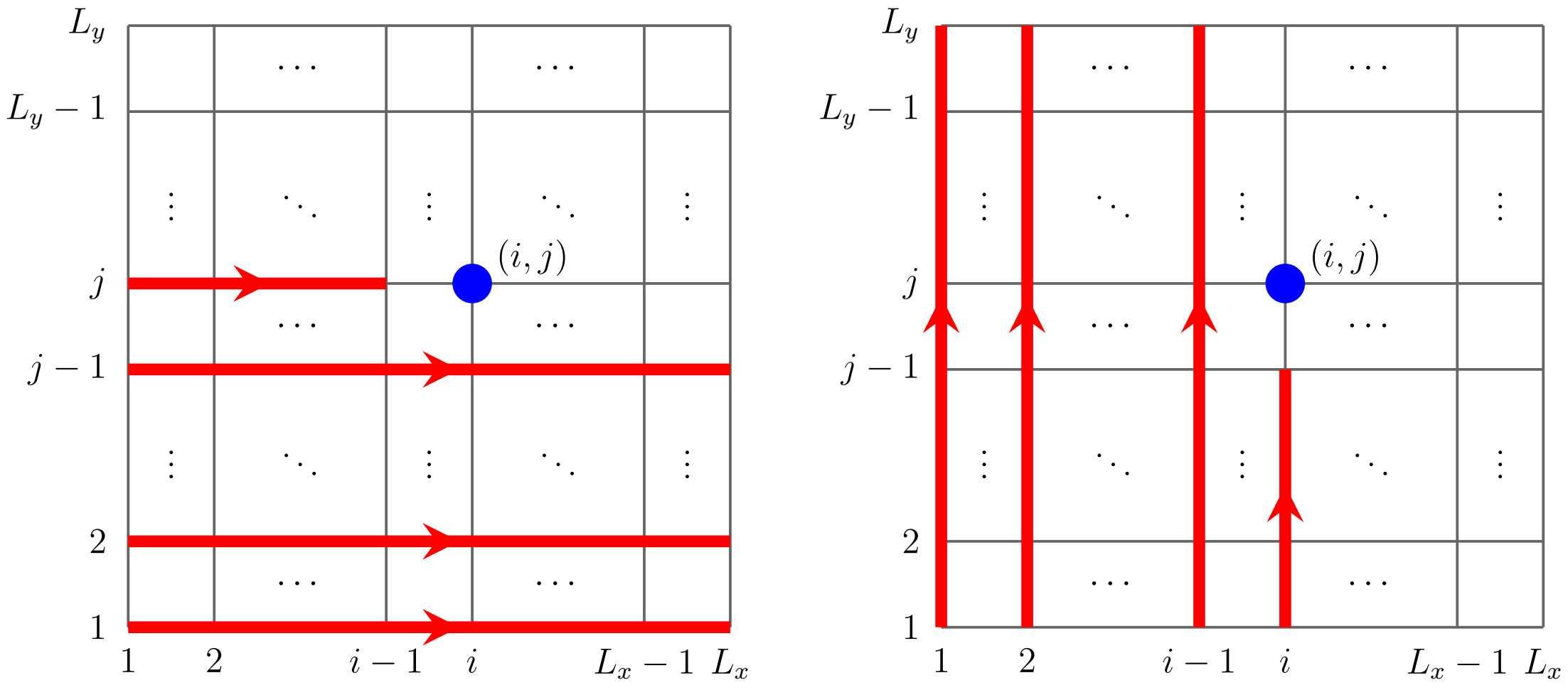

On a 2d square lattice, there are two canonical orientations of Jordan--Wigner tails as shown in Figure~\ref{Fig_Tails}. The JW tail winds along the $x$ direction in the left diagram, and winds along the $y$ direction in the right diagram.
We use the row-wise map $\mathrm{FK}_x$ in the left panel.
The derivation, sector map, and kernel for $\mathrm{FK}_y$ follow by
exchanging $x\leftrightarrow y$ and $L_x\leftrightarrow L_y$.

The Fradkin--Kadanoff transformation gives an exact correspondence between $\mathbb{Z}_N$ clock variables and their parafermionic duals~\cite{Fradkin:1980}, and the map is well understood in one spatial dimension~\cite{Fendley:2012vv,Alicea:2015parafermion,Yao:2020dqx,Duan:2023ZN}; related lattice duality defects are constructed in refs.~\cite{Aasen:2016dop,Aasen:2020jwb}. In two spatial dimensions, one must additionally specify the operator string to reproduce the para-commutation relations~\cite{Cao:2022lig}.

We arrange the nonlocal string following the left diagram in Figure~\ref{Fig_Tails} and introduce the fundamental parafermion operators $\gamma_{i,j}$ and $\gamma'_{i,j}$
\begin{align}
    \gamma_{i,j} &\equiv \left( \prod_{j'=1}^{j-1} \prod_{i'=1}^{L_x} X_{i',j'} \right) \left( \prod_{i'=1}^{i-1} X_{i',j} \right) Z_{i,j}, \label{eq:gamma_map} \\
    \gamma'_{i,j} &\equiv \omega^{(N-1)/2} \left( \prod_{j'=1}^{j-1} \prod_{i'=1}^{L_x} X_{i',j'} \right) \left( \prod_{i'=1}^{i-1} X_{i',j} \right) Z_{i,j} X_{i,j}. \label{eq:gamma_prime_map}
\end{align}
The resulting generalized para-commutation relations are
    \begin{equation}
        \gamma_{i,j} \gamma'_{i,j} = \omega \gamma'_{i,j} \gamma_{i,j}\,,
    \end{equation}
for $\gamma,\gamma'$ on the same site, and 
\begin{equation}\label{eq:para_commutation}
 \begin{aligned}
 \gamma_{i,k}\gamma_{j,l} &= \omega^{\mathrm{sgn}(l-k) + \delta_{k,l}\mathrm{sgn}(j-i)} \gamma_{j,l}\gamma_{i,k}, \\
 \gamma'_{i,k}\gamma'_{j,l} &= \omega^{\mathrm{sgn}(l-k) + \delta_{k,l}\mathrm{sgn}(j-i)} \gamma'_{j,l}\gamma'_{i,k}, \\
 \gamma_{i,k}\gamma'_{j,l} &= \omega^{\mathrm{sgn}(l-k) + \delta_{k,l}\mathrm{sgn}(j-i)} \gamma'_{j,l}\gamma_{i,k},
 \end{aligned}
\end{equation}
when the two operators are at different sites. The exponent records whether $(i,k)$ lies before or after $(j,l)$ along the string. More precisely, for $a=(i,k)$ and $b=(j,l)$, the order operation $\prec$ induced by the row-by-row string is
\begin{equation}\label{eq:para_order}
    a\prec b \quad\Longleftrightarrow\quad k<l\quad\text{or}\quad (k=l\ \text{and}\ i<j),
\end{equation}
so $a\prec b$ precisely when the string visits $a$ first. With this description, the commutation relations are exactly the same as \eqref{eq:gamma_commutator}.

A key feature of the map is that local bosonic operators preserving the $\mathbb{Z}_N$ subsystem symmetry map to local parafermionic operators. For example, the on-site shift operator maps to the parafermion parity operator
\begin{equation}
    \omega^{-\hat{n}_{i,j}}=\omega^{(1-N)/2}\gamma_{i,j}^\dagger\gamma'_{i,j}=X_{i,j}\,.
\end{equation}
By contrast, $Z_{i,j}$ is nonlocal in terms of the parafermion operators
    \begin{equation}
        Z_{i,j} = \left[ \prod_{j'=1}^{j-1} \prod_{i'=1}^{L_x} \left(\omega^{\frac{N-1}{2}} \gamma_{i',j'}^{\prime\dagger} \gamma_{i',j'}\right) \right] \left[ \prod_{i'=1}^{i-1} \left(\omega^{\frac{N-1}{2}} \gamma_{i',j}^{\prime\dagger} \gamma_{i',j}\right) \right] \gamma_{i,j}\,.
    \end{equation}
Nevertheless, the elementary $\mathbb{Z}_N$ plaquette operator maps to a four-parafermion interaction
\begin{equation}
    W_{i+\frac{1}{2},j+\frac{1}{2}}=Z_{i,j}Z_{i+1,j}^\dagger Z_{i,j+1}^\dagger Z_{i+1,j+1}
    \xrightarrow{\mathrm{FK}}\omega\gamma'_{i,j}\gamma_{i+1,j}^\dagger\gamma_{i,j+1}^{\prime\dagger}\gamma_{i+1,j+1}.
\end{equation}
Thus, the map preserves the locality of the interaction while changing the operator statistics. 

\paragraph{Row structure of the map.} The row-major string has a simple structure that underlies the results below. For each row $j$, let $\gamma^{(j)}_i$ and $\gamma'^{(j)}_i$ denote the one-dimensional Fradkin--Kadanoff operators~\eqref{eq:1d_FK} built from the clock operators of row $j$ alone, and define the Klein factor
\begin{equation}\label{eq:klein_factor}
 K_j:=\prod_{j'=1}^{j-1}U^x_{j'}=\prod_{j'=1}^{j-1}Q^x_{f,j'} .
\end{equation}
In the order~\eqref{eq:para_order}, the sites preceding $(i,j)$ are all sites of the rows $j'<j$ together with the sites $(k,j)$, $k<i$. The string in eqs.~\eqref{eq:gamma_map} and~\eqref{eq:gamma_prime_map} therefore splits as $\prod_{a\prec(i,j)}X_a=K_j\prod_{k<i}X_{k,j}$, and
\begin{equation}\label{eq:klein_decomposition}
 \gamma_{i,j}=K_j\,\gamma^{(j)}_i,\qquad \gamma'_{i,j}=K_j\,\gamma'^{(j)}_i .
\end{equation}
Thus the only two-dimensional ingredient of $\operatorname{FK}_x$ is a Klein factor, the product of the parities of all lower rows. Since $K_j$ consists of shift operators on the rows $j'<j$, it commutes with every operator on the rows $j'\geq j$. For $j'<j$ it contains $U^x_{j'}$, which lowers the charge of the one-dimensional parafermions of row $j'$ by one unit,
\begin{equation}\label{eq:klein_commutation}
 K_j\,\gamma^{(j')}_i\,K_j^{-1}=\omega^{-1}\gamma^{(j')}_i,\qquad
 K_j\,\gamma'^{(j')}_i\,K_j^{-1}=\omega^{-1}\gamma'^{(j')}_i,\qquad (j'<j).
\end{equation}
This reproduces the exchange relations~\eqref{eq:para_commutation} between different rows.

An operator that commutes with every row generator $U^x_j$ is row neutral, and in a row-neutral monomial the Klein factors cancel pairwise. Every subsystem-symmetric operator is row neutral; so are the transverse field $X_{i,j}$, the plaquette, and the vertical coupling $X^\dagger_{i,j}X_{i,j+1}$. On such operators, $\operatorname{FK}_x$ therefore acts as the one-dimensional map of section~\ref{subsec:1d_FK} applied row by row. In particular, the bond dictionary~\eqref{eq:1d_dictionary} and the seam relation~\eqref{eq:1d_seam} hold in each row with $\gamma_i\to\gamma_{i,j}$, $Q_f\to Q^x_{f,j}$, $t\to t^x_j$, and $t_f\to t^x_{f,j}$. This accounts for the structures found below. The bulk image of the plaquette is the product of two one-dimensional bond images, and the factor $\omega$ is their reordering phase. The $x$ part of the sector map~\eqref{eq:sector_relations} is the one-dimensional map~\eqref{eq:1d_sector_map} row by row. The $y$-seam terms of a subsystem-symmetric Hamiltonian carry no Klein factor. The total row charge in the $y$ winding of eq.~\eqref{eq:mapped_boundary} is the Klein factor of a charged operator, $K_{j+L_y}=\big(\prod_kQ^x_{f,k}\big)K_j$, and does not enter neutral Hamiltonians.

The nonlocality of the map has an important consequence for the boundary conditions. When the Jordan--Wigner string winds around a full lattice cycle, the resulting products of $X$ operators give the subsystem-symmetry generators. The bosonic twists $\mathbf{t}$ therefore induce parafermionic boundary phases that combine twist parameters and symmetry eigenvalues. Let $P_{\mathbf u}$ project onto the source sector with eigenvalues $\mathbf u=(u_j^x,u_i^y)$. In every equality in eq.~\eqref{eq:mapped_boundary}, both sides mean their restrictions to this source sector, explicitly $\gamma_a|_{\mathbf u}:=\gamma_aP_{\mathbf u}$ and $\gamma'_a|_{\mathbf u}:=\gamma'_aP_{\mathbf u}$.
\begin{equation}\label{eq:mapped_boundary}
 \begin{aligned}
  &\gamma_{i+L_x,j}=\omega^{\,t_j^x-1}\, u_j^x\,\gamma_{i,j}, &\quad
  &\gamma'_{i+L_x,j}=\omega^{\,t_j^x-1}\, u_j^x\,\gamma'_{i,j}, \\
  &\gamma_{i,j+L_y}=\omega^{\,t_i^y-1} \Big(\textstyle\prod_{k=1}^{L_y} u_k^x\Big)\,\gamma_{i,j}, &\quad
  &\gamma'_{i,j+L_y}=\omega^{\,t_i^y-1} \Big(\textstyle\prod_{k=1}^{L_y} u_k^x\Big)\,\gamma'_{i,j}, \\
  &\gamma_{i+L_x, j+L_y}=\omega^{\,t^{xy}+t_j^x+t_i^y-2}\,u_j^x \Big(\textstyle\prod_{k=1}^{L_y} u_k^x\Big)\,\gamma_{i,j}, &\quad
  &\gamma'_{i+L_x,j+L_y}=\omega^{\,t^{xy}+t_j^x+t_i^y-2}\,u_j^x \Big(\textstyle\prod_{k=1}^{L_y} u_k^x\Big)\,\gamma'_{i,j},
 \end{aligned}
\end{equation}
where $u_j^x$ is the eigenvalue of the row generator $U_j^x$, and $\prod_{k=1}^{L_y}u_k^x$ is the eigenvalue of the product of all row generators. The factor $\omega^{-1}$ acquired in each winding follows directly from the chosen Weyl algebra: completing a row inserts $U_j^x$ to the left of the endpoint $Z_{i,j}$, and $U_j^x Z_{i,j}=\omega^{-1}Z_{i,j}U_j^x$. The corner winds once around each cycle and therefore contains $\omega^{-2}$, the row charge $u_j^x$, and the total row charge $\prod_k u_k^x$.
The charged operator $\gamma_{i,j}$ maps the row-charge space $\mathcal H_{u_j^x}$ to $\mathcal H_{\omega^{-1}u_j^x}$, and similarly lowers the charge of column $i$. Thus these restrictions are intertwiners between charge sectors. Taking an adjoint exchanges source and target:
\begin{equation*}
 (\gamma_aP_{\mathbf u})^\dagger=P_{\mathbf u}\gamma_a^\dagger.
\end{equation*}
The adjoint winding relation must therefore be read on the target of the original charged map; conjugating its scalar while retaining the same source sector would give a different relation.

Comparing the source-sector winding phases in eq.~\eqref{eq:mapped_boundary} with eq.~\eqref{eq:operator_boundary} identifies the twist labels below. The sector-resolved Hamiltonian and partition-function correspondence uses the neutral operator dictionary.
\begin{equation}\label{eq:sector_relations}
  \begin{aligned}
   \text{FK}_x:\quad u^x_{f,j} = u^x_j, \quad u^y_{f,i} = u^y_i, 
    \quad \omega^{t^x_{f,j}} = u_j^x\omega^{t_j^x},  \quad \omega^{t^y_{f,i}} = \left(\prod_{k=1}^{L_y} u_k^x\right) \omega^{t_i^y}, \quad t^{xy}_f &= t^{xy}.
  \end{aligned}
\end{equation}
Here $u_j^x,u_i^y\in\{1,\omega,\dots,\omega^{N-1}\}$ are symmetry eigenvalues. Thus, the parafermionic twists are shifted additively by the corresponding charges; for example, $t^x_{f,j}=t^x_j+\log_\omega u^x_j\pmod N$. In terms of the parafermionic twist-difference vector $\mathbf{t}_f=(\mathfrak{t}_{f,j+\frac{1}{2}}^x,\mathfrak{t}_{f,i+\frac{1}{2}}^y)$, we have
    \begin{equation}\label{eq:sector_relations_2}
        \text{FK}_x:\quad\omega^{\mathfrak{t}^x_{f,j+\frac{1}{2}}}= u^x_{j+1} \omega^{\mathfrak{t}^x_{j+\frac{1}{2}}}(u^x_{j})^{-1}\,,\quad \omega^{\mathfrak{t}^y_{f,i+\frac{1}{2}}}  = \omega^{\mathfrak{t}^y_{i+\frac{1}{2}}}\,.
        \end{equation}

The neutral seam operator makes the sector correspondence explicit. For $j<L_y$, define
\begin{equation*}
 C_j:=\gamma'_{L_x,j}\gamma_{1,j}^\dagger\gamma_{L_x,j+1}^{\prime\dagger}\gamma_{1,j+1},\qquad
 W_j^{\mathrm{seam}}:=Z_{L_x,j}Z_{1,j}^\dagger Z_{L_x,j+1}^\dagger Z_{1,j+1}.
\end{equation*}
Applying the seam relation~\eqref{eq:1d_seam} to row $j$ and its adjoint to row $j+1$, and reordering the two operators on row $j+1$, gives
\begin{equation*}
 \operatorname{FK}_x(W_j^{\mathrm{seam}})=\omega^{-1}(Q_{f,j}^x)^{-1}Q_{f,j+1}^x C_j,\qquad
 \operatorname{FK}_x(\omega^{\mathfrak t_{j+\frac{1}{2}}^x}W_j^{\mathrm{seam}})P_{\mathbf u}
 =\omega^{\mathfrak t_{f,j+\frac{1}{2}}^x-1}C_jP_{\mathbf u},
\end{equation*}
where the second equality uses eq.~\eqref{eq:sector_relations_2}. Inserting eq.~\eqref{eq:operator_boundary} into the bulk form $\omega\gamma'_{L_x,j}\gamma^\dagger_{L_x+1,j}\gamma'^\dagger_{L_x,j+1}\gamma_{L_x+1,j+1}$ would instead give $\omega^{\mathfrak t^x_{f,j+\frac12}+1}C_j$. The discrepancy $\omega^{-2}$ has three sources. The seam bond of row $j$ carries the one-dimensional factor $\omega^{-2}$ (see below eq.~\eqref{eq:1d_seam}), and the conjugate seam bond of row $j+1$, given by the adjoint of eq.~\eqref{eq:1d_seam}, carries the inverse factor $\omega^{2}$. The factor $\omega$ in the bulk form comes from moving $\gamma'^\dagger_{i,j+1}$ to the left of $\gamma_{i+1,j+1}$. Across the $x$-seam the order of the corresponding sites is reversed, $(1,j+1)\prec(L_x,j+1)$, so the same reordering produces $\omega^{-1}$ instead of $\omega$, which gives a further factor $\omega^{-2}$. The net factor $\omega^{-2}$ is invisible for $N=2$. The $y$-seam involves no reversal within a row, and there the substitution reproduces the coefficient $\omega^{\mathfrak t^y_{f,i+\frac{1}{2}}+1}$ of eq.~\eqref{eq:H_Pfer_sector}.

For matched subsystem-neutral Hamiltonians related by $H_{\mathrm{fer}}=\operatorname{FK}_x(H_{\mathrm{bos}})$, this dictionary, including the corner seam, gives the sector-resolved partition-function identity
\begin{equation}\label{eq:Z_bos_parafermion}
Z_{\mathrm{bos}}[\mathbf{u},\mathbf{t}]
=Z_{\mathrm{fer}}[\mathbf{u}_f,\mathbf{t}_f]\,.
\end{equation}

\subsection{Coupling to background fields}
\label{sec:background_fields}

The exact boson--parafermion duality derived from the generalized Fradkin--Kadanoff map in section~\ref{sec:JW_map} was formulated in terms of the bosonic sectors $(\mathbf{u},\mathbf{t})$ and parafermionic sectors $(\mathbf{u}_f,\mathbf{t}_f)$. The symmetry and twist labels specify the subsystem $\mathbb{Z}_N$ charges and the $\mathbb{Z}_N$ holonomies along the spatial directions of the torus, respectively. Equivalently, we can formulate the duality by coupling both theories to classical background gauge fields for the $\mathbb{Z}_N$ subsystem symmetry, where the symmetry and twist labels correspond to distinct flat configurations for the gauge background. This formulation expresses the sector permutation in terms of gauge-invariant quantities and makes the subsystem gauge structure explicit.

\subsubsection{Background gauge fields for the bosonic system}

We place the theory on a $(2+1)$-dimensional periodic Euclidean spacetime lattice. The discrete time direction contains $T$ sites labeled by $k$, while the two spatial directions contain $L_x$ and $L_y$ sites. We now describe the coupling of the bosonic theory to classical background gauge fields $B^t_{k,i,j}$ and $B^{xy}_{k,i,j}$.

\paragraph{Gauge fields and flatness:} The time-direction component $B^t_{k,i,j}\in\mathbb{Z}_N$ resides on the link from $(k,i,j)$ to $(k+1,i,j)$. Under a local gauge transformation with parameter $g_{k,i,j}\in\mathbb{Z}_N$, it transforms as
\begin{equation}\label{eq:B_time_gauge}
    B_{k,i,j}^t \rightarrow B_{k,i,j}^t + g_{k+1,i,j} - g_{k,i,j} \pmod N.
\end{equation}
The spatial component is introduced by modifying each plaquette term with a $\mathbb{Z}_N$ phase. Under the global $\mathbb{Z}_N$ subsystem symmetry, the clock operator transforms as $Z_{i,j}\rightarrow\omega^{\alpha_j+\beta_i}Z_{i,j}$. The simplest invariant local operator is the plaquette $Z_{i,j}Z^{\dagger}_{i+1,j}Z^{\dagger}_{i,j+1}Z_{i+1,j+1}$, the lattice analogue of a spatial derivative.

To gauge the symmetry, we promote the line-dependent parameters $\alpha_j$ and $\beta_i$ to an arbitrary spacetime-dependent function $g_{k,i,j}\in\mathbb{Z}_N$. The local transformation $Z_{i,j}\rightarrow\omega^{g_{k,i,j}}Z_{i,j}$ does not leave the bare plaquette invariant. We therefore couple a spatial component $B^{xy}_{k,i,j}$ to each spatial plaquette, transforming as
\begin{equation}\label{eq:B_spatial_gauge}
  \begin{aligned}
    B_{k,i,j}^{xy} \rightarrow B_{k,i,j}^{xy} - g_{k,i+1,j+1} + g_{k,i+1,j} + g_{k,i,j+1} - g_{k,i,j} \pmod N,
  \end{aligned}
\end{equation}
so that $Z_{i,j}Z^{\dagger}_{i+1,j}Z^{\dagger}_{i,j+1}Z_{i+1,j+1}\omega^{B^{xy}_{k,i,j}}$ is gauge invariant. The background fields are periodic on the spacetime lattice; the spatial twists are carried by the holonomies of $B^{xy}$ below. To fix the sign convention for the flatness condition, we use forward differences,
\begin{equation*}
  \Delta_t f_{k,i,j}=f_{k+1,i,j}-f_{k,i,j}, \qquad
  \Delta_x\Delta_y f_{k,i,j}=f_{k,i+1,j+1}-f_{k,i+1,j}-f_{k,i,j+1}+f_{k,i,j}.
\end{equation*}
Equations~\eqref{eq:B_time_gauge} and~\eqref{eq:B_spatial_gauge} then give $\delta B^t=\Delta_t g$ and $\delta B^{xy}=-\Delta_x\Delta_y g$. Consequently, the gauge-invariant curvature and the flatness condition are
\begin{equation}\label{eq:subsystem_flatness}
  \mathcal{F}^{txy}:=\Delta_t B^{xy}+\Delta_x\Delta_y B^t=0\pmod N.
\end{equation}
We consider flat backgrounds throughout.

\paragraph{Holonomy in the time direction:} To build a gauge-invariant observable, we sum $B^t_{k,i,j}$ along a temporal circle, which gives the Wilson line
\begin{equation}\label{eq:W_holonomy}
    W^B_{t;i,j} = \sum_{k=1}^{T} B_{k,i,j}^t \pmod N\,,
\end{equation}
which measures the holonomy experienced by a fracton operator $\mathcal{O}_{i,j}$ localized at site $(i,j)$ and moving along the time direction. The $L_xL_y$ components of $W^B_{t;i,j}$ are not independent. Summing the flatness condition~\eqref{eq:subsystem_flatness} over the temporal circle, the term $\Delta_tB^{xy}$ telescopes to zero, and therefore
\begin{equation}\label{eq:W_t_cross_derivative}
    \Delta_x\Delta_y W^B_{t;i,j}=-\sum_{k=1}^{T}\Delta_t B^{xy}_{k,i,j}=0\pmod N\,.
\end{equation}
Thus $W^B_{t;i+1,j}-W^B_{t;i,j}$ is independent of $j$, and the general solution of eq.~\eqref{eq:W_t_cross_derivative} is the sum of a row term and a column term,
\begin{equation}\label{eq:W_decompose}
    W^B_{t;i,j} = W^B_{t,x;j} + W^B_{t,y;i} \pmod N.
\end{equation}
This foliation structure is the gauge-field counterpart of the subsystem symmetry. Using the gauge freedom, we can set $B^t_{k,i,j}=0$ on $T-1$ of the temporal links above each site $(i,j)$ and thereby localize the holonomy to a single time slice. The background then corresponds to inserting the defect operator $\prod_j(U^x_j)^{W^B_{t,x;j}}\prod_i(U^y_i)^{W^B_{t,y;i}}$ at that slice, consistent with the fact that $\prod_j(U_j^x)^{\alpha_j}\prod_i(U_i^y)^{\beta_i}$ shifts the time-direction holonomy profile by $\Delta W^B_{t;i,j}=\alpha_j+\beta_i$.

Moreover, for any $m\in\mathbb{Z}_N$, the uniform shift
\begin{equation}\label{eq:W_shift}
    W^B_{t,x;j} \rightarrow W^B_{t,x;j} + m, \quad W^B_{t,y;i} \rightarrow W^B_{t,y;i} - m \pmod N, \quad \forall i,j,
\end{equation}
leaves $W^B_{t;i,j}$ invariant and is therefore a gauge redundancy of the defect variables. It changes the insertion by the macroscopic operator $\prod_{j=1}^{L_y}(U_j^x)^m\prod_{i=1}^{L_x}(U_i^y)^{-m}$, which is the identity by the subsystem-symmetry constraint~\eqref{eq.2a}. It reduces the number of independent gauge invariant variables to $L_x+L_y-1$, and the background coupling is thus consistent with the symmetry algebra.

\paragraph{Spatial holonomies:} The gauge-invariant spatial holonomies are obtained by summing $B^{xy}$ around the noncontractible lattice cycles,
\begin{equation}\label{eq:W_spatial_holonomy}
  \begin{aligned}
    W^B_{x;j}=\sum_{i=1}^{L_x}B_{k,i,j}^{xy} \pmod N, \quad
    W^B_{y;i}=\sum_{j=1}^{L_y}B_{k,i,j}^{xy} \pmod N.
  \end{aligned}
\end{equation}
They do not depend on the time slice $k$. Summing eq.~\eqref{eq:subsystem_flatness} over $i$, the periodic cross-difference $\Delta_x\Delta_yB^t$ telescopes to zero, so $\Delta_tW^B_{x;j}=0$; the same argument with the sum over $j$ gives $\Delta_tW^B_{y;i}=0$.
These holonomies encode spatial symmetry-defect insertions and are fixed by the twist parameters:
\begin{equation}\label{eq:W_twist_relation}
  \begin{aligned}
    \omega^{W^B_{x;j}} &= \omega^{\,t^x_{j+1}-t^x_j} = \omega^{\mathfrak{t}^x_{j+\frac{1}{2}}}, \quad & j=1,2,\dots,L_y, \\
    \omega^{W^B_{y;i}} &= \omega^{\,t^y_{i+1}-t^y_i} = \omega^{\mathfrak{t}^y_{i+\frac{1}{2}}}, \quad & i=1,2,\dots,L_x.
  \end{aligned}
\end{equation}
The holonomy labels $W^B_{x;j}$ and $W^B_{y;i}$ retain their plaquette-anchor indices: they correspond to the intervals $(j,j+1)$ and $(i,i+1)$, respectively, and hence to the half-integer twist-difference labels in eq.~\eqref{eq:W_twist_relation}.
Physically, they are the phases experienced by the dipole operators $\mathcal{D}_{y_j,y_{j+1}}(x_i) =\mathcal{O}(x_i,y_j) \mathcal{O}^{\dagger}(x_i,y_{j+1})$ and $\mathcal{D}_{x_i,x_{i+1}}(y_j) = \mathcal{O}(x_i,y_j)\mathcal{O}^{\dagger}(x_{i+1},y_j)$, each consisting of a pair of fracton operators and moving along the $x$ and $y$ directions.

Products over all row or column holonomies give
    \begin{equation}\label{eq:W_constraint}
        \prod_{j=1}^{L_y} \omega^{W^B_{x;j}}=\prod_{i=1}^{L_x} \omega^{W^B_{y;i}}=\omega^{t^{xy}}\,,
    \end{equation}
leaving only the corner twist $t^{xy}$. Thus only $L_x+L_y-1$ of the $L_x+L_y$ spatial holonomies $W^B_{x;j}$ and $W^B_{y;i}$ are independent, matching the number of independent twist variables $\mathfrak{t}^x_{j+\frac{1}{2}}$ and $\mathfrak{t}^y_{i+\frac{1}{2}}$.

\paragraph{Partition functions with gauge backgrounds:} Let $Z_{\mathrm{bos}}(B^t,B^{xy})$ denote the partition function coupled to the background gauge field. In the operator formalism, the background field in the time direction inserts the macroscopic symmetry generators into the trace over the twisted Hilbert space $\mathcal{H}_{\mathbf{t}}$. In terms of the decomposed time-direction holonomies,
\begin{equation}\label{eq:Z_bos_gauge}
  \begin{aligned}
    Z_{\mathrm{bos}}(B^t,B^{xy}) := \operatorname{Tr}_{\mathcal{H}_{\mathbf{t}}} \left[ \left( \prod_{i=1}^{L_x} (U_i^y)^{W_{t,y;i}^B} \right) \left( \prod_{j=1}^{L_y} (U_j^x)^{W_{t,x;j}^B} \right) e^{-\beta H_{\mathrm{bos}}} \right].
  \end{aligned}
\end{equation}

The gauge-coupled partition function $Z_{\mathrm{bos}}(B^t,B^{xy})$ is related to the sector-resolved partition function $Z_{\mathrm{bos}}[\mathbf{u},\mathbf{t}]$ in~\eqref{eq:partition_boson} via a discrete Fourier transformation. In particular, the symmetry sector labels $\mathbf{u}$ are dual to the temporal holonomies $\mathbf{W}_t^B:=(W^B_{t,x;j},W^B_{t,y;i})$. 

To see the transformation, let us introduce the set of all $\mathbf{W}_t^B$ backgrounds
\begin{equation}\label{eq:G_sub_definition}
\begin{split}
    \mathcal{G}_{\mathrm{sub}} (\mathbf{W}_t^B)= \left\{\mathbf{W}_t^B| (W^B_{t,x;j},W^B_{t,y;i})\sim (W^B_{t,x;j}+1,W^B_{t,y;i}-1)\right\}=\frac{\mathbb{Z}_N^{L_y}\times\mathbb{Z}_N^{L_x}}{\mathbb{Z}_N}\,,
\end{split}
\end{equation}
subject to the gauge redundancy. On the dual side, denote the set of all independent $\mathbf{u}=(u^x_j,u^y_i)$ as
\begin{equation}\label{eq:G_sub_dual}
  \widehat{\mathcal{G}}_{\mathrm{sub}}(\mathbf{u})
  =\left\{\mathbf{u}|
  \prod_{j=1}^{L_y}u_j^x=\prod_{i=1}^{L_x}u_i^y\right\}\,.
\end{equation}
It is easy to see that the number of independent variables is the same on the two sides
    \begin{equation}
    |\mathcal{G}_{\mathrm{sub}}(\mathbf{W}_t^B)|=|\widehat{\mathcal{G}}_{\mathrm{sub}}(\mathbf{u})|= N^{L_x+L_y-1}\,.
    \end{equation}
Expanding the projectors $P^x_j$ and $P^y_i$ in~\eqref{eq:partition_boson} identifies powers of the symmetry generators with the time-direction holonomies $W^B_{t,x;j}$ and $W^B_{t,y;i}$. Conversely, the completeness relation $\sum_u P_u=\mathbb{I}$ and the spectral decomposition $U^W=\sum_u u^W P_u$ invert the map. A detailed calculation presented in appendix~\ref{app:fourier} gives
\begin{align}
   Z_{\mathrm{bos}}&[\mathbf{u}, \mathbf{t}] = \frac{1}{N^{L_x+L_y-1}}\!\!\sum_{\mathbf{W}_t^B\in\mathcal{G}_{\mathrm{sub}}(\mathbf{W}_t^B)}\! \Big(\prod_{i=1}^{L_x}(u_i^y)^{-W^B_{t,y;i}}\Big)\Big(\prod_{j=1}^{L_y}(u_j^x)^{-W^B_{t,x;j}}\Big)\, Z_{\mathrm{bos}}(B^t,B^{xy}), \label{eq:Z_bos_relation_forward} \\
   Z_{\mathrm{bos}}&(B^t,B^{xy}) = \sum_{\mathbf{u}\in\widehat{\mathcal{G}}_{\mathrm{sub}}(\mathbf{u})} \Big(\prod_{i=1}^{L_x}(u_i^y)^{W^B_{t,y;i}}\Big)\Big(\prod_{j=1}^{L_y}(u_j^x)^{W^B_{t,x;j}}\Big)\, Z_{\mathrm{bos}}[\mathbf{u}, \mathbf{t}]. \label{eq:Z_bos_relation_inverse}
\end{align}
The summation in the first line can be enlarged to include all $\mathbf{W}_t^B$ backgrounds
\begin{equation}\label{eq:redundant_fourier_measure}
 \frac{1}{N^{L_x+L_y-1}}\sum_{\mathbf{W}_t^B\in\mathcal{G}_{\mathrm{sub}}(\mathbf{W}_t^B)}= \frac{1}{N^{L_x+L_y}}
  \sum_{\mathbf{W}_t^B\in\mathbb{Z}_N^{L_y}\times\mathbb{Z}_N^{L_x}}\,,
\end{equation}
provided that the partition function $Z_{\mathrm{bos}}(B^t,B^{xy})$ is invariant under the gauge transformation eq.~\eqref{eq:W_shift}, and the additional factor $1/N$ removes the redundancy. The description in terms of discrete topological boundary sectors is therefore equivalent to coupling the theory to a flat $\mathbb{Z}_N$ background gauge field.

\subsubsection{Background gauge fields for the parafermionic system}

The bosonic construction extends directly to the dual parafermionic system. Let $A^t$ and $A^{xy}$ denote the time-direction and spatial components of the classical $\mathbb{Z}_N$ background gauge field coupled to the $\mathbb{Z}_N^F$ subsystem parafermion-parity symmetry.  As in the bosonic theory, the time-direction holonomies $\mathbf{W}^A_{t}:=(W^A_{t,x;j},W^A_{t,y;i})$ insert macroscopic parity defects along the corresponding cycles. Because the parafermionic sector projectors have the same Fourier representation as their bosonic counterparts, the sector-resolved partition function $Z_{\mathrm{fer}}[\mathbf{u}_f,\mathbf{t}_f]$ and the gauge-coupled partition function $Z_{\mathrm{fer}}(A^t,A^{xy})$ are related by the same discrete Fourier transform:
\begin{equation}\label{eq:Z_fer_relation_forward}
 \begin{aligned}
  Z_{\mathrm{fer}}[\mathbf{u}_f,\mathbf{t}_f] = \frac{1}{N^{L_x+L_y-1}} \sum_{\mathbf{W}_t^A\in \mathcal{G}_{\text{sub}}(\mathbf{W}_t^A)} \left(\prod_{i=1}^{L_x}(u_{f,i}^{y})^{-W_{t,y;i}^{A}}\right)\left(\prod_{j=1}^{L_y}(u_{f,j}^{x})^{-W_{t,x;j}^{A}}\right) Z_{\mathrm{fer}}(A^t,A^{xy}).
 \end{aligned}
\end{equation}
Summing over the multiplicative parity eigenvalues in $\mathbf{u}_f\in\widehat{\mathcal{G}}_{\mathrm{sub}}$ resolves the identity and gives the inverse transform,
\begin{equation}\label{eq:Z_fer_relation_inverse}
 \begin{aligned}
  Z_{\mathrm{fer}}(A^t,A^{xy}) = \sum_{\mathbf{u}_f\in\widehat{\mathcal{G}}_{\mathrm{sub}}(\mathbf{u}_f)} \left(\prod_{i=1}^{L_x}(u_{f,i}^{y})^{W_{t,y;i}^{A}}\right)\left(\prod_{j=1}^{L_y}(u_{f,j}^{x})^{W_{t,x;j}^{A}}\right) Z_{\mathrm{fer}}[\mathbf{u}_f,\mathbf{t}_f].
 \end{aligned}
\end{equation}
In both expressions, the spatial twist sector $\mathbf{t}_f$ is fixed by the spatial holonomies of $A^{xy}$, in direct analogy with eq.~\eqref{eq:W_twist_relation}. This sector specifies the $\mathbb{Z}_N$ para-spin structure of the background spacetime.

\subsection{Boson--parafermion duality with gauge fields}

We now express the sectorwise boson--parafermion duality in terms of background gauge fields. The resulting formulation contains a $(2+1)$d subsystem Arf-type phase for the $\mathbb{Z}_N$ symmetry.

Substituting the sectorwise partition-function equivalence into the inverse Fourier transform of the parafermionic partition function gives
\begin{equation}\label{eq:Z_fer_gauge_expansion}
 \begin{aligned}
  Z_{\mathrm{fer}}(A^t,A^{xy}) &= \sum_{\mathbf{u}_f\in\widehat{\mathcal{G}}_{\mathrm{sub}}(\mathbf{u}_f)} \left(\prod_{i=1}^{L_x}(u_{f,i}^{y})^{W_{t,y;i}^{A}}\right)\left(\prod_{j=1}^{L_y}(u_{f,j}^{x})^{W_{t,x;j}^{A}}\right) Z_{\mathrm{fer}}[\mathbf{u}_f,\mathbf{t}_f] \\
  &= \sum_{\mathbf{u}\in\widehat{\mathcal{G}}_{\mathrm{sub}}(\mathbf{u})} \left(\prod_{i=1}^{L_x}(u_i^{y})^{W_{t,y;i}^{A}}\right)\left(\prod_{j=1}^{L_y}(u_j^{x})^{W_{t,x;j}^{A}}\right) Z_{\mathrm{bos}}[\mathbf{u},\mathbf{t}] \\
  &= \frac{1}{N^{L_x+L_y}} \sum_{\substack{\mathbf{u}\in\widehat{\mathcal{G}}_{\mathrm{sub}}(\mathbf{u}) \\ \mathbf{W}^b_t \in \mathbb{Z}_N^{L_y}\times \mathbb{Z}_N^{L_x}}} \\
  &\quad \times \left(\prod_{i=1}^{L_x}(u_i^{y})^{W_{t,y;i}^{A}-W_{t,y;i}^{b}}\right) \left(\prod_{j=1}^{L_y}(u_j^{x})^{W_{t,x;j}^{A}-W_{t,x;j}^{b}}\right) Z_{\mathrm{bos}}(b^t,b^{xy})\,,
 \end{aligned}
\end{equation}
where the parafermionic twist sector $\mathbf{t}_f$ is fixed by $A$, while the corresponding bosonic twist sector $\mathbf{t}$ is determined for each $\mathbf{u}$ by the inverse of the sector map~\eqref{eq:sector_relations}. The symbol $b$ collects the flat background field
$(b^t,b^{xy})$ generating the temporal and spatial holonomies in the bosonic theory. Notice that the sum is only over the
indicated symmetry sectors and temporal holonomies, while the spatial holonomies are directly related by
    \begin{equation}\label{eq:boson-parafermion-sector-map}
        \omega^{W^A_{x;j}} = u^x_{j+1} \omega^{W^b_{x;j}}(u^x_j)^{-1}\,,\quad \omega^{W^A_{y;i}}=\omega^{W^b_{y;i}}\,,
    \end{equation}
from \eqref{eq:sector_relations}, with the identification
\begin{equation}\label{eq:twist_holonomy_identification}
 \begin{aligned}
  \mathfrak{t}_{f,i+\frac{1}{2}}^y &= W_{y;i}^A, \qquad
  \mathfrak{t}_{f,j+\frac{1}{2}}^x = W_{x;j}^A, \qquad
  t_f^{xy} = \sum_{i=1}^{L_x} W_{y;i}^A
  = \sum_{j=1}^{L_y} W_{x;j}^A \pmod N,\\
  \mathfrak{t}_{i+\frac{1}{2}}^y &= W_{y;i}^b, \qquad
  \mathfrak{t}_{j+\frac{1}{2}}^x = W_{x;j}^b, \qquad
  t^{xy} = \sum_{i=1}^{L_x} W_{y;i}^b
  = \sum_{j=1}^{L_y} W_{x;j}^b \pmod N.
 \end{aligned}
\end{equation}
indicated by \eqref{eq:W_twist_relation} and \eqref{eq:W_constraint}.

In the following, we perform the sum over $\mathbf{u}$. Defining $\Delta W_{t,\mu}\equiv W_{t,\mu}^A-W_{t,\mu}^b$ for $\mu\in\{x,y\}$ and using the global constraint $\prod_{j=1}^{L_y}u_j^x=\prod_{i=1}^{L_x}u_i^y$ to eliminate the redundant variable $u_{L_x}^y$, we obtain
\begin{equation}\label{eq:u_elimination}
 \begin{aligned}
  \left(\prod_{i=1}^{L_x}(u_i^y)^{\Delta W_{t,y;i}}\right)\left(\prod_{j=1}^{L_y}(u_j^x)^{\Delta W_{t,x;j}}\right) 
  = \left(\prod_{i=1}^{L_x-1}(u_i^y)^{\Delta W_{t,y;i}-\Delta W_{t,y;L_x}}\right)\left(\prod_{j=1}^{L_y}(u_j^x)^{E_j}\right),
 \end{aligned}
\end{equation}
where $E_j\equiv\Delta W_{t,x;j}+\Delta W_{t,y;L_x}$. A discrete summation-by-parts identity rewrites the product over $u_j^x$ in terms of the gauge-invariant ratios $u_j^x(u_{j+1}^x)^{-1}$
\begin{equation}\label{eq:discrete_IBP}
 \begin{aligned}
  \prod_{j=1}^{L_y}(u_j^x)^{E_j} &= \left(\prod_{j=1}^{L_y-1} \left(u_j^x(u_{j+1}^x)^{-1}\right)^{\sum_{j'=1}^{j}E_{j'}}\right) \left(u_{L_y}^x\right)^{\sum_{j'=1}^{L_y}E_{j'}}.
 \end{aligned}
\end{equation}
Change summation variables from
$\{u_j^x\}_{j=1}^{L_y}$ to the $L_y-1$ gauge invariant ratios
$r_j:=u_j^x(u_{j+1}^x)^{-1}$ and the residual variable $u_{L_y}^x$.
For fixed ratios, define
\[
 S_j:=\sum_{j'=1}^{j}E_{j'}
 =\sum_{j'=1}^{j}\left(\Delta W_{t,x;j'}+\Delta W_{t,y;L_x}\right).
\]
Then we can rewrite
the character appearing in the third line of
eq.~\eqref{eq:Z_fer_gauge_expansion} as
\begin{equation*}
\begin{aligned}
 \Xi(\mathbf{u};\Delta W_t)
 &:={\prod_{i=1}^{L_x}(u_i^y)^{\Delta W_{t,y;i}}}
   {\prod_{j=1}^{L_y}(u_j^x)^{\Delta W_{t,x;j}}}\\
 &=\left[\prod_{i=1}^{L_x-1}
   (u_i^y)^{\Delta W_{t,y;i}-\Delta W_{t,y;L_x}}\right]
   \left[\prod_{j=1}^{L_y-1}
   \omega^{(W_{x;j}^b-W_{x;j}^A)S_j}\right]
   (u_{L_y}^x)^{S_{L_y}}\,,
\end{aligned}
\end{equation*}
where we used \eqref{eq:boson-parafermion-sector-map}
    \begin{equation}
        r_j=u_j^x (u_{j+1}^x)^{-1}
  =\omega^{\mathfrak{t}_{j+\frac{1}{2}}^x-\mathfrak{t}_{f,j+\frac{1}{2}}^x}
  =\omega^{W_{x;j}^b-W_{x;j}^A}\,.
    \end{equation}

The sum over the allowed symmetry sectors $\mathbf{u}$ can be reorganized into
sums over the $L_y-1$ independent ratios $r_j$, the single residual variable
$u_{L_y}^x$, and the $L_x-1$ independent variables $u_i^y$.
The remaining column charge is fixed by
$u_{L_x}^y=\prod_j u_j^x/\prod_{i=1}^{L_x-1}u_i^y$. Since $Z_{\mathrm{bos}}(b^t,b^{xy})$ depends on the $\mathbf{u}$ only
through $r_j$ and is independent of $u^x_{L_y}$ and $u_i^y$, we can sum over $u^x_{L_y}$ and $u_i^y$ first, which produces $L_x$ Kronecker delta functions. The remaining ratio sums are in one-to-one correspondence with the
sums over the independent spatial holonomies $W_{x;j}^b$ through
$r_j=\omega^{W_{x;j}^b-W_{x;j}^A}$.

To be concrete, for an integer $q$ the character orthogonality gives
\[
 \sum_{u\in\mu_N}u^q=N\,\delta^{(N)}_{q,0},
 \qquad
 \delta^{(N)}_{q,0}=
 \begin{cases}
 1,&q\equiv0\pmod N\,,\\
 0,&q\not\equiv0\pmod N\,,
 \end{cases}
\]
where $\mu_N=\{1,\omega,\dots,\omega^{N-1}\}$. 
Consequently, summing the $L_x-1$ independent $u_i^y$ and the residual
$u_{L_y}^x$ gives
\begin{equation*}
\begin{aligned}
 &\sum_{\substack{u_i^y\in\mu_N\ (i<L_x)\\u_{L_y}^x\in\mu_N}}
 \Xi(\mathbf{u};\Delta W_t)\\
 &\quad=N^{L_x}
 \left[\prod_{i=1}^{L_x-1}
 \delta^{(N)}_{\Delta W_{t,y;i}-\Delta W_{t,y;L_x},0}\right]
 \delta^{(N)}_{S_{L_y},0}
 \prod_{j=1}^{L_y-1}
 \omega^{(W_{x;j}^b-W_{x;j}^A)S_j}\,.
\end{aligned}
\end{equation*}
The two sets of Kronecker delta functions give the first two time-direction
conditions below. Independently, the $y$ part of the spatial sector map in \eqref{eq:boson-parafermion-sector-map} fixes
$W_{y;i}^{b}=W_{y;i}^{A}$. The allowed holonomies therefore obey
\begin{equation}\label{eq:gauge_constraints}
 \begin{aligned}
  \Delta W_{t,y;i} - \Delta W_{t,y;L_x} &\equiv 0 \pmod N,
  \quad i = 1, \dots, L_x - 1, \\
  \sum_{j=1}^{L_y} \left( \Delta W_{t,x;j} + \Delta W_{t,y;L_x} \right) &\equiv 0 \pmod N, \\
  W_{y;i}^{A} - W_{y;i}^{b} &\equiv 0 \pmod N,
  \quad i = 1, \dots, L_x\quad\text{(spatial sector map)}.
 \end{aligned}
\end{equation}

The first two lines of eq.~\eqref{eq:gauge_constraints} follow from time-direction
character sums. The last line follows from the spatial sector map and is not
another orthogonality delta function. The time-direction solutions retain the
uniform cover redundancy~\eqref{eq:W_shift}, which identifies representatives
but does not impose an additional congruence. We now specify the finite
summation domain. Write
\begin{equation}\label{eq:holonomy_domain_coordinates}
\begin{gathered}
 w^b_{x;j}:=W^b_{x;j},\quad w^b_{y;i}:=W^b_{y;i},\qquad
 \tau^b_{x;j}:=W^b_{t,x;j},\quad \tau^b_{y;i}:=W^b_{t,y;i},\\
 \Delta\tau_{x;j}:=\tau^A_{x;j}-\tau^b_{x;j},\qquad
 \Delta\tau_{y;i}:=\tau^A_{y;i}-\tau^b_{y;i}.
\end{gathered}
\end{equation}
The allowed spatial tuple and the time-direction cover are, respectively,
\begin{align}
 \mathcal S_A:=\Bigl\{(w_x^b,w_y^b)\in
 &\mathbb{Z}_N^{L_y}\times\mathbb{Z}_N^{L_x}\ \Big|\
 w^b_{y;i}=w^A_{y;i}\ \forall i,\ 
 \sum_{j=1}^{L_y}w^b_{x;j}=\sum_{i=1}^{L_x}w^A_{y;i}\Bigr\},
 \label{eq:spatial_holonomy_domain}\\
 \mathcal T_A^{\rm cov}:=\Bigl\{(\tau_x^b,\tau_y^b)\in
 &\mathbb{Z}_N^{L_y}\times\mathbb{Z}_N^{L_x}\ \Big|\
 \Delta\tau_{y;i}=\Delta\tau_{y;L_x}\ (i<L_x),\nonumber\\[-2mm]
 &\hspace{43mm}
 \sum_{j=1}^{L_y}(\Delta\tau_{x;j}+\Delta\tau_{y;L_x})=0\Bigr\}.
 \label{eq:temporal_holonomy_cover}
\end{align}
In the first line, we have rewritten the summation over $r_j$ in terms of $w^b_{x;j}$. The equality of the two spatial sums is the common-corner condition already
encoded in eq.~\eqref{eq:W_constraint}.  All $L_x$ variables $w_{y;i}^b$ are
fixed to the corresponding values of $A$ and therefore contribute one allowed
$y$ tuple. Of the $L_y$ variables $w_{x;j}^b$, the first $L_y-1$ may be chosen
freely and the last is fixed by the common-corner condition. Hence
$|\mathcal S_A|=N^{L_x+L_y-L_x-1}=N^{L_y-1}$.
We use the Cartesian holonomy domain
\begin{equation}\label{eq:B_A_cov_explicit}
 \mathcal B_A^{\rm cov}:=\mathcal S_A\times\mathcal T_A^{\rm cov}.
\end{equation}
The time-direction cover contains $L_x+L_y$ variables subject to $L_x$
independent congruence conditions in
eq.~\eqref{eq:temporal_holonomy_cover}. Hence it has $L_y$ independent
$\mathbb Z_N$ components and
$|\mathcal T_A^{\rm cov}|=N^{L_y}$.
These representatives have the uniform redundancy
\begin{equation}\label{eq:temporal_cover_redundancy}
 \begin{aligned}
  \tau_{x;j}^b&\mapsto\tau_{x;j}^b+m,
  &\qquad j&=1,\ldots,L_y,\\
  \tau_{y;i}^b&\mapsto\tau_{y;i}^b-m,
  &\qquad i&=1,\ldots,L_x,
 \end{aligned}
 \qquad m\in\mathbb Z_N .
\end{equation}
so its quotient has $N^{L_y-1}$ elements. In the duality relation below, the
symbol $b$ therefore denotes precisely a tuple in
eq.~\eqref{eq:B_A_cov_explicit}, not a complete local background-field
configuration.

The time-direction constraints determine the combination of holonomies appearing
in $E_j$. Define
\begin{equation}\label{eq:Wtilde_def}
    \widetilde{W}_{t;L_x,j} \equiv W_{t,x;j} + W_{t,y;L_x} \pmod N\,,
\end{equation}
where $E_j$ and $S_j$ are written as
\[
 E_j=\widetilde W_{t;L_x,j}^{A}
     -\widetilde W_{t;L_x,j}^{b},
 \quad
 S_j=\sum_{j'=1}^j E_{j'}=\sum_{j'=1}^{j}
 \left(\widetilde W_{t;L_x,j'}^{A}
      -\widetilde W_{t;L_x,j'}^{b}\right).
\]
The second time-direction condition in eq.~\eqref{eq:gauge_constraints} is precisely
$S_{L_y}=0$, so the residual factor $(u_{L_y}^x)^{S_{L_y}}$ disappears. The
remaining ratios are replaced using
$r_j=\omega^{W_{x;j}^b-W_{x;j}^A}$, producing the phase displayed below.
Finally, the original factor $N^{-(L_x+L_y)}$ in
eq.~\eqref{eq:Z_fer_gauge_expansion} is multiplied by $N^{L_x}$ from the
$L_x-1$ sums over $u_i^y$ and the one sum over $u_{L_y}^x$. The remaining
normalization is therefore $N^{-L_y}$. Imposing the explicit
domain~\eqref{eq:B_A_cov_explicit} yields
\begin{equation}\label{eq:boson_parafermion_duality}
 \begin{aligned}
  Z_{\mathrm{fer}}(A^t,A^{xy}) = \frac{1}{N^{L_y}} \sum_{b\in\mathcal B_A^{\rm cov}} \left( \prod_{j=1}^{L_y-1} \omega^{(W_{x;j}^{b}-W_{x;j}^{A}) \sum_{j'=1}^{j} (\widetilde{W}_{t;L_x,j'}^{A}-\widetilde{W}_{t;L_x,j'}^{b})} \right) Z_{\mathrm{bos}}(b^t,b^{xy}).
\end{aligned}
\end{equation}
The integrand is invariant under the one-parameter time-direction redundancy, so the
same result can be written
\begin{equation}\label{eq:gauge_sum_measure}
 \frac{1}{N^{L_y}}\sum_{b\in\mathcal B_A^{\rm cov}}
 =\frac{1}{N^{L_y-1}}\sum_{[b]\in\mathcal B_A},
\end{equation}
where $\mathcal B_A=\mathcal S_A\times
(\mathcal T_A^{\rm cov}/\mathbb{Z}_N)$ and the equality is understood on the
invariant integrand.
\paragraph{Row-product form of the kernel.}
The phase in eq.~\eqref{eq:boson_parafermion_duality} factorizes over the rows of the lattice. For a difference background $C=A-b$ on the support of the constraints~\eqref{eq:gauge_constraints}, write
\begin{equation}\label{eq:row_variables}
 x_j:=W^C_{x;j},\qquad
 \tau_j:=\widetilde W^C_{t;L_x,j},\qquad
 t_j:=\sum_{k=1}^{j-1}x_k,\qquad j=1,\ldots,L_y.
\end{equation}
By the decomposition~\eqref{eq:W_decompose}, $\tau_j=W^C_{t;L_x,j}$ is the time-direction holonomy of $C$ at the site $(L_x,j)$ of the reference column. Since $x_j=\mathfrak t^{x}_{j+\frac12}$ for the twist labels of $C$, the variable $t_j$ is the row twist of row $j$ measured relative to row $1$, with $t_1=0$. On the support, $\sum_jx_j=0$ follows from $W^C_{y;i}=0$ and the common-corner condition, and $\sum_j\tau_j=0$ is the second time-direction condition in eq.~\eqref{eq:gauge_constraints}. Exchanging the order of the two sums in the exponent and using $\sum_jx_j=0$ gives
\begin{equation}\label{eq:prefix_to_rows}
 \sum_{j=1}^{L_y-1}x_j\sum_{k=1}^{j}\tau_k
 =\sum_{k=1}^{L_y-1}\tau_k\sum_{j=k}^{L_y-1}x_j
 =-\sum_{k=1}^{L_y-1}\tau_k\,(t_k+x_{L_y})
 =-\sum_{k=1}^{L_y}t_k\tau_k\pmod N .
\end{equation}
In the last step we added the vanishing term $-\tau_{L_y}(t_{L_y}+x_{L_y})=-\tau_{L_y}\sum_jx_j$ and used $x_{L_y}\sum_k\tau_k=0$. Since the exponent in eq.~\eqref{eq:boson_parafermion_duality} is $-\sum_{j<L_y}x_j\sum_{k\le j}\tau_k$, the duality becomes
\begin{equation}\label{eq:boson_parafermion_duality_rows}
 Z_{\mathrm{fer}}(A^t,A^{xy})
 =\frac{1}{N^{L_y}}\sum_{b\in\mathcal B_A^{\rm cov}}
 \left(\prod_{j=1}^{L_y}\omega^{\,t^C_j\,\tau^C_j}\right)
 Z_{\mathrm{bos}}(b^t,b^{xy}),\qquad C=A-b,
\end{equation}
or, compactly,
\begin{equation}\label{eq:boson_parafermion_duality_compact}
 Z_{\mathrm{fer}}(A^t,A^{xy})
 =\frac{1}{N^{L_y}}\sum_{b\in\mathcal B_A^{\rm cov}}
 \omega^{\operatorname{Arf}_{L_x,L_y}(A-b)}\,
 Z_{\mathrm{bos}}(b^t,b^{xy}),
\end{equation}
with the subsystem Arf-type phase defined in eq.~\eqref{eq:subsystem_arf_def} below. Each factor $\omega^{t_j\tau_j}$ is the $(1+1)$d weight $\omega^{\operatorname{Arf}_L}$ of eq.~\eqref{eq:1d_duality}, with the same sign, evaluated on the row twist and the time-direction holonomy of row $j$. The rows are coupled only through the global constraints that define the summation domain~\eqref{eq:B_A_cov_explicit}. This structure reflects the row-major string: within each row, it reduces to the one-dimensional string of section~\ref{subsec:1d_FK}, dressed by complete rows (see section~\ref{subsec:1d_to_2d}). The sum domain is eq.~\eqref{eq:B_A_cov_explicit}; its spatial and time-direction pieces are eqs.~\eqref{eq:spatial_holonomy_domain} and \eqref{eq:temporal_holonomy_cover}, and its cover/quotient measure is eq.~\eqref{eq:gauge_sum_measure}.

\paragraph{Direct derivation from the row structure.} The row structure~\eqref{eq:klein_decomposition} also yields eq.~\eqref{eq:boson_parafermion_duality_rows} without the prefix sums. Write the parafermionic backgrounds through the row twists $t^A_j$, with $t^A_1=0$, and the time-direction holonomies $\alpha^A_j:=W^A_{t,x;j}$ and $\beta^A_i:=W^A_{t,y;i}$. The column part of the sector map is trivial, and its row part is $t^x_j=t^A_j-a_j$ with $u^x_j=\omega^{a_j}$. Shifting the bosonic row twists by the constant $a_1$, which a subsystem-symmetric Hamiltonian does not see, the bosonic row twists $t^b_j:=t^A_j-a_j+a_1$ obey $t^b_1=0$, and $a_j=a_1+t^C_j$ with $t^C_j=t^A_j-t^b_j$. The inverse Fourier transform on the parafermionic side, the sector identity, and the forward transform on the bosonic side then produce the character
\begin{equation*}
 \prod_{i=1}^{L_x}(u^y_i)^{\beta^C_i}\prod_{j=1}^{L_y}\omega^{(a_1+t^C_j)\,\alpha^C_j},\qquad
 \prod_iu^y_i=\omega^{\sum_j(a_1+t^C_j)} .
\end{equation*}
Eliminating $u^y_{L_x}$ with the global constraint and summing over the $L_x-1$ independent $u^y_i$ sets all $\beta^C_i$ equal to a common value $\beta$ and leaves $\prod_j\omega^{(a_1+t^C_j)(\alpha^C_j+\beta)}$. The sum over $a_1$ then imposes $\sum_j(\alpha^C_j+\beta)=0$. With $\tau^C_j=\alpha^C_j+\beta=\widetilde W^C_{t;L_x,j}$, the surviving phase is $\prod_j\omega^{t^C_j\tau^C_j}$, the normalization is $N^{L_x}\cdot N^{-(L_x+L_y)}=N^{-L_y}$, and the remaining sums run over $\mathcal B^{\rm cov}_A$. In this derivation, the column charges act as spectators that enforce equal $\beta^C_i$, and the global relation $\prod_ju^x_j=\prod_iu^y_i$ produces $\sum_j\tau^C_j=0$; these are the only couplings between rows.

For $\mathrm{FK}_x$, the sector map fixes $W_{y;i}^b=W_{y;i}^A$.
The Fourier sum pairs row twists with temporal holonomies and uses
the cover measure $N^{-L_y}$. The domain and measure are fixed by
eqs.~\eqref{eq:B_A_cov_explicit} and~\eqref{eq:gauge_sum_measure}.
Exchanging the axes gives the same identity for $\mathrm{FK}_y$.

\subsection{Subsystem \texorpdfstring{$\mathbb{Z}_N^F$}{ZFN} Arf-type phase in \texorpdfstring{$(2+1)$d}{(2+1)d}}

Motivated by eq.~\eqref{eq:boson_parafermion_duality_rows}, we define, for a background $A$, the row twists $t^A_j:=\sum_{k=1}^{j-1}W^A_{x;k}$ and the subsystem Arf-type phase
\begin{equation}\label{eq:subsystem_arf_def}
\operatorname{Arf}_{L_x,L_y}(A^t,A^{xy}) := \sum_{j=1}^{L_y} t^A_j\,\widetilde{W}_{t;L_x,j}^A \pmod N,
\end{equation}
where
$\widetilde{W}_{t;L_x,j}^A\equiv
W_{t,x;j}^A+W_{t,y;L_x}^A$.
By eq.~\eqref{eq:prefix_to_rows}, on the constrained locus specified below it equals $-\sum_{j=1}^{L_y-1}W^A_{x;j}\sum_{j'=1}^{j}\widetilde W^A_{t;L_x,j'}$, which is the prefix-sum form in which the phase first appears in eq.~\eqref{eq:boson_parafermion_duality}. We fix the overall sign so that the duality kernel is $\omega^{+\operatorname{Arf}}$, as in the $(1+1)$d relation~\eqref{eq:1d_duality}. With this convention, the subsystem phase is a sum of $(1+1)$d Arf-type phases~\eqref{eq:1d_arf_def}, one for each row:
\begin{equation}\label{eq:arf_row_sum}
 \operatorname{Arf}_{L_x,L_y}(A^t,A^{xy})
 =\sum_{j=1}^{L_y}\operatorname{Arf}_{L_x}\bigl(t^A_j,\widetilde W^A_{t;L_x,j}\bigr),
 \qquad
 \operatorname{Arf}_{L}(x,\tau):=x\tau .
\end{equation}
For $N=2$, where the overall sign is immaterial, the exponentiated expression is a product of ordinary $(1+1)$d spin-structure Arf invariants along the rows and reduces to the subsystem Arf kernel of \cite{Cao:2022lig}, which is built from such phases along the chosen foliation. Since each row contributes the $(1+1)$d kernel with the same sign, the dictionaries to the conventions of refs.~\cite{Yao:2020dqx,Duan:2023ZN} given in section~\ref{subsec:1d_arf} apply to each factor in eq.~\eqref{eq:arf_row_sum}, with $(W_x,W_t)$ replaced by the row data $(t^A_j,\widetilde W^A_{t;L_x,j})$. For $N>2$, the formula
does not define an ordinary spin-structure Arf invariant. We use the term
``$\mathbb{Z}_N$ Arf-type phase'' because the same exponent supplies the
finite Fourier kernel for parafermionization. Algebraically, it is a
$\mathbb{Z}_N$-valued quadratic function on a constrained holonomy module,
as shown below.

In eq.~\eqref{eq:subsystem_arf_def}, $A$ is a generic argument of the quadratic function. In the duality sum the argument is the difference $C=A-b$, whose support conditions are
\begin{align}
W_{t,y;i}^C - W_{t,y;L_x}^C &\equiv 0 \pmod N, \quad i = 1, \dots, L_x - 1, \nonumber \\
\sum_{j=1}^{L_y} \widetilde{W}_{t;L_x,j}^C &\equiv 0 \pmod N, \\
W_{y;i}^C &\equiv 0 \pmod N, \quad i = 1, \dots, L_x. \nonumber
\end{align}
The temporal conditions follow from character orthogonality; the spatial condition follows from the matched twist sectors. Together they are eq.~\eqref{eq:gauge_constraints}. A pair $(A,b)$ outside this support does not contribute to the transform. This does not require the external background $A$ itself to satisfy the homogeneous conditions: the allowed $b$ depend on $A$. When discussing the quadratic function on its own below, its generic argument is understood to lie on the corresponding constrained locus.

The invariant has the following properties:

\begin{enumerate}
    \item \textbf{Holonomy representation:} The generalized $\mathbb{Z}_N$ Arf-type phase is expressed through discrete gauge-field holonomies around noncontractible lattice cycles.

    \item \textbf{String direction.} The kernel pairs holonomies
    row by row for $\mathrm{FK}_x$ and column by column for
    $\mathrm{FK}_y$.

    \item \textbf{Reference choices:} On the constrained locus, the choice of reference row and reference column is immaterial. Shifting all row twists by a common constant changes $\operatorname{Arf}_{L_x,L_y}$ by that constant times $\sum_j\widetilde W_{t;L_x,j}=0$, and the time-direction constraints set all $W_{t,y;i}$ equal.
\end{enumerate}

\subsubsection{Subsystem parafermionization kernel and quadratic refinement}
\label{subsec:quadratic_refinement}

We now state precisely in what sense the exponent in
eq.~\eqref{eq:subsystem_arf_def} is quadratic. Let $C=A-b$ be a difference
background on the support of the constraints in
eq.~\eqref{eq:gauge_constraints}, and use the variables of eq.~\eqref{eq:row_variables},
\begin{equation}\label{eq:reduced_holonomy_coordinates}
 x_j=W_{x;j}^{C},\qquad
 \tau_j=\widetilde W_{t;L_x,j}^{C},\qquad
 \sum_{j=1}^{L_y}x_j=\sum_{j=1}^{L_y}\tau_j=0\pmod N.
\end{equation}
The relevant $\mathbb Z_N$ module is therefore
\begin{equation}\label{eq:holonomy_module}
 \mathsf V_{L_y}:=
 \left\{(x,\tau)\in
 \mathbb Z_N^{L_y}\oplus\mathbb Z_N^{L_y}
 \;\middle|\;
 \sum_jx_j=\sum_j\tau_j=0\right\}.
\end{equation}
For $v=(x,\tau)\in\mathsf V_{L_y}$, define
\begin{equation}\label{eq:q_kernel}
 \mathcal Q_{L_y}(v):=
 \sum_{j=1}^{L_y}t_j(x)\,\tau_j
 \pmod N,\qquad t_j(x):=\sum_{k=1}^{j-1}x_k,
 \qquad
 \operatorname{Arf}_{L_x,L_y}(C):=\mathcal Q_{L_y}(v).
\end{equation}
The second notation is retained to facilitate comparison with the $N=2$
subsystem Arf kernel. It does not identify $\mathcal Q_{L_y}$ with the classical Arf
invariant when $N>2$. Related general-$N$ parafermionization and para-fusion
structures are discussed in
refs.~\cite{Yao:2020dqx,Duan:2023ZN,Chen:2023ParaFusion}; the additional
feature here is the constrained subsystem holonomy module.

\paragraph{Quadratic refinement and nondegeneracy.}
For every integer $N\geq2$, including even and composite $N$, $\mathcal Q_{L_y}$ is a
homogeneous quadratic refinement:
\begin{align}
 &\mathcal Q_{L_y}(a v)=a^2\mathcal Q_{L_y}(v),
 \quad \quad a\in\mathbb Z_N,
 \label{eq:q_homogeneity}\\
 &\mathcal Q_{L_y}(v+w)-\mathcal Q_{L_y}(v)-\mathcal Q_{L_y}(w)
 =\mathsf B_{L_y}(v,w),
 \label{eq:q_polarization}
\end{align}
where
\begin{equation}\label{eq:q_bilinear}
 \mathsf B_{L_y}\bigl((x,\tau),(x',\tau')\bigr)
 =
 \sum_{j=1}^{L_y}\Bigl(
 t_j(x)\,\tau'_j+
 t_j(x')\,\tau_j\Bigr).
\end{equation}
Both relations follow from the bilinearity of $t_j(x)\tau_j$. The row variables also make the nondegeneracy manifest. The map $x\mapsto(t_2,\ldots,t_{L_y})$ is an isomorphism from $\{x\in\mathbb Z_N^{L_y}\mid\sum_jx_j=0\}$ onto $\mathbb Z_N^{L_y-1}$, with inverse $x_k=t_{k+1}-t_k$ for $k<L_y$ and $x_{L_y}=-t_{L_y}$. Similarly, $\tau\mapsto(\tau_2,\ldots,\tau_{L_y})$ is an isomorphism, with $\tau_1=-\sum_{j\geq2}\tau_j$. Since $t_1=0$,
\begin{equation}\label{eq:q_hyperbolic}
 \mathcal Q_{L_y}(v)=\sum_{j=2}^{L_y}t_j\,\tau_j .
\end{equation}
Thus $(\mathsf V_{L_y},\mathcal Q_{L_y})$ is isomorphic to the orthogonal sum of $L_y-1$ copies of the $(1+1)$d kernel $(\mathbb Z_N^2,x\tau)$ of section~\ref{subsec:1d_arf}. Its polarization is the corresponding sum of hyperbolic forms, whose matrix has unit determinant over $\mathbb Z_N$. The form is therefore nondegenerate for any $N$, and the argument does not require division by $2$ or assume that $N$ is prime.

\paragraph{Independence of representatives and of the starting row.}
The phase $\omega^{\mathcal Q_{L_y}}$ is unchanged by the time-direction decomposition redundancy, a change of reference column, a cyclic change of the starting row of the row-major ordering, and a periodic local gauge transformation. The kernel depends on the time-direction holonomies through
$\tau_j=W_{t,x;j}+W_{t,y;i_0}$. The cover shift in
eq.~\eqref{eq:W_shift} leaves this combination unchanged. Moreover, the
time-direction constraints set all $W_{t,y;i}$ equal, so the result does not depend
on the reference column $i_0$. Because $\sum_jx_j=0$, the row twists are well defined cyclically, $t_{j+L_y}=t_j$. Starting the row-major ordering at row $j_0$ instead of row $1$ replaces $t_j$ by $t_j-t_{j_0}$ and therefore changes $\mathcal Q_{L_y}$ by $-t_{j_0}\sum_j\tau_j=0$. The phase is also unchanged under periodic gauge transformations because the holonomies are gauge invariant.

\subsubsection{Layer decomposition of the kernel}

Set $m=L_y$ and use the coordinates of eq.~\eqref{eq:q_hyperbolic}.
Keep $(t_j,\tau_j)$ for $2\le j\le m$, append
$(t_{m+1},\tau_{m+1})=(r,\sigma)$, and set
$\tau'_1=\tau_1-\sigma$. With $t_1=0$ and $x$ reconstructed by cyclic
differences, both holonomy sums still vanish. The added pair
contributes $r\sigma$, so the quadratic modules obey
\begin{equation}\label{eq:foliation_result}
  (\mathsf V_{m+1},\mathcal Q_{m+1})
  \cong (\mathsf V_m,\mathcal Q_m)\perp(\mathbb Z_N^2,r\sigma).
\end{equation}
Thus each extra row adds one hyperbolic plane, the quadratic form
of the one-dimensional kernel~\eqref{eq:1d_arf_def}. At $N=2$ this
is the layer structure of the subsystem Arf phase~\cite{Cao:2022lig}.

\subsection{Summary: from the chain to the subsystem lattice}
\label{subsec:1d_to_2d}

Each ingredient of section~\ref{sec:duality_1d} has a counterpart in the construction above. We collect here the points that change in the subsystem setting.

\paragraph{Symmetry and twists:} The single generator $U$ is replaced by the row and column generators $U_j^x$ and $U_i^y$, subject to the global relation~\eqref{eq.2a}. The minimal symmetric coupling is no longer a bond but a plaquette, which is the product of a bond on row $j$ and the conjugate bond on row $j+1$:
\begin{equation}\label{eq:1d_plaquette_as_bonds}
    W_{i+\frac12,j+\frac12}=\big(Z_{i,j}Z_{i+1,j}^\dagger\big)\big(Z_{i,j+1}Z_{i+1,j+1}^\dagger\big)^\dagger\,.
\end{equation}
A uniform shift of the row twists, $t_j^x\to t_j^x+a$, therefore cancels between the two bonds. Only the twist differences $\mathfrak t^x_{j+\frac12}$ and $\mathfrak t^y_{i+\frac12}$ are physical in two dimensions, whereas the single twist $t$ is physical in one dimension.

\paragraph{The string:} Restricted to row $j$, the row-major string of eq.~\eqref{eq:gamma_map} is the one-dimensional string~\eqref{eq:1d_FK}, dressed by the Klein factor $\prod_{j'<j}U^x_{j'}$ of all complete rows below. This factor commutes with every operator on row $j$. Within a row, the two-dimensional parafermions therefore obey the one-dimensional relations~\eqref{eq:1d_gamma_relations} and the bond dictionary~\eqref{eq:1d_dictionary}. Applying the bond dictionary to the two factors in eq.~\eqref{eq:1d_plaquette_as_bonds} and reordering the operators on row $j+1$ produces the factor $\omega$ in the four-parafermion image $\omega\gamma'_{i,j}\gamma^\dagger_{i+1,j}\gamma'^\dagger_{i,j+1}\gamma_{i+1,j+1}$ of the plaquette. The Klein factors make parafermions on different rows para-commute according to the order~\eqref{eq:para_order}.

\paragraph{Boundary conditions:} Wrapping the string around row $j$ produces $U^x_j$, exactly as $U$ in eq.~\eqref{eq:1d_mapped_bc}. The $x$ part of the sector map~\eqref{eq:sector_relations}, $\omega^{t^x_{f,j}}=u^x_j\,\omega^{t^x_j}$, is a row-by-row copy of eq.~\eqref{eq:1d_sector_map}. The seam coefficient $\omega^{\mathfrak t^x_{f,j+\frac12}-1}$ in eq.~\eqref{eq:H_Pfer_sector} combines the one-dimensional seam coefficient $\omega^{-t^x_{f,j}-1}$ of row $j$, the conjugate coefficient of row $j+1$, and the reordering factor $\omega^{-1}$. The winding in the $y$ direction has no one-dimensional analogue. It passes through complete rows and therefore produces the total row charge $\prod_ku^x_k$, which shifts all raw $y$-twists uniformly, as in eq.~\eqref{eq:sector_relations}, and leaves the corner twist and the twist differences unchanged, $t_f^{xy}=t^{xy}$ and $\mathfrak{t}^y_{f,i+\frac12}=\mathfrak{t}^y_{i+\frac12}$.

\paragraph{Kernel.} Equation~\eqref{eq:boson_parafermion_duality_rows}
pairs the row twist $t_j$ and the temporal holonomy $\tau_j$ in the
one-dimensional weight $\omega^{t_j\tau_j}$. The global constraints
restrict the holonomy sum to the domain in
eq.~\eqref{eq:B_A_cov_explicit}. On the difference variables the
quadratic form decomposes as in eq.~\eqref{eq:foliation_result}.

\section{Subsystem Kramers--Wannier duality operators and defects in \texorpdfstring{$(2+1)$d}{(2+1)d} lattice systems}
\label{sec:KW_duality}

In this section, we study subsystem Kramers--Wannier (KW) duality
for a lattice theory $\mathfrak{T}_{\mathrm{sub}}$ with
$\mathbb{Z}_N$ subsystem symmetry. The duality map
between the original and dual lattices exchanges the roles of the on-site operators $X$ and the plaquette operators $W$. We then
introduce the corresponding duality interfaces and derive
their fusion rules. For $N=2$, related subsystem KW and Kennedy--Tasaki maps, their action on symmetry--twist sectors, and the fusion algebra of the duality operator were studied in ref.~\cite{Maity:2025web}; here we treat general $N$.

\subsection{Subsystem \texorpdfstring{$\mathbb{Z}_N$}{ZN} symmetry and twist operators}
\label{sec:KW_twists}

We follow the same conventions for the $\mathbb{Z}_N$ clock variables established in section~\ref{sec.1}.  On the infinite lattice, the subsystem symmetry is generated by clock operators along every row and column,
\begin{equation}
U_j^x = \prod_{i' \in \mathbb{Z}} X_{i',j}, \quad U_i^y = \prod_{j' \in \mathbb{Z}} X_{i,j'}, \quad (i, j \in \mathbb{Z})\,, \label{eq:3.1_Zn}
\end{equation}
with $(U_j^x)^N=(U_i^y)^N=1$, and their eigenvalues $u_j^x,u_i^y$ are $N$th roots of unity. For a Hamiltonian commuting with these generators, they are topological along the time direction and their insertions can be shifted in time. On the other hand, they are rigid along the spatial direction, and their spatial supports remain tied to particular rows and columns.

On a finite torus of size $L_x \times L_y$, the generators obey a single global relation
\begin{equation}
\left( \prod_{i=1}^{L_x} (U_i^y)^{-1} \right) \prod_{j=1}^{L_y} U_j^x = 1, \label{eq:3.2_Zn}
\end{equation}
where the shift operators cancel at each site. Therefore we have $L_x+L_y-1$ independent generators and hence $N^{L_x+L_y-1}$ symmetry sectors. The subsystem symmetry group has the following presentation, with all generators commuting:
\begin{equation}
\begin{aligned}
\mathbb{Z}_N^{\text{sub}}=\big\{ U_i^y,U_j^x \ \big|\ 
&(U_j^x)^N=(U_i^y)^N=1, \\
&\left( \prod_{i=1}^{L_x} (U_i^y)^{-1} \right)\prod_{j=1}^{L_y}U_j^x=1,\quad
i=1,\dots,L_x,\ j=1,\dots,L_y
\big\}\,.
\end{aligned}\label{eq:3.3_Zn}
\end{equation}

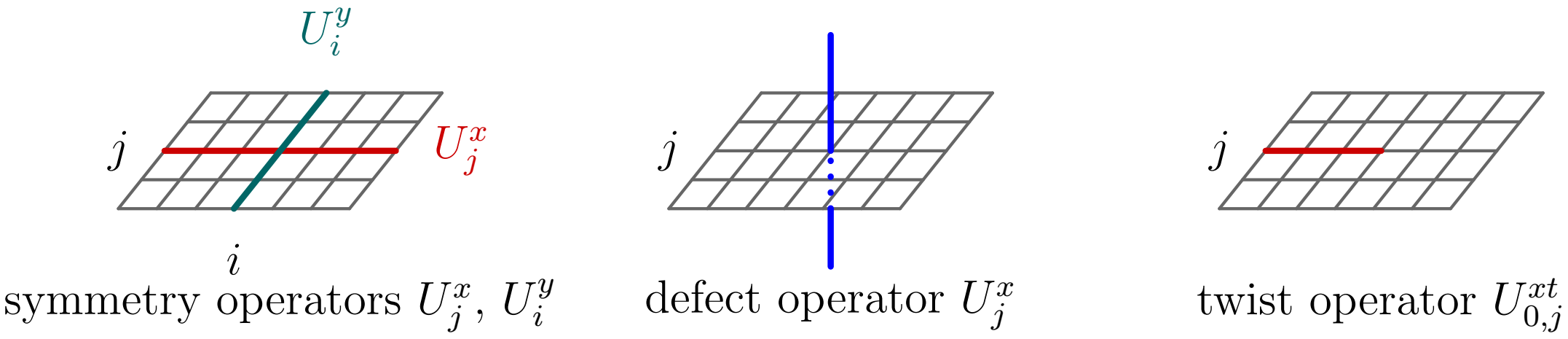
\begin{figure}[htbp]
    \centering
\begin{tikzpicture}[
    x={(0.35cm,0cm)},
    y={(0.21cm,0.2625cm)},
    line cap=round,
    font=\normalsize
]
    \tikzset{lattice/.pic={
        \foreach \x in {0,...,6} {
            \draw[thick,black!60] (\x,0) -- (\x,4);
        }
        \foreach \y in {0,...,4} {
            \draw[thick,black!60] (0,\y) -- (6,\y);
        }
    }}

    \begin{scope}
        \pic {lattice};

        \draw[red!80!black,line width=1.6pt]
            (0,2) -- (6,2)
            node[right=5pt] {$U^x_j$};

        \draw[teal!80!black,line width=1.6pt]
            (3,0) -- (3,4)
            node[above=5pt] {$U^y_i$};

        \node[left=5pt] at (0,2) {$j$};
        \node[below=5pt] at (3,0) {$i$};

        \node at ([yshift=-1.4cm]3,2)
            {symmetry operators $U^x_j,\,U^y_i$};
    \end{scope}

    \begin{scope}[xshift=5cm]
        \pic {lattice};
        \coordinate (D) at (3,2);

        \draw[blue,line width=1.6pt]
            ([yshift=-1.05cm]D)
            -- ([yshift=-0.525cm]D);

        \draw[blue,line width=1.6pt,
              dash pattern=on 0pt off 4pt]
            ([yshift=-0.525cm]D) -- (D);

        \draw[blue,line width=1.6pt]
            (D) -- ([yshift=1.05cm]D);

        \node[left=5pt] at (0,2) {$j$};

        \node at ([yshift=-1.4cm]3,2)
            {defect operator $U^x_j$};
    \end{scope}

    \begin{scope}[xshift=10cm]
        \pic {lattice};

        \draw[red!80!black,line width=1.6pt]
            (0,2) -- (3,2);

        \node[left=5pt] at (0,2) {$j$};

        \node at ([yshift=-1.4cm]3,2)
            {twist operator $U^{xt}_{0,j}$};
    \end{scope}
\end{tikzpicture}
    \caption{Subsystem $\mathbb{Z}_N$ symmetry operators, defect operators, and twist operators on the lattice.}
    \label{fig:sym_defect_twist}
\end{figure}

The subsystem $\mathbb{Z}_N$ defects are extended along the temporal direction and are spatially localized. On an infinite square lattice, they are created by the half-line twist operators
\begin{equation}
U_{0,j}^{xt} = \prod_{i' \le 0} X_{i',j}, \quad U_{i,0}^{yt} = \prod_{j' \le 0} X_{i,j'}\,.
\label{eq:3.4_Zn}
\end{equation}
The twist operators are invertible and obey $(U_{0,j}^{xt})^\dagger \times U_{0,j}^{xt} = (U_{i,0}^{yt})^\dagger \times U_{i,0}^{yt} = 1$, and their mobilities are also restricted along the spatial direction. For example, since $U_{1,j}^{xt}=U_{0,j}^{xt}X_{1,j}$, a local unitary operator moves the endpoint along the $x$ direction, and thus the defect created by $U_{0,j}^{xt}$ is mobile along the $x$ direction. By contrast, moving the half-line to the adjacent row changes the twist by $\prod_{i\le0}X_{i,j}^{-1}X_{i,j+1}$, which has infinite support, so the defect is not mobile along the $y$ direction. The same reasoning applies to $U_{i,0}^{yt}$. See Figure~\ref{fig:sym_defect_twist} for an illustration of the symmetry, defect, and twist operators.

On a finite square lattice, inserting a defect changes the boundary conditions, specified by $t_j^x,t_i^y,t^{xy}\in\mathbb{Z}_N$ introduced in \eqref{eq:bosonic_twisted_bc}, labeling the twists along the $j$th row, the $i$th column, and at the corner, respectively. Moreover, the boundary couplings of the local plaquette clock Hamiltonian considered here depend only on the twist differences $\{\mathfrak{t}_{j+\frac{1}{2}}^x := t_{j+1}^x - t_j^x \pmod N, \mathfrak{t}_{i+\frac{1}{2}}^y := t_{i+1}^y - t_i^y \pmod N\}$. These differences obey the constraint $\sum_{j=1}^{L_y} \mathfrak{t}_{j+\frac{1}{2}}^x = \sum_{i=1}^{L_x} \mathfrak{t}_{i+\frac{1}{2}}^y = t^{xy} \pmod N$ as stated in \eqref{eq:bosonic_twist_sum}, and hence contain only $L_x+L_y-1$ independent twist variables. 

The Hilbert spaces decompose into symmetry--twist sectors labeled by symmetry operator eigenvalues $(u_j^x,u_i^y)$ satisfying $\left(\prod_i u_i^y\right)^{-1}\prod_j u_j^x=1$, and twist variables $(\mathfrak{t}_{j+\frac{1}{2}}^x,\mathfrak{t}_{i+\frac{1}{2}}^y)$ constrained by $\sum_{j=1}^{L_y} \mathfrak{t}_{j+\frac{1}{2}}^x = \sum_{i=1}^{L_x} \mathfrak{t}_{i+\frac{1}{2}}^y = t^{xy} \pmod N$. Therefore one has $N^{L_x+L_y-1}$ independent symmetry sectors and twist sectors, respectively. Altogether, there are $N^{2(L_x+L_y-1)}$ symmetry--twist sectors labeled by the quartet $(u_j^x,u_i^y,\mathfrak{t}_{j+\frac{1}{2}}^x,\mathfrak{t}_{i+\frac{1}{2}}^y)$.

\subsection{Generalized subsystem KW duality operators}

The subsystem KW transformation maps the clock variables $\{s_{i,j}\}$ on the original square lattice to variables $\{\hat{s}_{i+\frac{1}{2},j+\frac{1}{2}}\}$ on the dual lattice, as shown below
\begin{equation*}
    \begin{tikzpicture}
        \draw[thick, dotted, red] (0.5,0) -- (0.5, 3.5);
        \draw[thick, dotted, red] (1.5,0) -- (1.5, 3.5);
        \draw[thick, dotted, red] (2.5,0) -- (2.5, 3.5);
        \draw[thick] (1,0) -- (1, 3.5);
        \draw[thick] (2,0) -- (2, 3.5);
        \draw[thick] (3,0) -- (3, 3.5);
        \draw[thick, dotted, red] (0,0.5) -- (3.5, 0.5);
        \draw[thick, dotted, red] (0,1.5) -- (3.5, 1.5);
        \draw[thick, dotted, red] (0,2.5) -- (3.5, 2.5);
        \draw[thick] (0,1) -- (3.5, 1);
        \draw[thick] (0,2) -- (3.5, 2);
        \draw[thick] (0,3) -- (3.5, 3);
        \node[below] at (1,0) {$\scriptstyle i-1$};
        \node[below] at (2,0) {$\scriptstyle i$};
        \node[below] at (3,0) {$\scriptstyle i+1$};
        \node[left] at (0,1) {$\scriptstyle j-1$};
        \node[left] at (0,2) {$\scriptstyle j$};
        \node[left] at (0,3) {$\scriptstyle j+1$};
        \node[right] at (3.5,0.5) {\color{red}$\scriptstyle j-1-\frac{1}{2}$};
        \node[right] at (3.5,1.5) {\color{red}$\scriptstyle j-\frac{1}{2}$};
        \node[right] at (3.5,2.5) {\color{red}$\scriptstyle j+\frac{1}{2}$};
        \node[above] at (0.5,3.5) {\color{red}$\scriptstyle i-1-\frac{1}{2}$};
        \node[above] at (1.5,3.5) {\color{red}$\scriptstyle i-\frac{1}{2}$};
        \node[above] at (2.5,3.5) {\color{red}$\scriptstyle i+\frac{1}{2}$};
    \end{tikzpicture}
\end{equation*}
where the direct lattice is shown in solid black labeled by $(x_i,y_j)$ with $x_{i+L_x}=x_i, y_{j+L_y}=y_j$, while the dual lattice is indicated by dotted red lines and is labeled by $(x_{i+\frac{1}{2}},y_{j+\frac{1}{2}})$, satisfying the same periodicity. Each dual spin $\hat{s}_{i+\frac{1}{2},j+\frac{1}{2}}\in\{0,1,\dots,N-1\}$ lies at the center of a plaquette and obeys the boundary conditions

\begin{equation}
\begin{aligned}
|\hat{s}\rangle_{i+\frac{1}{2}+L_x, j+\frac{1}{2}} &= |\hat{s} - \hat{t}_{j+\frac{1}{2}}^x \rangle_{i+\frac{1}{2}, j+\frac{1}{2}}, \\
|\hat{s}\rangle_{i+\frac{1}{2}, j+\frac{1}{2}+L_y} &= |\hat{s} - \hat{t}_{i+\frac{1}{2}}^y \rangle_{i+\frac{1}{2}, j+\frac{1}{2}}, \\
|\hat{s}\rangle_{i+\frac{1}{2}+L_x, j+\frac{1}{2}+L_y} &= |\hat{s} - \hat{t}^{xy} - \hat{t}_{j+\frac{1}{2}}^x - \hat{t}_{i+\frac{1}{2}}^y\rangle_{i+\frac{1}{2}, j+\frac{1}{2}}\,,
\end{aligned} \label{eq:3.8_Zn}
\end{equation}
with $|\hat{s}+N\rangle_{i+\frac{1}{2},j+\frac{1}{2}}=|\hat{s}\rangle_{i+\frac{1}{2},j+\frac{1}{2}}$ and
\begin{equation}
\begin{aligned}
&\hat{t}_{j+\frac{1}{2}+L_y}^x \equiv \hat{t}_{j+\frac{1}{2}}^x + \hat{t}^{xy} \pmod N, \\
&\hat{t}_{i+\frac{1}{2}+L_x}^y \equiv \hat{t}_{i+\frac{1}{2}}^y + \hat{t}^{xy} \pmod N, \\
&\hat{t}_{j+\frac{1}{2}}^x,\ \hat{t}_{i+\frac{1}{2}}^y,\ \hat{t}^{xy} \in \mathbb{Z}_N,\qquad \forall i,j.
\end{aligned}\label{eq:3.9_Zn}
\end{equation}
Similarly, we package these boundary data into the $\mathbb{Z}_N$-valued dual twist differences

\begin{equation}
\hat{\mathfrak{t}}_j^x := \hat{t}_{j+\frac{1}{2}}^x - \hat{t}_{j-\frac{1}{2}}^x \pmod N\,, \quad \hat{\mathfrak{t}}_i^y := \hat{t}_{i+\frac{1}{2}}^y - \hat{t}_{i-\frac{1}{2}}^y \pmod N\,, \label{eq:3.10_Zn}
\end{equation}
where only $L_x+L_y-1$ of these variables are independent. Since dual rows and columns carry half-integer coordinates, their adjacent-row and adjacent-column differences carry integer labels. Thus $\mathfrak t_{j+\frac12}^x$ pairs with $\hat u_{j+\frac12}^x$, while $\hat{\mathfrak t}_j^x$ pairs with $u_j^x$, and similarly along $y$.

Let $\hat X_{i+\frac{1}{2},j+\frac{1}{2}}$ denote the $\mathbb{Z}_N$ shift operator on the dual lattice. The dual subsystem $\mathbb{Z}_N$ symmetry is generated by

\begin{equation}
\hat{U}_{j+\frac{1}{2}}^x = \prod_{i=1}^{L_x} \hat X_{i+\frac{1}{2}, j+\frac{1}{2}}, \quad \hat{U}_{i+\frac{1}{2}}^y = \prod_{j=1}^{L_y} \hat X_{i+\frac{1}{2}, j+\frac{1}{2}}, \label{eq:3.11_Zn}
\end{equation}

\noindent subject to $\left(\prod_{i=1}^{L_x} (\hat{U}_{i+\frac{1}{2}}^y)^{-1}\right) \prod_{j=1}^{L_y} \hat{U}_{j+\frac{1}{2}}^x = 1$. Denoting their eigenvalues by $\hat{u}_{j+\frac{1}{2}}^x,\hat{u}_{i+\frac{1}{2}}^y\in\mu_N$, the dual Hilbert spaces decompose into $N^{2(L_x+L_y-1)}$ symmetry--twist sectors labeled by $(\hat{u}_{j+\frac{1}{2}}^x,\hat{u}_{i+\frac{1}{2}}^y,\hat{\mathfrak{t}}_j^x,\hat{\mathfrak{t}}_i^y)$.

We use the configuration bases $|\{s_{i,j}\}\rangle$ and
$|\{\hat{s}_{i+\frac12,j+\frac12}\}\rangle$ on the original
and dual lattices, respectively. For example, the row symmetry generators act as
\begin{equation}
    U^x_{j'}|\{s_{i,j}\}\rangle
    =
    |\{s_{i,j}+\delta_{j,j'}\}\rangle,\quad
    \hat{U}^x_{j'+\frac12}
    |\{\hat{s}_{i+\frac12,j+\frac12}\}\rangle
    =
    |\{\hat{s}_{i+\frac12,j+\frac12}
       +\delta_{j,j'}\}\rangle\,,
\end{equation}
which raises the spin along the $j'$-th row, and the column symmetry operators act similarly as
\begin{equation}
    U^y_{i'}|\{s_{i,j}\}\rangle
    =
    |\{s_{i,j}+\delta_{i,i'}\}\rangle,\quad
    \hat{U}^y_{i'+\frac12}
    |\{\hat{s}_{i+\frac12,j+\frac12}\}\rangle
    =
    |\{\hat{s}_{i+\frac12,j+\frac12}
       +\delta_{i,i'}\}\rangle\,,
\end{equation}
which raises the spin along the $i'$-th column.

Generalizing the $(1+1)$d construction, we define the subsystem KW transformation $\mathcal{N}^{\text{sub}}$ by assigning a $\mathbb{Z}_N$ phase to each dual basis state and summing over all such states. It produces the row- and column-charge selection rules
\begin{equation}
\hat{u}_{j+\frac{1}{2}}^x = \omega^{-\mathfrak{t}_{j+\frac{1}{2}}^x}, \quad
\hat{u}_{i+\frac{1}{2}}^y = \omega^{-\mathfrak{t}_{i+\frac{1}{2}}^y},\quad
u_j^x = \omega^{+\hat{\mathfrak t}_j^x}, \quad
u_i^y = \omega^{+\hat{\mathfrak t}_i^y}\,.
\label{eq:3.13_Zn}
\end{equation}
In other words, the transformation maps between the Hilbert spaces
\begin{equation}
\mathcal{N}^{\text{sub}}:
\mathcal{H}_{(u,\mathfrak{t})}\longrightarrow\widehat{\mathcal{H}}_{(\hat{u},\hat{\mathfrak{t}})},
\qquad \hat{u}=\omega^{-\mathfrak{t}},\quad u=\omega^{+\hat{\mathfrak{t}}}. \label{eq:KW_sector_domain}
\end{equation}
Concretely, the subsystem KW duality operator is
\begin{equation}
\mathcal{N}^{\text{sub}} |\{s_{i,j}\}\rangle = \frac{1}{N^{L_x L_y/2}} \sum_{\{\hat{s}_{i+\frac{1}{2}, j+\frac{1}{2}}\}} \omega^{C_{\text{bulk}} + C_{\text{bdy}}} |\{\hat{s}_{i+\frac{1}{2}, j+\frac{1}{2}}\}\rangle\,, \label{eq:3.14_Zn}
\end{equation}
where $\omega=e^{2\pi i/N}$. Here $C_{\text{bulk}}$ couples the site and dual-plaquette spins through an oriented discrete cross-derivative, while $C_{\text{bdy}}$ enforces the symmetry--twist sector map~\eqref{eq:3.13_Zn}:
\begin{equation}
\begin{aligned}
C_{\text{bulk}} &:= \sum_{i=1}^{L_x}\sum_{j=1}^{L_y} (s_{i,j} - s_{i-1,j} - s_{i,j-1} + s_{i-1,j-1}) \hat{s}_{i-\frac{1}{2}, j-\frac{1}{2}}, \\
C_{\text{bdy}} &:= -\sum_{j=1}^{L_y} \hat{t}_{j-\frac{1}{2}}^x (s_{L_x, j} - s_{L_x, j-1}) - \sum_{i=1}^{L_x} \hat{t}_{i-\frac{1}{2}}^y (s_{i, L_y} - s_{i-1, L_y}) + \hat{t}^{xy} s_{L_x, L_y},
\end{aligned} \label{eq:3.15_Zn}
\end{equation}
where the independent dual spins are $\hat s_{i-\frac12,j-\frac12}$ with $i=1,\dots,L_x$ and $j=1,\dots,L_y$; that is, the dual sites with coordinates $\frac12,\dots,L_x-\frac12$ and $\frac12,\dots,L_y-\frac12$ form the fundamental domain of the dual lattice. Dual spins outside this domain are fixed by eq.~\eqref{eq:3.8_Zn}, and the dual twists enter $\mathcal N^{\mathrm{sub}}$ only through $C_{\mathrm{bdy}}$. Indices of the original spins equal to zero are understood through the appropriate twisted boundary conditions. For example, \eqref{eq:bosonic_twisted_bc} implies the twist for the spin variables $s_{0,j}=s_{L_x,j}-t_j^x$ and $s_{i,0}=s_{i,L_y}-t_i^y$. Equivalently, for the periodic extension of the spin components, $s_{i+L_x,j}=s_{i,j}+t_j^x$ and $s_{i,j+L_y}=s_{i,j}+t_i^y$ modulo $N$. Using $t_0^x=t_{L_y}^x-t^{xy}$ and $t_0^y=t_{L_x}^y-t^{xy}$, either order of the two reverse translations gives
\begin{equation}\label{eq:reverse_corner_spin}
    s_{0,0}=s_{L_x,L_y}+t^{xy}-t_{L_y}^x-t_{L_x}^y\pmod N.
\end{equation}
We use the same phase convention for the KW transformation acting on the dual lattice. This must be distinguished from the adjoint transformation, which reverses the source and target and also complex conjugates the phase.

The selection rules \eqref{eq:3.13_Zn} can be derived as follows. Acting with the symmetry operator $U^x_j$ on $|\{s_{i,j}\}\rangle$ and then performing the KW duality, we have
    \begin{equation}
       \mathcal{N}^{\text{sub}} U^x_{j'} |\{s_{i,j}\}\rangle = \mathcal{N}^{\text{sub}}|\{s_{i,j}+\delta_{j,j'}\}\rangle = \frac{1}{N^{L_x L_y/2}} \sum_{\{\hat{s}_{i+\frac{1}{2}, j+\frac{1}{2}}\}} \omega^{C(s_{i,j}+\delta_{j,j'},\hat{s}_{i+\frac{1}{2},j+\frac{1}{2}})} |\{\hat{s}_{i+\frac{1}{2}, j+\frac{1}{2}}\}\rangle\,,
    \end{equation}
with $C=C_{\text{bulk}}+C_{\text{bdy}}$. It is easy to see $C_{\text{bulk}}(s_{i,j}+\delta_{j,j'},\hat{s}_{i+\frac{1}{2},j+\frac{1}{2}})=C_{\text{bulk}}(s_{i,j},\hat{s}_{i+\frac{1}{2},j+\frac{1}{2}})$ from \eqref{eq:3.15_Zn}. For $j'\neq L_y$, the $C_{\text{bdy}}$ changes by
    \begin{equation}
        C_{\text{bdy}}(s_{i,j}+\delta_{j,j'},\hat{s}_{i+\frac{1}{2},j+\frac{1}{2}}) - C_{\text{bdy}}(s_{i,j},\hat{s}_{i+\frac{1}{2},j+\frac{1}{2}}) = -\hat{t}^x_{j'-\frac{1}{2}}+\hat{t}^x_{j'+\frac{1}{2}} =\hat{\mathfrak{t}}^x_{j'}\,.
    \end{equation}
For $j'=L_y$, the spin variables along the $0$-th row shift as well, so that we have
    \begin{equation}
        C_{\text{bdy}}(s_{i,j}+\delta_{j,L_y},\hat{s}_{i+\frac{1}{2},j+\frac{1}{2}}) - C_{\text{bdy}}(s_{i,j},\hat{s}_{i+\frac{1}{2},j+\frac{1}{2}}) = -\hat{t}^x_{L_y-\frac{1}{2}}+\hat{t}^x_{\frac{1}{2}} +\hat{t}^{xy}=\hat{\mathfrak{t}}^x_{L_y}\,,
    \end{equation}
where we used $\hat{t}^x_{\frac{1}{2}} +\hat{t}^{xy}=\hat{t}^x_{L_y+\frac{1}{2}}$. Therefore we have
    \begin{equation}\label{eq:KW_fusion_N-U}
        \mathcal{N}^{\text{sub}} U^x_{j'} |\{s_{i,j}\}\rangle = \omega^{\hat{\mathfrak{t}}^x_{j'}} \mathcal{N}^{\text{sub}} |\{s_{i,j}\}\rangle\,,\quad \mathcal{N}^{\text{sub}} U^y_{i'} |\{s_{i,j}\}\rangle = \omega^{\hat{\mathfrak{t}}^y_{i'}} \mathcal{N}^{\text{sub}} |\{s_{i,j}\}\rangle\,,
    \end{equation}
where the second one is derived similarly by acting with $U^y_{i'}$. Since the additional phase is independent of the spin variables, we can also apply $\mathcal{N}^{\text{sub}} U^x_{j'}$ and $\mathcal{N}^{\text{sub}} U^y_{i'}$ to the eigenstates of $U^x_{j'}$ and $U^y_{i'}$, which gives
    \begin{equation}
        u^x_j = \omega^{\hat{\mathfrak{t}}^x_j}\,,\quad u^y_i = \omega^{\hat{\mathfrak{t}}^y_i}\,.
    \end{equation}
Next, we act with the dual symmetry $\hat{U}^x_{j'+\frac{1}{2}}$:
    \begin{equation}
    \begin{split}
&\hat{U}^x_{j'+\frac{1}{2}}\mathcal{N}^{\text{sub}} |\{s_{i,j}\}\rangle = \frac{1}{N^{L_x L_y/2}} \sum_{\{\hat{s}_{i+\frac{1}{2}, j+\frac{1}{2}}\}} \omega^{C(s_{i,j},\hat{s}_{i+\frac{1}{2},j+\frac{1}{2}})} |\{\hat{s}_{i+\frac{1}{2}, j+\frac{1}{2}}+\delta_{j,j'}\}\rangle\,, \\
=&\frac{1}{N^{L_x L_y/2}} \sum_{\{\hat{s}_{i+\frac{1}{2}, j+\frac{1}{2}}\}} \omega^{C(s_{i,j},\hat{s}_{i+\frac{1}{2},j+\frac{1}{2}}-\delta_{j,j'})} |\{\hat{s}_{i+\frac{1}{2}, j+\frac{1}{2}}\}\rangle\,.
    \end{split}
    \end{equation}
Since $C_{\text{bdy}}$ does not depend on $\hat{s}$, only $C_{\text{bulk}}$ contributes and gives
    \begin{equation}
    \begin{split}
        &C_{\text{bulk}}(s_{i,j},\hat{s}_{i+\frac{1}{2},j+\frac{1}{2}}-\delta_{j,j'})-C_{\text{bulk}}(s_{i,j},\hat{s}_{i+\frac{1}{2},j+\frac{1}{2}})\\
        =& -\sum_{i=1}^{L_x}(s_{i,j'+1} - s_{i-1,j'+1} - s_{i,j'} + s_{i-1,j'})\\
        =&-(s_{L_x,j'+1}-s_{0,j'+1})+(s_{L_x,j'}-s_{0,j'}) = -t^x_{j'+1}+t^x_{j'}=-\mathfrak{t}_{j'+\frac{1}{2}}^x\,,
    \end{split}
    \end{equation}
and thus we have
    \begin{equation}\label{eq:KW_fusion_N-Uhat}
        \hat{U}^x_{j'+\frac{1}{2}}\mathcal{N}^{\text{sub}} |\{s_{i,j}\}\rangle = \omega^{-\mathfrak{t}^x_{j'+\frac{1}{2}}}\mathcal{N}^{\text{sub}} |\{s_{i,j}\}\rangle\,,\quad \hat{U}^y_{i'+\frac{1}{2}}\mathcal{N}^{\text{sub}} |\{s_{i,j}\}\rangle = \omega^{-\mathfrak{t}^y_{i'+\frac{1}{2}}}\mathcal{N}^{\text{sub}} |\{s_{i,j}\}\rangle\,,
    \end{equation}
where the second one is obtained by acting with $\hat{U}^y_{i'+\frac{1}{2}}$. For the same reason, we can choose eigenstates of $\hat{U}^x_{j'+\frac{1}{2}}$ and $\hat{U}^y_{i'+\frac{1}{2}}$, which gives the other two selection rules
    \begin{equation}
        \hat{u}^x_{j+\frac{1}{2}}= \omega^{-\mathfrak{t}^x_{j+\frac{1}{2}}}\,,\quad \hat{u}^y_{i+\frac{1}{2}}=\omega^{-\mathfrak{t}^y_{i+\frac{1}{2}}}\,.
    \end{equation}

We now turn to the operator perspective. First, eqs.~\eqref{eq:3.14_Zn} and~\eqref{eq:3.15_Zn} imply the intertwining relations
\begin{equation}
\begin{aligned}
&\mathcal{N}^{\text{sub}} Z_{i,j} Z_{i+1,j}^{-1} Z_{i,j+1}^{-1} Z_{i+1,j+1} |\psi\rangle = \hat{X}_{i+\frac{1}{2}, j+\frac{1}{2}}^{-1} \mathcal{N}^{\text{sub}} |\psi\rangle\,, \\
&\mathcal{N}^{\text{sub}} X_{i,j} |\psi\rangle = \hat{Z}_{i-\frac{1}{2}, j-\frac{1}{2}} \hat{Z}_{i+\frac{1}{2}, j-\frac{1}{2}}^{-1} \hat{Z}_{i-\frac{1}{2}, j+\frac{1}{2}}^{-1} \hat{Z}_{i+\frac{1}{2}, j+\frac{1}{2}} \mathcal{N}^{\text{sub}} |\psi\rangle\,,
\end{aligned} \label{eq:3.16_Zn}
\end{equation}
for any $|\psi\rangle \in \mathcal{H}$, which can be checked straightforwardly by acting with both sides on the basis states in eq.~\eqref{eq:3.14_Zn}.

We then derive the fusion rules involving the duality operator $\mathcal{N}^{\text{sub}}$. The fusion of $\mathcal{N}^{\text{sub}}$ with the symmetry operators has already been derived in \eqref{eq:KW_fusion_N-U} and \eqref{eq:KW_fusion_N-Uhat}, which gives
\begin{equation}
        \mathcal{N}^{\text{sub}} \times U^x_{j} = \omega^{\hat{\mathfrak{t}}^x_{j}} \mathcal{N}^{\text{sub}}\,,\quad \mathcal{N}^{\text{sub}} \times U^y_{i} = \omega^{\hat{\mathfrak{t}}^y_{i}} \mathcal{N}^{\text{sub}}\,,
    \end{equation}
and
\begin{equation}
        \hat{U}^x_{j+\frac{1}{2}}\times \mathcal{N}^{\text{sub}} = \omega^{-\mathfrak{t}^x_{j+\frac{1}{2}}}\mathcal{N}^{\text{sub}} \,,\quad \hat{U}^y_{i+\frac{1}{2}}\times \mathcal{N}^{\text{sub}} = \omega^{-\mathfrak{t}^y_{i+\frac{1}{2}}}\mathcal{N}^{\text{sub}}\,,
    \end{equation}
and they immediately imply that $\mathcal{N}^{\text{sub}}$ is non-invertible.
    
For the conjugate fusion $(\mathcal{N}^{\text{sub}})^\dagger\times\mathcal{N}^{\text{sub}}$, we take the Hermitian conjugate of \eqref{eq:3.14_Zn} and consider the inner product
\begin{equation}
\langle\{s'\}|(\mathcal{N}^{\text{sub}})^\dagger\mathcal{N}^{\text{sub}} |\{s\}\rangle = \frac{1}{N^{L_x L_y}} \sum_{\{\hat{s}\}} \omega^{C(s,\hat{s})-C(s',\hat{s})}\,, 
\end{equation}
where we omit the indices for the lattices. Define $\Delta s_{i,j}=s'_{i,j}-s_{i,j}$, which satisfies untwisted periodic boundary conditions. The summation over $\hat{s}$ gives the constraint
    \begin{equation}
        \frac{1}{N^{L_x L_y}} \sum_{\hat{s}} \omega^{C_{\text{bulk}}(s,\hat{s})-C_{\text{bulk}}(s',\hat{s})} = \prod_{i,j} \delta^{\mathbb{Z}_N}_{\Delta s_{i,j}-\Delta s_{i-1,j}-\Delta s_{i,j-1}+\Delta s_{i-1,j-1},0}\,,
    \end{equation}
and the general solution of the constraint is given by
    \begin{equation}
        \Delta s_{i,j} = m_i^y + m^x_j\pmod N\,,
    \end{equation}
with $m_i^y,m_j^x\in\mathbb{Z}_N$ and $m_{i+L_x}^y=m^y_i, m^x_{j+L_y}=m^x_j$. There is also a redundancy $(m_i^y,m_j^x)\simeq(m_i^y-c,m_j^x+c)$ with $c\in \mathbb{Z}_N$ since both give the same $\Delta s$. The remaining phase factor is
    \begin{equation}
    \begin{split}
        &C_{\text{bdy}}(s,\hat{s})-C_{\text{bdy}}(s',\hat{s})\\
        =&\sum_{j=1}^{L_y} \hat{t}_{j-\frac{1}{2}}^x (\Delta s_{L_x, j} - \Delta s_{L_x, j-1}) + \sum_{i=1}^{L_x} \hat{t}_{i-\frac{1}{2}}^y (\Delta s_{i, L_y} - \Delta s_{i-1, L_y}) - \hat{t}^{xy} \Delta s_{L_x, L_y}\\
        =& \sum_{j=1}^{L_y} \hat{t}_{j-\frac{1}{2}}^x (m^x_j-m^x_{j-1}) + \sum_{i=1}^{L_x} \hat{t}_{i-\frac{1}{2}}^y (m^y_i-m^y_{i-1}) - \hat{t}^{xy} (m^x_{L_y}+m^y_{L_x})\\
        =& -\sum_{j=1}^{L_y} \hat{\mathfrak{t}}^x_{j} m^x_j- \sum_{i=1}^{L_x} \hat{\mathfrak{t}}^y_i m^y_i\,.
    \end{split}
    \end{equation}
Finally, notice that
    \begin{equation}
        \prod_{i=1}^{L_x} (U_i^y)^{m_i^y} \prod_{j=1}^{L_y} (U_j^x)^{m_j^x} |\{s_{i,j}\}\rangle = |\{s_{i,j}+m^x_j+m^y_i \}\rangle\,,
    \end{equation}
we can thereby identify the conjugate fusion as
\begin{equation}
(\mathcal{N}^{\text{sub}})^\dagger \times \mathcal{N}^{\text{sub}} = \sum_{(m_j^x, m_i^y) \in \mathcal{G}_{\mathrm{sub}}(\mathbf{m})} \omega^{-\sum_{j=1}^{L_y} \hat{\mathfrak t}_j^x m_j^x - \sum_{i=1}^{L_x} \hat{\mathfrak t}_i^y m_i^y} \prod_{i=1}^{L_x} (U_i^y)^{m_i^y} \prod_{j=1}^{L_y} (U_j^x)^{m_j^x}, \label{eq:3.25_Zn}
\end{equation}
which generalizes the ordinary Ising fusion rule and $\mathcal{G}_{\mathrm{sub}}(\mathbf{m})$ is the same set introduced in \eqref{eq:G_sub_definition}
\begin{equation}
\begin{split}
    \mathcal{G}_{\mathrm{sub}} (\mathbf{m})= \left\{(m^x_j,m^y_i)| (m^x_j,m^y_i)\sim (m^x_j+1,m^y_i-1)\right\}=\frac{\mathbb{Z}_N^{L_y}\times\mathbb{Z}_N^{L_x}}{\mathbb{Z}_N}\,.
\end{split}
\end{equation}

\begin{figure}[htbp]
    \centering
    \includegraphics[width=1.0\textwidth]{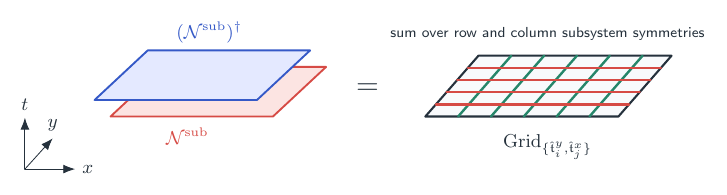}
    \caption{Conjugate fusion of the subsystem KW duality operator. Fusing $\mathcal{N}^{\mathrm{sub}}$ with its adjoint $(\mathcal{N}^{\mathrm{sub}})^\dagger$ yields the grid operator $\mathrm{Grid}_{\{\hat{\mathfrak{t}}^y_i,\hat{\mathfrak{t}}^x_j\}}$ of eq.~\eqref{eq:3.27_Zn}, which sums products of the row and column subsystem-symmetry generators $U^y_i$ and $U^x_j$.}
    \label{fig:grid_operator}
\end{figure}

The right-hand side sums over elements of $\mathbb{Z}_N^{\text{sub}}$ and is analogous to a condensation defect. For a single generator, the phase factor combined with the generator $U$ acts on a charge-$u$ state as $\sum_m\omega^{-\hat{t}m}U^m=N\delta_{u,\omega^{\hat{t}}}$, precisely matching eq.~\eqref{eq:3.13_Zn}. Owing to the restricted mobility along the spatial directions, the insertions of $U_j^x$ and $U_i^y$ form a grid and we denote this sum by $\mathrm{Grid}_{\{\hat{\mathfrak t}_i^y, \hat{\mathfrak t}_j^x\}}$, as illustrated in Figure~\ref{fig:grid_operator}. Furthermore, $\sum_j\hat{\mathfrak t}_j^x=\sum_i\hat{\mathfrak t}_i^y=\hat{t}^{xy}$ makes the phases invariant under $(m_i^y,m_j^x)\simeq(m_i^y-1,m_j^x+1)$ as required. We may therefore lift the restricted sum over $M$ and consider
\begin{equation}
\begin{aligned}
\mathrm{Grid}_{\{\hat{\mathfrak t}_i^y, \hat{\mathfrak t}_j^x\}} &= \frac{1}{N} \sum_{(m^y,m^x) \in \mathbb{Z}_N^{L_x}\times\mathbb{Z}_N^{L_y}} \omega^{-\sum_{j=1}^{L_y} \hat{\mathfrak t}_j^x m_j^x - \sum_{i=1}^{L_x} \hat{\mathfrak t}_i^y m_i^y} \prod_{i=1}^{L_x} (U_i^y)^{m_i^y} \prod_{j=1}^{L_y} (U_j^x)^{m_j^x} \\
&= \frac{1}{N} \prod_{i=1}^{L_x} \left( \sum_{m_i=0}^{N-1} \omega^{-\hat{\mathfrak t}_i^y m_i} (U_i^y)^{m_i} \right) \prod_{j=1}^{L_y} \left( \sum_{m_j=0}^{N-1} \omega^{-\hat{\mathfrak t}_j^x m_j} (U_j^x)^{m_j} \right),
\end{aligned} \label{eq:3.26_Zn}
\end{equation}
and thus
\begin{equation}
(\mathcal{N}^{\text{sub}})^\dagger \times \mathcal{N}^{\text{sub}} = \mathrm{Grid}_{\{\hat{\mathfrak t}_i^y, \hat{\mathfrak t}_j^x\}}. \label{eq:3.27_Zn}
\end{equation}

The grid is an unnormalized projector. With $d=L_x+L_y-1$, character orthogonality gives
\begin{equation*}
 \mathrm{Grid}^2=N^d\mathrm{Grid},\qquad
 P=N^{-d}\mathrm{Grid},\qquad P^2=P=P^\dagger.
\end{equation*}
Here $P$ projects onto the charge sector matched to the dual twist differences. By eq.~\eqref{eq:3.27_Zn}, $N^{-d/2}\mathcal N^{\mathrm{sub}}$ is an isometry on that sector and annihilates every unmatched sector on the full Hilbert space.

The adjoint product acts on the source Hilbert space without identifying the dual lattice with the original lattice. A same-lattice square requires the relabeling in eq.~\eqref{eq:3.41_Zn}; section~\ref{sec:KW_symmetry} derives its additional charge-conjugation and translation factors.

\paragraph{Example:} A standard model with subsystem KW duality is the $(2+1)$d plaquette $\mathbb{Z}_N$ clock model at its self-dual coupling:

\begin{equation}
H_{\text{PClock}} = - \sum_{i=1}^{L_x} \sum_{j=1}^{L_y} \left( Z_{i,j} Z_{i+1,j}^{-1} Z_{i,j+1}^{-1} Z_{i+1,j+1} + \text{h.c.} \right) - \sum_{i=1}^{L_x} \sum_{j=1}^{L_y} \left( X_{i,j} + \text{h.c.} \right). \label{eq:3.29_Zn}
\end{equation}

For $N=2$, this reduces to the Xu--Moore plaquette model, originally derived for a square array of Josephson-coupled $p+ip$ superconducting grains~\cite{Xu:2004selfduality}. The first term is an oriented $\mathbb{Z}_N$ plaquette interaction, while the second generates local clock shifts. Applying the subsystem KW transformation gives the dual Hamiltonian

\begin{equation}
\begin{aligned}
\hat{H}_{\text{PClock}}
&= - \sum_{i=1}^{L_x} \sum_{j=1}^{L_y}
\left( \hat{X}_{i+\frac{1}{2},j+\frac{1}{2}} + \text{h.c.} \right) \\
&\quad - \sum_{i=1}^{L_x} \sum_{j=1}^{L_y}
\left( \hat{Z}_{i-\frac{1}{2},j-\frac{1}{2}}
\hat{Z}_{i+\frac{1}{2},j-\frac{1}{2}}^{-1}
\hat{Z}_{i-\frac{1}{2},j+\frac{1}{2}}^{-1}
\hat{Z}_{i+\frac{1}{2},j+\frac{1}{2}} + \text{h.c.} \right).
\end{aligned}\label{eq:3.30_Zn}
\end{equation}

On the untwisted torus, the geometric relabeling $R:\mathcal H_{\Lambda^\vee}\to\mathcal H_\Lambda$ identifies the dual plaquette spins with site spins and the two equal-coupling Hamiltonians coincide. Section~\ref{sec:KW_symmetry} defines the resulting same-lattice non-invertible symmetry $\overline{\mathcal N}^{\mathrm{sub}}=R\mathcal N^{\mathrm{sub}}$. The consequences of this symmetry for the phase diagram are discussed in section~\ref{sec:phases}.

\subsection{Subsystem KW duality defects}
\label{sec:KW_defects}

Orienting one direction of the subsystem KW operator along time gives
a defect spanning time and a spatial cut $S$, generalizing the $N=2$
construction of ref.~\cite{Cao:2023doz}. We define its twist operator
in an open rectangular box $\Lambda=I_x\times I_y$. The cut divides
the region into $D=\Lambda\cap S_-$ and its complement
$\bar D=\Lambda\setminus D$. Let $P(D)$ be the set of upper-right
anchors $(i,j)$ of plaquettes whose four sites lie in $D$, and write
$z_{i,j}=\hat s_{i-\frac12,j-\frac12}$ for the dual output at
each $(i,j)\in D$. The operator acts as the identity on $\bar D$:
\begin{equation}\label{eq:3.32_Zn}
\begin{aligned}
 \mathcal N_D|s\rangle
 &=N^{-|D|/2}\sum_{z\in\mathbb Z_N^{D}}
   \omega^{C_D(s,z)}|z_D;s_{\bar D}\rangle .
\end{aligned}
\end{equation}
Here $\mathcal N_D$ denotes the regulated $\mathcal N_S^{\rm sub}$. The
phase uses the backward cross-difference
\[
 \partial_{xy}s_{i,j}=s_{i,j}-s_{i-1,j}-s_{i,j-1}+s_{i-1,j-1}
\]
and includes only complete plaquettes:
\begin{equation}\label{eq:3.33_Zn}
 C_D(s,z)=\sum_{(i,j)\in P(D)}z_{i,j}\,\partial_{xy}s_{i,j}.
\end{equation}
Each output in $D\setminus P(D)$ is therefore in the normalized state
$N^{-1/2}\sum_{z=0}^{N-1}|z\rangle$. The adjoint sums over the original
spins on $D$ with the conjugate phase:
\begin{equation}\label{eq:3.34_Zn}
\begin{aligned}
 \mathcal N_D^\dagger|z_D;s_{\bar D}\rangle
 &=N^{-|D|/2}\sum_{s_D\in\mathbb Z_N^{D}}
   \omega^{-C_D(s,z)}|s\rangle .
\end{aligned}
\end{equation}

\begin{figure}[htbp]
    \centering
    \includegraphics[width=1.0\textwidth]{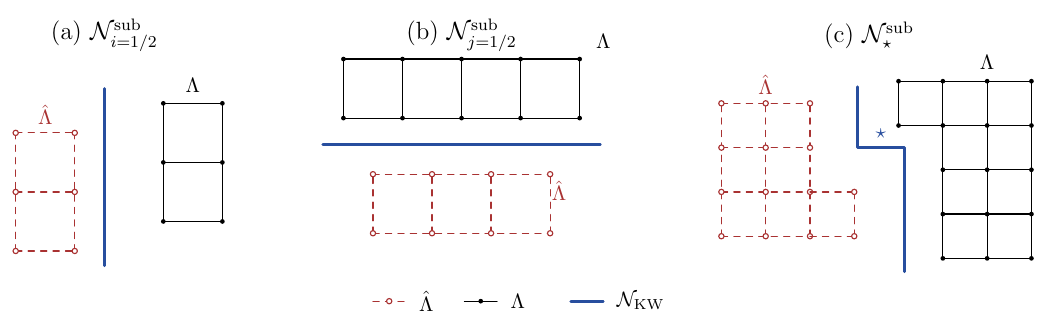}
    \caption{Subsystem KW duality twist operators entering the fusion rules~\eqref{eq:3.35_Zn}. Panels (a), (b), and (c) correspond to $\mathcal N_x$, $\mathcal N_y$, and $\mathcal N_\star$, respectively.}
    \label{fig:twist_fusion}
\end{figure}

\paragraph{Adjoint fusion.}
Writing $\Delta s=s'-s$, each active dual output produces one character
sum and each auxiliary output contributes unity:
\begin{equation}\label{eq:halfspace_character_sum}
\begin{aligned}
 \langle s'|\mathcal N_D^\dagger\mathcal N_D|s\rangle
   =\delta_{s'_{\bar D},s_{\bar D}}
   \prod_{(i,j)\in P(D)}\left[
   \frac1N\sum_{h=0}^{N-1}
   \omega^{-h\partial_{xy}\Delta s_{i,j}}\right].
\end{aligned}
\end{equation}
The allowed shifts thus have $\Delta s|_{\bar D}=0$ and satisfy
\begin{equation}\label{eq:halfspace_difference_constraint}
 \partial_{xy}\Delta s_{i,j}=0\pmod N,\qquad (i,j)\in P(D).
\end{equation}
For the vertical cut $D_x=\Lambda\cap\{i\le0\}$, telescoping across
the rectangle gives
\begin{equation}
 \Delta s_{i,j}=m_i^y+m_j^x,\qquad (i,j)\in D_x.
\end{equation}
This shift acts through the full columns and truncated rows:
\begin{equation}
\begin{aligned}
 \mathcal U_x(m)&=
 \prod_{\substack{i\in I_x\\i\le0}}(U_i^y)^{m_i^y}
 \prod_{j\in I_y}(U^{xt}_{0,j})^{m_j^x}.
\end{aligned}
\end{equation}
All row and column products here are restricted to $\Lambda$, with
$U^{xt}_{a,j}=\prod_{i\in I_x,\,i\le a}X_{i,j}$ and
$U^{yt}_{i,b}=\prod_{j\in I_y,\,j\le b}X_{i,j}$.
For the horizontal cut $D_y=\Lambda\cap\{j\le0\}$, the same argument gives
\begin{equation}
 \Delta s_{i,j}=m_i^y+m_j^x,\qquad (i,j)\in D_y,
\end{equation}
with the shift operator
\begin{equation}
\begin{aligned}
 \mathcal U_y(m)&=
 \prod_{i\in I_x}(U^{yt}_{i,0})^{m_i^y}
 \prod_{\substack{j\in I_y\\j\le0}}(U_j^x)^{m_j^x}.
\end{aligned}
\end{equation}
For the step $D_\star=D_x\cup(\Lambda\cap\{i=1,\ j\le0\})$, the
added plaquettes enforce
\[
 \Delta s_{1,j}-\Delta s_{0,j}
 =\Delta s_{1,j-1}-\Delta s_{0,j-1}
\]
for every pair of consecutive rows in the added column. Thus the
same solution holds on $D_\star$, with an independent $m_1^y$.
In all three cases a shift is specified by the row and column
parameters on $D$ modulo
\begin{equation}\label{eq:halfspace_tuple_quotient}
 (m_i^y,m_j^x)\sim(m_i^y+c,m_j^x-c),\qquad c\in\mathbb Z_N.
\end{equation}
With the prime denoting this quotient, the exact finite-box fusion rules
in Figure~\ref{fig:twist_fusion} are
\begin{equation}\label{eq:3.35_Zn}
\begin{aligned}
 \mathcal N_x^\dagger\mathcal N_x &=\sum_m'\mathcal U_x(m),\\
 \mathcal N_y^\dagger\mathcal N_y &=\sum_m'\mathcal U_y(m),\\
 \mathcal N_\star^\dagger\mathcal N_\star
 &=\sum_m'\left[\prod_{\substack{i\in I_x\\i\le0}}(U_i^y)^{m_i^y}\right]
   (U_{1,0}^{yt})^{m_1^y}\times\prod_{\substack{j\in I_y\\j>0}}(U_{0,j}^{xt})^{m_j^x}
   \prod_{\substack{j\in I_y\\j\le0}}(U_{1,j}^{xt})^{m_j^x}.
\end{aligned}
\end{equation}
Here $\mathcal N_a=\mathcal N_{D_a}$ for $a=x,y,\star$, and all free
parameters range over $\mathbb Z_N$. For $N=2$ this recovers the
local shifts of ref.~\cite{Cao:2023doz}.

\begin{figure}[htbp]
    \centering
    \includegraphics[width=1.0\textwidth]{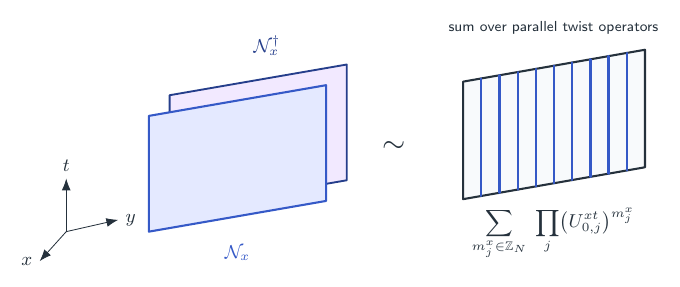}
    \caption{Conjugate fusion of the duality defect $\mathcal N_x$, the first relation in eq.~\eqref{eq:3.36_Zn}. The result is a sum over parallel timelike twist operators with exponents in $\mathbb Z_N$. Bulk symmetry factors and their multiplicities are suppressed.}
    \label{fig:grid_defect}
\end{figure}

In the local limit, the regulator boundaries recede from any fixed
neighborhood of the cut. The half-line factors below record the
twisted Hamiltonians near the cut. The symbol $\sim$ suppresses
full-line symmetries and multiplicities in eq.~\eqref{eq:3.35_Zn}:
\begin{equation}\label{eq:3.36_Zn}
\begin{aligned}
 \mathcal N_x^\dagger\mathcal N_x&\sim
   \sum_{\{m_j^x\}}\prod_{j\in\mathbb Z}(U_{0,j}^{xt})^{m_j^x},\\
 \mathcal N_y^\dagger\mathcal N_y&\sim
   \sum_{\{m_i^y\}}\prod_{i\in\mathbb Z}(U_{i,0}^{yt})^{m_i^y},\\
 \mathcal N_\star^\dagger\mathcal N_\star&\sim
   \sum_{m_1^y,\{m_j^x\}}(U_{1,0}^{yt})^{m_1^y}
   \prod_{j>0}(U_{0,j}^{xt})^{m_j^x}\times\prod_{j\le0}(U_{1,j}^{xt})^{m_j^x}.
\end{aligned}
\end{equation}
The half-line products here specify the local defect data through their
truncations in $\Lambda$.
Figure~\ref{fig:grid_defect} illustrates the first relation: the duality
defect and its adjoint fuse into a sum over parallel twist operators,
one for each row $j$.

\paragraph{A plaquette across the cut.}
A crossing interaction changes the edge charge. To retain these
charges, let $E$ be the union of the rightmost column and the bottom
row of the rectangle $D_x$. Suppress the fixed auxiliary outputs of
$\mathcal N_x$ and set $Z_E^\ell=\prod_{r\in E}Z_r^{\ell_r}$. Define
\begin{equation*}
 V_E=N^{-|E|/2}\sum_{\ell\in\mathbb Z_N^E}
 |\ell\rangle_E\otimes\mathcal N_x Z_E^\ell .
\end{equation*}
The data $(s_E,\partial_{xy}s|_{P(D_x)})$ reconstruct $s_{D_x}$
row by row from the bottom, working from right to left. Thus $V_E$
is a unitary Fourier transform in these independent variables.
For adjacent rows $j,j+1$ let $X^E_j$ raise $\ell_{0,j}$. Shifting
the summation labels gives
\begin{equation*}
\begin{aligned}
 P_{0,j}&=Z_{0,j}Z_{0,j+1}^\dagger Z_{1,j}^\dagger Z_{1,j+1},\\
 V_EP_{0,j}V_E^\dagger
   &=(X^E_j)^{-1}X^E_{j+1}Z_{1,j}^\dagger Z_{1,j+1}.
\end{aligned}
\end{equation*}
The term $-J(P_{0,j}+\mathrm{h.c.})$ transfers one unit of edge
charge between the rows. Projecting both ends onto $\ell=0$ gives
$\mathcal N_x P_{0,j}\mathcal N_x^\dagger=0$.

\paragraph{Absorption at a straight cut.}
Take a segment $U^{xt}_{[-L,0],j}=\prod_{i=-L}^0X_{i,j}$ with
the far endpoint and its adjacent plaquettes in the interior of the
box. Only the cross-differences at anchors $(-L,j)$ and $(-L,j+1)$
change, by $+1$ and $-1$. Equation~\eqref{eq:3.32_Zn} gives
\begin{equation}\label{eq:3.37_Zn}
\begin{aligned}
 \mathcal N_x U^{xt}_{[-L,0],j}
 &=\hat Z_{-L-\frac12,j-\frac12}
   \hat Z^{-1}_{-L-\frac12,j+\frac12}\mathcal N_x .
\end{aligned}
\end{equation}
The end at $i=0$ is absorbed. The remaining dual operator is at the
far end, so it leaves every fixed neighborhood of the cut as $L$ and
the box grow. This is the subsystem counterpart of a $\mathbb Z_N$
symmetry line ending on a $(1+1)$d KW defect~\cite{Aasen:2016dop,Aasen:2020jwb}.

\begin{figure}[H]
    \centering
    \includegraphics[width=0.8\textwidth]{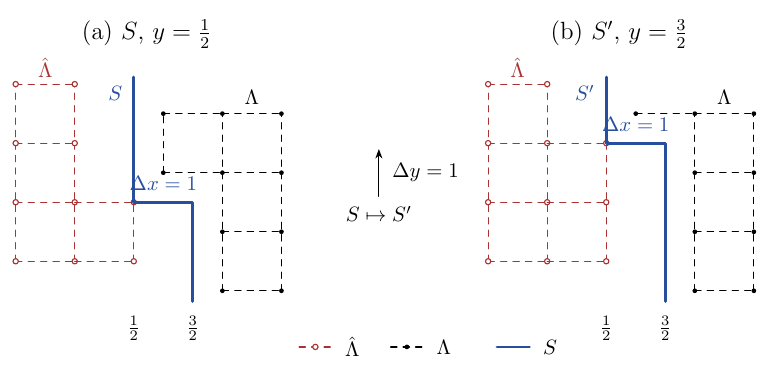}
    \caption{One-site deformation of a subsystem KW duality defect.}
    \label{fig:KW_mobility}
\end{figure}

\paragraph{A local deformation.}
Take $D=D_\star$ and $D'=D\cup\{(1,1)\}$ as in
Figure~\ref{fig:KW_mobility}. The added site lies in no old plaquette,
and $P(D')=P(D)\cup\{(1,1)\}$ for this move. Identify the output at
$(1,1)$ with its new dual label $(\frac12,\frac12)$. The finite kernels
then obey
\begin{equation}\label{eq:3.38_Zn}
 \mathcal N_{D'}=\mathcal N_D W.
\end{equation}

Writing $r=(1,1)$, the four-site unitary is
\begin{equation}\label{eq:3.39_Zn}
\begin{aligned}
 W&=\mathrm{CZ}_{(0,0),r}\,
     \mathrm{CZ}^{-1}_{(1,0),r}\,
     \mathrm{CZ}^{-1}_{(0,1),r}\,\mathsf F_r .
\end{aligned}
\end{equation}
The Fourier gate $\mathsf F|s\rangle=N^{-1/2}\sum_z\omega^{s z}|z\rangle$
and $\mathrm{CZ}|s,z\rangle=\omega^{s z}|s,z\rangle$ give
\begin{equation}\label{eq:3.40_Zn}
\begin{aligned}
 W|s\rangle&=N^{-1/2}\sum_{z\in\mathbb Z_N}
   \omega^{z\,\partial_{xy}s_{1,1}}
   |s_{\Lambda\setminus\{r\}};z_r\rangle.
\end{aligned}
\end{equation}
The old kernel leaves $r$ unchanged and contributes the old phase
$C_D$. The sum in eq.~\eqref{eq:3.40_Zn} adds the new plaquette phase
and the factor $N^{-1/2}$ in eq.~\eqref{eq:3.32_Zn} for $D'$. This
establishes equivalence under the displayed one-site move.

\subsection{Subsystem KW duality symmetry}
\label{sec:KW_symmetry}

In this subsection, we describe subsystem KW duality as a
non-invertible symmetry of the self-dual theory. Since the
KW transformation maps the original lattice to its dual,
we define an operator $\overline{\mathcal N}^{\mathrm{sub}}$
acting on a single lattice by identifying the dual plaquette
spins with site spins
\begin{equation}
    \hat s_{i+\frac12,j+\frac12}\mapsto s'_{i,j}\,.
    \label{eq:3.41_Zn}
\end{equation}
With this relabeling, the source and target spins live on the same lattice. The primed spins also inherit the dual boundary conditions:
\begin{equation}\label{eq:same_lattice_twisted_bc}
\begin{aligned}
 s'_{i+L_x,j}&=s'_{i,j}+t'^x_{j},\\
 s'_{i,j+L_y}&=s'_{i,j}+t'^y_{i},\\
 s'_{i+L_x,j+L_y}&=s'_{i,j}+t'^x_{j}
                    +t'^y_{i}+t'^{xy}\,,\pmod N
\end{aligned}
\end{equation}
where we have also relabeled
    \begin{equation}
        \hat{t}^x_{j+\frac{1}{2}}\mapsto t'^x_j\,,\quad \hat{t}^y_{i+\frac{1}{2}}\mapsto t'^y_i\,,\quad \hat{t}^{xy}\mapsto t'^{xy}\,.
    \end{equation}

Under this relabeling,
the action of the KW duality operator in eq.~\eqref{eq:3.14_Zn} simply becomes
\begin{equation}
\overline{\mathcal{N}}^{\text{sub}} |\{s_{i,j}\}\rangle = \frac{1}{N^{L_x L_y/2}} \sum_{\{s'_{i,j}\}} \omega^{C_{\text{bulk}}(s,s') + C_{\text{bdy}}(s,s')} |\{s'_{i,j}\}\rangle, \label{eq:3.42_Zn}
\end{equation}
with the phase factors
\begin{equation}
\begin{aligned}
C_{\text{bulk}}(s,s') &:= \sum_{i=1}^{L_x}\sum_{j=1}^{L_y} (s_{i,j} - s_{i-1,j} - s_{i,j-1} + s_{i-1,j-1}) s'_{i-1, j-1}, \\
C_{\text{bdy}}(s,s') &:= -\sum_{j=1}^{L_y} t'^x_{j-1} (s_{L_x, j} - s_{L_x, j-1}) - \sum_{i=1}^{L_x} t'^y_{i-1} (s_{i, L_y} - s_{i-1, L_y}) + t'^{xy} s_{L_x, L_y}\,.
\end{aligned}
\end{equation}
Spin indices outside the fundamental cell use the source or target twists
of the corresponding spin. For example, $s'_{0,j}=s'_{L_x,j}-t'^x_j$
and $s'_{i,0}=s'_{i,L_y}-t'^y_i$ for $i,j\geq 1$, while
$s'_{0,0}=s'_{L_x,L_y}-t'^x_{L_y}-t'^y_{L_x}+t'^{xy}$.
The twist labels use the same cocycle, so
$t'^x_0=t'^x_{L_y}-t'^{xy}$ and $t'^y_0=t'^y_{L_x}-t'^{xy}$.
Due to the lattice shift, the KW symmetry operator maps
\begin{equation}\label{eq:same_lattice_intertwining}
\begin{gathered}
\overline{\mathcal{N}}^{\text{sub}} Z_{i,j} Z_{i+1,j}^{-1} Z_{i,j+1}^{-1} Z_{i+1,j+1} = X_{i, j}^{-1} \overline{\mathcal{N}}^{\text{sub}}\,,\\
\overline{\mathcal{N}}^{\text{sub}} X_{i,j} = Z_{i-1, j-1} Z_{i, j-1}^{-1} Z_{i-1, j}^{-1} Z_{i, j} \overline{\mathcal{N}}^{\text{sub}}\,.
\end{gathered}
\end{equation}
Define the target twist differences by
\begin{equation}
 \mathfrak{t}'{}^x_{j+\frac{1}{2}}:=t'^x_{j+1}-t'^x_j,\qquad
 \mathfrak{t}'{}^y_{i+\frac{1}{2}}:=t'^y_{i+1}-t'^y_i\pmod N.
\end{equation}
Under the relabeling above, $\hat{\mathfrak t}^x_j=\mathfrak{t}'{}^x_{j-\frac{1}{2}}$ and $\hat{\mathfrak t}^y_i=\mathfrak{t}'{}^y_{i-\frac{1}{2}}$. The adjoint fusion is therefore
\begin{equation}\label{eq:same_lattice_adjoint_fusion}
(\overline{\mathcal{N}}^{\text{sub}})^\dagger \times \overline{\mathcal{N}}^{\text{sub}} = \frac{1}{N} \sum_{m_j^x, m_i^y} \omega^{-\sum_{j=1}^{L_y} \mathfrak{t}'{}^x_{j-\frac{1}{2}} m_j^x - \sum_{i=1}^{L_x} \mathfrak{t}'{}^y_{i-\frac{1}{2}} m_i^y} \prod_{i=1}^{L_x} (U_i^y)^{m_i^y} \prod_{j=1}^{L_y} (U_j^x)^{m_j^x}\,.
\end{equation}
The weights depend on the target twists appearing in $C_{\mathrm{bdy}}$. Writing $\overline{\mathcal N}^{\mathrm{sub}}=R\mathcal N^{\mathrm{sub}}$ and using $R^\dagger R=1$ shows that this is the same twist-weighted grid as in eq.~\eqref{eq:3.27_Zn}.

\paragraph{Untwisted square.}
Set $\mathbf t=\mathbf t'=\mathbf t''=0$. Character orthogonality
in the intermediate-spin sum imposes
\begin{equation*}
  \partial_{xy}\Delta s=0,\qquad
  \Delta s_{i,j}:=s_{i,j}+s'_{i-1,j-1}.
\end{equation*}
Thus $\Delta s_{i,j}=m^y_i+m^x_j$. The output is obtained by a
diagonal translation and charge conjugation, followed by a row and
column shift. The actions of $\mathcal C$ and $T_{xy}$ are
\begin{equation}
\mathcal C|\{s_{i,j}\}\rangle=|\{-s_{i,j}\}\rangle,
\qquad
T_{xy} |\{s_{i,j}\}\rangle = |\{s'_{i,j} = s_{i+1, j+1}\}\rangle. \label{eq:3.46_Zn}
\end{equation}
Therefore we have the fusion rule
\begin{equation}
\overline{\mathcal{N}}^{\text{sub}} \times \overline{\mathcal{N}}^{\text{sub}} = \frac{1}{N} \sum_{m_j^x, m_i^y} \prod_{i=1}^{L_x} (U_i^y)^{m_i^y} \prod_{j=1}^{L_y} (U_j^x)^{m_j^x} \mathcal{C} T_{xy}\,.
\label{eq:same_lattice_KW_square}
\end{equation}
The factor $1/N$ counts each row and column shift once. For $N=2$,
$\mathcal C=1$ and this gives the plaquette Ising self-fusion
of ref.~\cite{Cao:2023doz}. The one-site diagonal translation comes
from applying the plaquette-to-site relabeling~\eqref{eq:3.41_Zn} twice.

The plaquette commutation phases also fix the charge conjugation.
For a unit $e\in\mathbb Z_N$, the choice $W\mapsto\hat X^{e}$ requires
$X\mapsto\hat W^{-e^{-1}}$ to preserve the four corner commutators.
Two applications therefore invert $X$ at the translated site. The
opposite endpoint phases of a one-dimensional bond give a pure
translation. The inversion accounts for the conjugated coupling
in section~\ref{sec:parafermion_KW_comparison}.

\paragraph{Twisted square.}
With twists, write $\overline{\mathcal N}^{\mathrm{sub}}_{\mathbf t\to\mathbf t'}$
for the kernel~\eqref{eq:3.42_Zn} from $\mathbf t$ to $\mathbf t'$.
Matching the charge of the intermediate state in eq.~\eqref{eq:3.13_Zn}
makes the composition vanish unless
\begin{equation}
    \mathfrak t''{}^x_{j+\frac12}=-\mathfrak t^x_{j+\frac32}\,,\qquad
    \mathfrak t''{}^y_{i+\frac12}=-\mathfrak t^y_{i+\frac32}\,.
\end{equation}

For a source configuration $s$, define
$(T_{\mathbf t}s)_{ij}=\tilde s_{i+1,j+1}$, with $\tilde s$ the
$\mathbf t$-twisted extension. The spin configuration $-T_{\mathbf t}s$
has twist representative $t''^x_j=-t^x_{j+1}$,
$t''^y_i=-t^y_{i+1}$, $t''^{xy}=-t^{xy}$. For this representative,
\begin{equation}\label{eq:same_lattice_KW_square_twisted}
\begin{aligned}
\overline{\mathcal N}^{\mathrm{sub}}_{\mathbf t'\to\mathbf t''}\times\overline{\mathcal N}^{\mathrm{sub}}_{\mathbf t\to\mathbf t'}
=\omega^{-t^{xy}(t'^x_{L_y}+t'^y_{L_x}-t'^{xy})}\,\mathcal C\,T_{\mathbf t}\times\mathrm{Grid}_{\mathbf t'}\prod_{j=1}^{L_y}(U^x_j)^{t^x_j}\prod_{i=1}^{L_x}(U^y_i)^{t^y_i}\,.
\end{aligned}
\end{equation}
Here $\mathrm{Grid}_{\mathbf t'}$ is the twist-weighted sum in
eq.~\eqref{eq:same_lattice_adjoint_fusion}. Appendix~\ref{app:twisted_kw_square}
derives the phase by summing over the intermediate spins.
At $\mathbf t=\mathbf t'=\mathbf t''=0$, the result reduces to
eq.~\eqref{eq:same_lattice_KW_square}.

\section{Plaquette clock and parafermion models}
\label{sec:application}

In this section, we apply the generalized FK transformation to the plaquette clock model, which is the $\mathbb{Z}_N$ generalization of the plaquette Ising model. In terms of the twist differences $\mathfrak{t}_{j+\frac{1}{2}}^x\equiv t_{j+1}^x-t_j^x$ and $\mathfrak{t}_{i+\frac{1}{2}}^y\equiv t_{i+1}^y-t_i^y$, the twisted plaquette clock Hamiltonian preserving the $\mathbb{Z}_N$ subsystem symmetry is
\begin{equation}\label{eq:H_PClock_twisted}
\begin{aligned}
H_{\text{PClock}}
&= - \sum_{i=1}^{L_x-1}\sum_{j=1}^{L_y-1}
\left( Z_{i,j} Z_{i+1,j}^{\dagger} Z_{i,j+1}^\dagger Z_{i+1,j+1}
 + \text{h.c.} \right) \\
&\quad - \sum_{i=1}^{L_x}\sum_{j=1}^{L_y}
\left( X_{i,j}+\text{h.c.} \right) \\
&\quad - \sum_{i=1}^{L_x-1}
\left( \omega^{\mathfrak{t}_{i+\frac{1}{2}}^y}
 Z_{i,L_y} Z_{i+1,L_y}^{\dagger} Z_{i,1}^\dagger Z_{i+1,1}
 + \text{h.c.} \right) \\
&\quad - \sum_{j=1}^{L_y-1}
\left( \omega^{\mathfrak{t}_{j+\frac{1}{2}}^x}
 Z_{L_x,j} Z_{1,j}^{\dagger} Z_{L_x,j+1}^\dagger Z_{1,j+1}
 + \text{h.c.} \right) \\
&\quad - \left(
\omega^{\,\mathfrak{t}_{L_y+\frac{1}{2}}^x + \mathfrak{t}_{L_x+\frac{1}{2}}^y - \sum_{k=1}^{L_y} \mathfrak{t}_{k+\frac{1}{2}}^x}
Z_{L_x,L_y} Z_{1,L_y}^{\dagger} Z_{L_x,1}^\dagger Z_{1,1}
 + \text{h.c.} \right)\,,
\end{aligned}
\end{equation}
where ``$+\text{h.c.}$'' adds the Hermitian conjugate of the
preceding term. Under the $x$-direction Fradkin--Kadanoff map of section~\ref{sec:JW_map}, the operators $X_{i,j}$ map to
    \begin{equation}\label{eq:Xtogamma}
        X_{i,j} \xrightarrow{\mathrm{FK}_x} \omega^{(1-N)/2}\gamma_{i,j}^\dagger\gamma'_{i,j}\,,\quad (i=1,\cdots,L_x\,,\quad j=1,\cdots,L_y)
    \end{equation}
and the $\mathbb{Z}_N$ plaquette operator maps to the four-parafermion interaction term
\begin{equation}
    Z_{i,j}Z_{i+1,j}^\dagger Z_{i,j+1}^\dagger Z_{i+1,j+1}
    \xrightarrow{\mathrm{FK}_x}\omega\gamma'_{i,j}\gamma_{i+1,j}^\dagger\gamma_{i,j+1}^{\prime\dagger}\gamma_{i+1,j+1}\,,\quad (i\neq L_x)
\end{equation}
for $i\neq L_x$, and
    \begin{equation}
    Z_{L_x,j}Z_{1,j}^{\dagger}Z_{L_x,j+1}^{\dagger}Z_{1,j+1} \xrightarrow{\mathrm{FK}_x} \omega^{-1}(Q^x_{f,j})^{-1}Q^x_{f,j+1} \gamma'_{L_x,j}\gamma^\dagger_{1,j}
\gamma'^{\dagger}_{L_x,j+1}\gamma_{1,j+1}\,,
    \end{equation}
for $i=L_x$, where the $x$-boundary terms cross the row-major branch cut and acquire the invertible row-parity generators $Q^x_{f,j}$. The same replacement also holds for the corner $(i,j)=(L_x,L_y)$. The matched plaquette parafermion Hamiltonian $H_{\mathrm{Pfer}}:=\operatorname{FK}_x(H_{\mathrm{PClock}})$ is therefore
\begin{equation}\label{eq:H_Pfer_operator}
\begin{aligned}
H_{\text{Pfer}}
&= - \sum_{i=1}^{L_x-1}\sum_{j=1}^{L_y-1}
\left( \omega \gamma'_{i,j} \gamma_{i+1,j}^\dagger
\gamma'^\dagger_{i,j+1} \gamma_{i+1,j+1}
 + \text{h.c.} \right) \\
&\quad - \sum_{i=1}^{L_x}\sum_{j=1}^{L_y}
\left( \omega^{\frac{1-N}{2}}\gamma^\dagger_{i,j}\gamma'_{i,j}
 + \text{h.c.} \right) \\
&\quad - \sum_{i=1}^{L_x-1}
\left( \omega^{\mathfrak{t}_{i+\frac{1}{2}}^y+1}
\gamma'_{i,L_y}\gamma^\dagger_{i+1,L_y}
\gamma'^\dagger_{i,1}\gamma_{i+1,1}
 + \text{h.c.} \right) \\
&\quad - \sum_{j=1}^{L_y-1}
\left( \omega^{\mathfrak{t}_{j+\frac{1}{2}}^x-1}
(Q_{f,j}^x)^{-1} Q_{f,j+1}^x
\gamma'_{L_x,j}\gamma^\dagger_{1,j}
\gamma'^\dagger_{L_x,j+1}\gamma_{1,j+1}
 + \text{h.c.} \right) \\
&\quad - \left(
\omega^{\,\mathfrak{t}_{L_y+\frac{1}{2}}^x+\mathfrak{t}_{L_x+\frac{1}{2}}^y-\sum_{k=1}^{L_y}\mathfrak{t}_{k+\frac{1}{2}}^x-1}
(Q_{f,L_y}^x)^{-1} Q_{f,1}^x
\gamma'_{L_x,L_y}\gamma^\dagger_{1,L_y}
\gamma'^\dagger_{L_x,1}\gamma_{1,1}
 + \text{h.c.} \right).
\end{aligned}
\end{equation}
In a fixed parafermion-parity sector, $Q^x_{f,j}$ is replaced by its eigenvalue $u_{f,j}^x\in\{1,\omega,\dots,\omega^{N-1}\}$, which equals the bosonic charge $u_j^x$ after eq.~\eqref{eq:sector_relations} is imposed. Rewriting the bosonic twist labels in terms of the parafermionic ones via
    \begin{equation}
        \omega^{\mathfrak{t}^x_{f,j+\frac{1}{2}}}=\omega^{\mathfrak{t}^x_{j+\frac{1}{2}}}(u^x_j)^{-1}u^x_{j+1}\,,\quad \omega^{\mathfrak{t}^y_{f,i+\frac{1}{2}}}=\omega^{\mathfrak{t}^y_{i+\frac{1}{2}}}\,,
    \end{equation}
and we have
\begin{equation}\label{eq:H_Pfer_sector}
\begin{aligned}
H_{\text{Pfer}}
&= - \sum_{i=1}^{L_x-1}\sum_{j=1}^{L_y-1}
\left( \omega \gamma'_{i,j} \gamma^\dagger_{i+1,j}
\gamma'^\dagger_{i,j+1}\gamma_{i+1,j+1}
 + \text{h.c.} \right) \\
&\quad - \sum_{i=1}^{L_x}\sum_{j=1}^{L_y}
\left( \omega^{\frac{1-N}{2}}\gamma^\dagger_{i,j}\gamma'_{i,j}
 + \text{h.c.} \right) \\
&\quad - \sum_{i=1}^{L_x-1}
\left( \omega^{\mathfrak{t}_{f,i+\frac{1}{2}}^y+1}
\gamma'_{i,L_y}\gamma^\dagger_{i+1,L_y}
\gamma'^\dagger_{i,1}\gamma_{i+1,1}
 + \text{h.c.} \right) \\
&\quad - \sum_{j=1}^{L_y-1}
\left( \omega^{\mathfrak{t}_{f,j+\frac{1}{2}}^x-1}
\gamma'_{L_x,j}\gamma^\dagger_{1,j}
\gamma'^\dagger_{L_x,j+1}\gamma_{1,j+1}
 + \text{h.c.} \right) \\
&\quad - \left(
\omega^{\,\mathfrak{t}_{f,L_y+\frac{1}{2}}^x+\mathfrak{t}_{f,L_x+\frac{1}{2}}^y-\sum_{k=1}^{L_y}\mathfrak{t}_{f,k+\frac{1}{2}}^x-1}
\gamma'_{L_x,L_y}\gamma^\dagger_{1,L_y}
\gamma'^\dagger_{L_x,1}\gamma_{1,1}
 + \text{h.c.} \right)\,,
\end{aligned}
\end{equation}
and it is independent of the parafermion parity $u_f$.

Coupling both models to flat backgrounds as in section~\ref{sec:background_fields}, the background-coupled partition function of $H_{\mathrm{Pfer}}:=\operatorname{FK}_x(H_{\mathrm{PClock}})$ is related to that of $H_{\mathrm{PClock}}$ by eq.~\eqref{eq:boson_parafermion_duality_compact},
\begin{equation}
    Z_{\mathrm{Pfer}}(A^t,A^{xy})
    = \frac{1}{N^{L_y}}
    \sum_{b \in \mathcal{B}_A^{\rm cov}}
    \omega^{\operatorname{Arf}_{L_x,L_y}(A-b)}\,
    Z_{\mathrm{PClock}}(b^t,b^{xy}),
\end{equation}
where $\mathcal{B}_A^{\rm cov}$ is the cover set of flat subsystem holonomies satisfying the $A$-dependent congruences~\eqref{eq:gauge_constraints}; the equivalent quotient measure is eq.~\eqref{eq:gauge_sum_measure}. The phase is the parafermionization kernel derived above.

\subsection{Parafermionic Kramers--Wannier duality}
\label{sec:parafermion_KW_comparison}

\begin{figure}[htbp]
\centering
\begin{tikzcd}[column sep=10em,row sep=6em,
 cells={nodes={font=\normalsize}},
 every label/.append style={font=\small}]
 \mathcal B
 \arrow[r,leftrightarrow,"\text{Parafermionization}","\text{Bosonization}"']
 \arrow[d,leftrightarrow,"\text{Orbifolding}"']
 & \mathcal{PF}
 \arrow[d,leftrightarrow,"\mathcal D"]\\
 \widetilde{\mathcal B}=\mathcal B/\mathbb Z_N^{\mathrm{sub}}
 \arrow[r,leftrightarrow,"\text{Parafermionization}","\text{Bosonization}"']
 & \widetilde{\mathcal{PF}}
\end{tikzcd}
\caption{Parafermionization/Bosonization and subsystem KW duality. The quotient denotes
gauging the row and column $\mathbb Z_N$ subsystem symmetries,
including their global redundancy.}
\label{fig:parafermion_KW_square}
\end{figure}
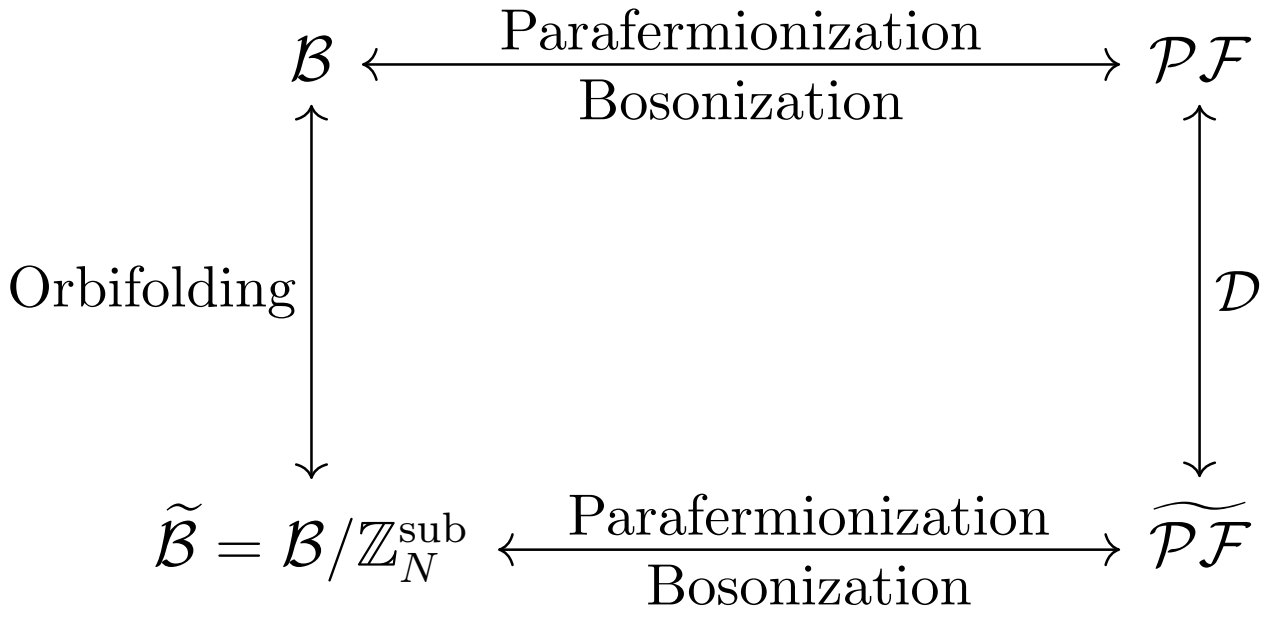

Beginning with a bosonic theory $\mathcal{B}$ with $\mathbb{Z}_N$ subsystem symmetry, one can parafermionize it by the $\text{FK}_x$ transformation discussed above, and we denote the dual theory by $\mathcal{PF}$. Alternatively, we can first consider performing a KW transformation by gauging the $\mathbb{Z}_N$ subsystem symmetry, which gives the dual $\widetilde{\mathcal{B}}=\mathcal{B}/\mathbb{Z}_N^{\text{sub}}$. Applying the $\text{FK}_x$ transformation to $\widetilde{\mathcal{B}}$ leads to another parafermionic theory, denoted by $\widetilde{\mathcal{PF}}$. See Figure~\ref{fig:parafermion_KW_square} for an illustration of the duality web.

The duality web then suggests a fermionic KW duality $\mathcal{D}$ relating $\mathcal{PF}$ with $\widetilde{\mathcal{PF}}$ defined by the composition
    \begin{equation}
        \mathcal{D} := \text{FK}_x \circ \text{KW}\circ \text{FK}_x^{-1}\,.
    \end{equation}
Under the KW transformation, the on-site $X_{i,j}$ operators become the clock plaquette operator $\hat{W}_{i,j}$ on the dual theory, while the clock plaquette operator $W_{i+\frac{1}{2},j+\frac{1}{2}}$ becomes the dual on-site operator $\hat{X}^{-1}_{i+\frac{1}{2},j+\frac{1}{2}}$. Here $\hat{X},\hat{W}$ live on the dual lattice with $\hat{W}_{i,j}=\hat{Z}_{i-\frac{1}{2},j-\frac{1}{2}} \hat{Z}^{\dagger}_{i+\frac{1}{2},j-\frac{1}{2}}\hat{Z}^{\dagger}_{i-\frac{1}{2},j+\frac{1}{2}}\hat{Z}_{i+\frac{1}{2},j+\frac{1}{2}}$.

Because of the KW transformation in the middle step, the composite transformation $\mathcal{D}$ swaps the quadratic on-site interactions with the quartic interaction. We introduce the complex couplings $h$ and $J$ for the quadratic terms and quartic terms, respectively. The parafermionic KW transformation maps the Hamiltonian according to
\begin{equation}\label{eq:parafermion_KW_Hamiltonian}
 H_{\mathrm{Pfer}}[\mathbf u_f,\mathbf t_f;h,J]\xrightarrow{\mathcal{D} = \text{FK}_x \circ \text{KW}\circ \text{FK}_x^{-1}}
 H_{\widetilde{\mathrm{Pfer}}}
   [\widetilde{\mathbf u}_f,\widetilde{\mathbf t}_f;J^*,h],
\end{equation}
where $\widetilde{\text{Pfer}}$ is defined on the dual lattice.

The complex conjugate in eq.~\eqref{eq:parafermion_KW_Hamiltonian} comes from the KW step. Under $\mathrm{FK}_x^{-1}$, the bulk terms of $H_{\mathrm{Pfer}}[h,J]$ become $-\sum(JW+\text{h.c.})-\sum(hX+\text{h.c.})$, and eq.~\eqref{eq:3.16_Zn} gives
\begin{equation*}
\begin{aligned}
\mathcal N^{\mathrm{sub}}\bigl(JW+J^*W^\dagger+hX+h^*X^\dagger\bigr)=\bigl(J^*\hat X+J\hat X^\dagger+h\hat W+h^*\hat W^\dagger\bigr)\mathcal N^{\mathrm{sub}}\,,
\end{aligned}
\end{equation*}
with the lattice labels suppressed. Since $W$ is mapped to $\hat X^{-1}$, the coefficient of $\hat X$ is $J^*$. The first argument multiplies the on-site term and the second the quartic term, so the dual couplings are $(J^*,h)$. The conjugation cannot be removed by choosing the other orientation of the kernel. As shown below eq.~\eqref{eq:same_lattice_KW_square}, exactly one of $W$ and $X$ is mapped to an inverse, and the alternative choice gives $(J,h^*)$, which $\mathcal C$ relates to $(J^*,h)$. After the relabeling~\eqref{eq:3.41_Zn}, applying the map twice gives $(h,J)\mapsto(h^*,J^*)$, which is the action of the factor $\mathcal C$ in eq.~\eqref{eq:same_lattice_KW_square}. At equal couplings, $\mathcal D$ is therefore a self-duality only for $h=J\in\mathbb R$. For $N=2$, the terms are Hermitian, only the real parts of the couplings enter, and the conjugation is invisible. This differs from the map $\mathsf S_\xi$ of section~\ref{sec:quartic}, which is complex linear and exchanges $h$ and $J$ without conjugation, eq.~\eqref{eq:quartic_bulk_exchange}. Its square is a translation dressed by parity operators, eq.~\eqref{eq:sxi_square_neutral}, and contains no charge conjugation.

To determine the sector map, we first use eq.~\eqref{eq:sector_relations}
to pass to the bosonic variables, apply the KW matching
\begin{equation}\label{eq:parafermion_KW_sector_matching}
 \hat u_{j+\frac12}^x=\omega^{-\mathfrak t_{j+\frac{1}{2}}^x},\qquad
 u_j^x=\omega^{\hat{\mathfrak t}_j^x},\qquad
 \hat u_{i+\frac12}^y=\omega^{-\mathfrak t_{i+\frac{1}{2}}^y},\qquad
 u_i^y=\omega^{\hat{\mathfrak t}_i^y},
\end{equation}
and then apply the target FK matching with the relabeling in
eq.~\eqref{eq:3.41_Zn}. The resulting target parafermion sectors are
\begin{equation}\label{eq:parafermion_KW_target_sector}
\begin{aligned}
\widetilde u_{f,j}^x
 &=\hat u_{j+\frac12}^x=\omega^{-\mathfrak t_{j+\frac{1}{2}}^x},
&\qquad
\widetilde u_{f,i}^y
 &=\hat u_{i+\frac12}^y=\omega^{-\mathfrak t_{i+\frac{1}{2}}^y},\\
\omega^{\widetilde{\mathfrak t}_{f,j+\frac{1}{2}}^x}
 &=\widetilde u_{f,j+1}^x\,\omega^{\hat{\mathfrak t}_{j+1}^x}
   (\widetilde u_{f,j}^x)^{-1}
 =u_{j+1}^x\omega^{\mathfrak t_{j+\frac{1}{2}}^x-\mathfrak t_{j+\frac{3}{2}}^x},
&\qquad
\omega^{\widetilde{\mathfrak t}_{f,i+\frac{1}{2}}^y}
 &=\omega^{\hat{\mathfrak t}_{i+1}^y}=u_{i+1}^y.
\end{aligned}
\end{equation}
Here the hatted quantities are the dual bosonic sectors. Under the relabeling
in eq.~\eqref{eq:3.41_Zn}, the target differences at $j+\frac12$ and $i+\frac12$
use $\hat{\mathfrak t}_{j+1}^x$ and $\hat{\mathfrak t}_{i+1}^y$, respectively; the twist-difference
variables determine the corner twist through the usual torus consistency
condition. Indices are understood cyclically. Expressed entirely in the source parafermion variables, using $u=u_f$, $\mathfrak t^y=\mathfrak t^y_f$, and $\omega^{\mathfrak t^x_{j+\frac12}}=\omega^{\mathfrak t^x_{f,j+\frac12}}u^x_{f,j}(u^x_{f,j+1})^{-1}$ from eq.~\eqref{eq:sector_relations_2}, the target sectors are
\begin{equation}\label{eq:parafermion_KW_target_sector_source}
\begin{aligned}
\widetilde u_{f,j}^x
 &=\omega^{-\mathfrak t^x_{f,j+\frac12}}\,u^x_{f,j+1}(u^x_{f,j})^{-1},
&\qquad
\widetilde u_{f,i}^y
 &=\omega^{-\mathfrak t^y_{f,i+\frac12}},\\
\omega^{\widetilde{\mathfrak t}_{f,j+\frac{1}{2}}^x}
 &=\omega^{\mathfrak t^x_{f,j+\frac12}-\mathfrak t^x_{f,j+\frac32}}\,
   u^x_{f,j}\,u^x_{f,j+2}\,(u^x_{f,j+1})^{-1},
&\qquad
\omega^{\widetilde{\mathfrak t}_{f,i+\frac{1}{2}}^y}
 &=u^y_{f,i+1}.
\end{aligned}
\end{equation}

\subsection{The \texorpdfstring{$\mathbb{Z}_N$}{ZN} quartic parafermion model}
\label{sec:quartic}

Replace the on-site field by a vertical parity coupling. We take
$L_x,L_y\ge2$ and first set $\mathfrak t^y_{f,i+\frac12}=0$,
allowing general vertical twists in section~\ref{sec:quartic_vertical}.
Then $\sum_j\mathfrak t^x_{f,j+\frac12}=t_f^{xy}=0$.
The row labels obey
\begin{equation}\label{eq:quartic_periodic_conventions}
  \gamma_{i,L_y+1}=q_y\gamma_{i,1}\,,\quad
  \gamma'_{i,L_y+1}=q_y\gamma'_{i,1}\,,\quad
  \mathfrak{t}_{f,j+L_y+\frac{1}{2}}^x=\mathfrak{t}_{f,j+\frac{1}{2}}^x\,,\quad
  u_{f,j+L_y}^{x}=u_{f,j}^{x}\,,
\end{equation}
where $t^y_{f,i}=t_f^y$ is independent of $i$. The common phase
$q_y=\omega^{t_f^y-1}$ cancels in each quartic monomial.
With these conventions, the Hamiltonian takes the form
\begin{equation}\label{eq:H_Qfer}
\begin{aligned}
H_{\text{Qfer}}
&= - \sum_{i=1}^{L_x-1}\sum_{j=1}^{L_y}
\left( \omega \gamma'_{i,j}\gamma^\dagger_{i+1,j}
\gamma'^\dagger_{i,j+1}\gamma_{i+1,j+1}
 + \text{h.c.} \right) \\
&\quad - \sum_{i=1}^{L_x}\sum_{j=1}^{L_y}
\left( \omega \gamma_{i,j}\gamma'^\dagger_{i,j}
\gamma^\dagger_{i,j+1}\gamma'_{i,j+1}
 + \text{h.c.} \right) \\
&\quad - \sum_{j=1}^{L_y}
\left( \omega^{\mathfrak{t}_{f,j+\frac{1}{2}}^x-1}
\gamma'_{L_x,j}\gamma^\dagger_{1,j}
\gamma'^\dagger_{L_x,j+1}\gamma_{1,j+1}
 + \text{h.c.} \right)\,.
\end{aligned}
\end{equation}
In the following, we denote the three types of interaction terms as
\begin{align}
&A_{i,j}:=\omega\gamma'_{i,j}\gamma^\dagger_{i+1,j}
\gamma'^\dagger_{i,j+1}\gamma_{i+1,j+1}\,,\quad (i<L_x),\label{eq:quartic_A_def}\\
&B_{i,j}:=\omega\gamma_{i,j}\gamma'^\dagger_{i,j}
\gamma^\dagger_{i,j+1}\gamma'_{i,j+1},\quad (i\le L_x)\,,\label{eq:quartic_B_def}\\
&C_j:=\gamma'_{L_x,j}\gamma^\dagger_{1,j}
\gamma'^\dagger_{L_x,j+1}\gamma_{1,j+1}\,.\label{eq:quartic_C_def}
\end{align}
In clock variables, these interactions are local. The dictionary of section~\ref{sec:JW_map} gives
\begin{equation}\label{eq:quartic_bosonic_terms}
 \operatorname{FK}_x^{-1}(A_{i,j})=Z_{i,j}Z_{i+1,j}^\dagger Z_{i,j+1}^\dagger Z_{i+1,j+1}\quad(i<L_x,\ j<L_y),
 \qquad
 \operatorname{FK}_x^{-1}(B_{i,j})=X_{i,j}^\dagger X_{i,j+1},
\end{equation}
where for $j=L_y$ the second relation holds with $X_{i,L_y+1}\equiv X_{i,1}$, since the phase $q_y$ cancels. The remaining terms, $A_{i,L_y}$ and $\kappa_jC_j$, are the images of the $y$-seam plaquettes and of the twisted $x$-seam plaquettes, as in eq.~\eqref{eq:H_Pfer_sector} with $\mathfrak t^y_{f,i+\frac12}=0$. Hence, in each row-charge sector, $H_{\mathrm{Qfer}}$ is the $\mathrm{FK}_x$ image of the bosonic Hamiltonian
\begin{equation}\label{eq:H_QClock}
 H_{\mathrm{QClock}}
 =H_{\mathrm{PClock}}\big|_{\text{plaquette terms}}
 -\sum_{i=1}^{L_x}\sum_{j=1}^{L_y}\left(X_{i,j}^\dagger X_{i,j+1}+\text{h.c.}\right),
\end{equation}
in which the on-site field of the plaquette clock model~\eqref{eq:H_PClock_twisted} is replaced by a vertical two-site coupling. Its vertical twist differences vanish, and its horizontal twist differences are related to $\mathfrak t^x_{f,j+\frac12}$ by eq.~\eqref{eq:sector_relations_2}. Both types of terms in $H_{\mathrm{QClock}}$ commute with all row and column generators.

The interaction terms suggest a permutation duality exchanging the two kinds of parafermions
\begin{equation}
    \gamma_{i,j}\mapsto\gamma'_{i,j}\,,\quad \gamma'_{i,j}\mapsto\gamma_{i+1,j}\,,
\end{equation}
which exchanges the two types of
interaction, $A_{i,j}$ and $B_{i,j}$. We introduce the ordered sequence along each row
    \begin{equation}
        \gamma_{1,j}\,,\gamma'_{1,j}\,, \gamma_{2,j}\,,\gamma'_{2,j}\,,\cdots
    \end{equation}
the map advances the sequence by one parafermion, or half a lattice spacing, and maps the last parafermion $\gamma'_{L_x,j}$ back to $\gamma_{1,j}$. On a fixed row, denoting $\alpha_{2i-1,j}=\gamma_{i,j}$ and $\alpha_{2i,j}=\gamma'_{i,j}$, we have the algebra
    \begin{equation}
        \alpha_{m,j} \alpha_{n,j} = \omega \alpha_{n,j} \alpha_{m,j}\,,\quad (m< n)
    \end{equation}
for $m,n=1,\cdots,2L_x$. Therefore the permutation duality preserves the algebra except for the pairs $(\alpha_{m,j},\alpha_{2L_x,j})$ with $1\leq m<2L_x$, where $\alpha_{2L_x,j}$ is mapped to $\alpha_{1,j}$ so that their images satisfy
    \begin{equation}
        \alpha_{m+1,j} \alpha_{1,j} = \omega^{-1} \alpha_{1,j}\alpha_{m+1,j}.
    \end{equation}

To preserve the parafermion algebra on the torus lattice, we multiply the images by a common
reference factor $\gamma_{1,j}^{-2}$ on each row and define the $\mathsf S_\xi$ map
\begin{equation}\label{eq:quartic_halfshift_map}
\begin{aligned}
 \widetilde\gamma_{i,j}
 &=\mathsf S_\xi(\gamma_{i,j})
 =\gamma_{1,j}^{-2}\gamma'_{i,j}\,,&&1\leq i\leq L_x\,,\\
 \widetilde\gamma'_{i,j}
 &=\mathsf S_\xi(\gamma'_{i,j})
 =\gamma_{1,j}^{-2}\gamma_{i+1,j}\,,&&1\leq i<L_x\,,\\
 \widetilde\gamma'_{L_x,j}
 &=\mathsf S_\xi(\gamma'_{L_x,j})
 =\xi_j \gamma_{1,j}^{-1}\,,
\end{aligned}
\end{equation}
where $\xi_j = \omega^{t_{f,j}^x-1}$ labels the twist along the $x$ direction and satisfies $\xi_j^N=1$ and $\xi_{j+L_y}=\xi_j$. One can check that the map preserves the parafermion algebra. For each row we have
    \begin{equation}
    \begin{gathered}
        (\alpha_{1,j}^{-2} \alpha_{m,j})(\alpha_{1,j}^{-2} \alpha_{n,j})=\omega(\alpha_{1,j}^{-2} \alpha_{n,j})(\alpha_{1,j}^{-2} \alpha_{m,j})\,,\quad (2\leq m<n\leq 2L_x)\\
        (\alpha_{1,j}^{-2} \alpha_{m,j})(\alpha_{1,j}^{-1})=\omega(\alpha_{1,j}^{-1})(\alpha_{1,j}^{-2} \alpha_{m,j})\,.\quad (2\leq m\leq 2L_x)
    \end{gathered}
    \end{equation}
For different rows $j<j'$, each image has total parafermion exponent $-1$, so the exchange factor remains $\omega^{(-1)(-1)}=\omega$. Moreover,
    \begin{equation}
        (\alpha_{1,j}^{-2} \alpha_{m,j})^N=\omega^{N(N-1)}\alpha_{1,j}^{-2N}\alpha_{m,j}^N=1\,,\quad (\xi_j\alpha^{-1}_{1,j})^N=1\,.
    \end{equation}
The inverse transformation is obtained by
    \begin{equation}
    \begin{gathered}
        \gamma_{1,j}=\xi_j (\widetilde{\gamma}'_{L_x,j})^{-1}\,,\quad \gamma_{i+1,j}=\gamma_{1,j}^2 \widetilde{\gamma}'_{i,j}\,,\quad (1\leq i<L_x)\\
        \gamma'_{i,j} = \gamma^2_{1,j} \widetilde{\gamma}_{i,j}\,.\quad (1\leq i\leq L_x)
    \end{gathered}
    \end{equation}
Therefore $\mathsf S_\xi$ is a complex-linear $*$-automorphism of the full finite parafermion algebra for all $N$. In particular, when $N=2$ the reference factor $\gamma^{-2}_{1,j}=1$, and the map reduces to the Majorana half-shift with $\xi_j=\pm1$.

The common reference factors cancel in the quartic interactions. Using the ordered monomial defined above, we obtain
\begin{equation}\label{eq:quartic_bulk_exchange}
 \mathsf S_\xi(B_{i,j})=A_{i,j},\qquad
 \mathsf S_\xi(A_{i,j})=B_{i+1,j},\qquad i<L_x,
\end{equation}
and at the $x$-boundary
\begin{equation}\label{eq:quartic_boundary_map}
 \mathsf S_\xi(B_{L_x,j})
 =\omega^{-1}\frac{\xi_{j+1}}{\xi_j}C_j = \kappa_jC_j\,,\quad 
 \mathsf S_\xi(C_j)
 =\omega\frac{\xi_j}{\xi_{j+1}}B_{1,j}=\kappa_j^{-1} B_{1,j}\,,
\end{equation}
where $\kappa_j:=\omega^{\mathfrak{t}^x_{f,j+\frac{1}{2}}-1}$. To examine the self-duality of the Hamiltonian, let us write eq.~\eqref{eq:H_Qfer} as
    \begin{equation}
        H_{\text{Qfer}} = - \sum_{i=1}^{L_x-1}\sum_{j=1}^{L_y} \left( A_{i,j} + A_{i,j}^{\dagger}\right) - \sum_{i=1}^{L_x}\sum_{j=1}^{L_y} ( B_{i,j}+ B_{i,j}^{\dagger}) - \sum_{j=1}^{L_y} (\kappa_j C_j+ \kappa^*_jC_j^{\dagger})\,,
    \end{equation}
and it is easy to see
    \begin{equation}\label{eq:quartic_selfdual}
        \mathsf S_\xi(H_{\text{Qfer}})=H_{\text{Qfer}}\,.
    \end{equation}
More generally, if we add the complex coupling $h$ to the interaction $B_{i,j}$ and $J$ to the $A_{i,j}$ and $\kappa_jC_j$, then the duality swaps $h$ with $J$, and it becomes a self-duality symmetry when $h=J$.

We then examine the action of $\mathsf S_\xi$ on the charge sectors. The invariance of the Hamiltonian does not require every charge sector to be invariant. Recall that the row and column charge operators are defined by \eqref{eq:parafermion_charge_operators} as
\begin{equation}
    Q_{f,j}^x =\,\prod_{i=1}^{L_x} p_{i,j}\,,\quad
    Q_{f,i}^y=\,\prod_{j=1}^{L_y} p_{i,j}\,,\quad p_{i,j}=\omega^{(1-N)/2} \gamma_{i,j}^\dagger \gamma'_{i,j}\,.
    \end{equation}
The on-site parity $p_{i,j}$ transforms according to
    \begin{equation}
        \mathsf S_\xi(p_{i,j})=\omega^{(1-N)/2} (\gamma_{1,j}^{-2} \gamma'_{i,j})^{\dagger}(\gamma_{1,j}^{-2} \gamma_{i+1,j})=\omega^{(1-N)/2}(\gamma'_{i,j})^{\dagger} \gamma_{i+1,j}\,,
    \end{equation}
for $1\leq i<L_x$, and
    \begin{equation}
        \mathsf S_\xi(p_{L_x,j})=\omega^{(1-N)/2}\xi_j (\gamma'_{L_x,j})^{\dagger} \gamma_{1,j}
    \end{equation}
for $i=L_x$. To form the row charge, we multiply these images in increasing
$i$. Moving the terminal $\gamma_{1,j}$ back to the first site gives
cancelling exchange phases as it passes each neutral pair; reordering the
remaining $L_x-1$ factors uses
$\gamma_{i,j}\gamma'_{i,j}{}^\dagger=\omega^{-1}\gamma'_{i,j}{}^\dagger\gamma_{i,j}$.
Writing $c=\omega^{(N-1)/2}$, we obtain
    \begin{equation}\label{eq:quartic_Q_action}
        \begin{aligned}
        \mathsf S_\xi(Q^x_{f,j})
        &=\omega^{-(L_x-1)}c^{-L_x}\xi_j
          \prod_{i=1}^{L_x}\gamma'_{i,j}{}^\dagger\gamma_{i,j}\\
        &=\omega\xi_j(Q^x_{f,j})^{-1}
         =\omega^{t^x_{f,j}}(Q^x_{f,j})^{-1}\,.
        \end{aligned}
    \end{equation}
Here we used $(Q^x_{f,j})^{-1}=c^{L_x}\prod_i\gamma'_{i,j}{}^\dagger\gamma_{i,j}$,
$c^{-2}=\omega$, and $\xi_j=\omega^{t^x_{f,j}-1}$. Since $\mathsf S_\xi$
relates neighboring columns, its action on $Q^y_{f,i}$ gives
    \begin{equation}
        \widetilde{Q}_{f,i+\frac{1}{2}}^y:=\mathsf S_\xi(Q^y_{f,i})
        = \prod_{k=1}^{L_y}\omega^{(1-N)/2}(\gamma'_{i,k})^{\dagger} \gamma_{i+1,k}\,,\quad (1\leq i<L_x)
    \end{equation}
for $1\leq i<L_x$, and
    \begin{equation}
        \widetilde{Q}_{f,\frac{1}{2}}^y:=\mathsf S_\xi(Q^y_{f,L_x})
        = \prod_{k=1}^{L_y}\omega^{(1-N)/2}\xi_k(\gamma'_{L_x,k})^{\dagger} \gamma_{1,k}\,,
    \end{equation}
for $i=L_x$. These are horizontal-link operators, distinct from the original column-charge
operators $Q^y_{f,i}$ and row-charge operators $Q^x_{f,j}$.

Therefore we resolve only the row charges and define the sector-resolved partition function
    \begin{equation}
        Z_{\text{Qfer}}[u^x_{f,j},t^x_{f,j}] = \operatorname{Tr}_{\mathcal H_{\mathbf t_f}} \left[\prod_{j=1}^{L_y} \Pi^x_{f,j}  e^{-\beta H_{\text{Qfer}}}\right]\,,\quad \Pi^x_{f,j}=\frac{1}{N}\sum_{W=0}^{N-1}\left((u^x_{f,j})^{-1}Q^x_{f,j}\right)^{W}\,.
    \end{equation}
 At the equal couplings considered above, $\mathsf S_\xi(H_{\text{Qfer}})=H_{\text{Qfer}}$, so the transformed sector is evaluated in the same model and we have
    \begin{equation}\label{eq:Z_Qfer_selfdual}
        Z_{\text{Qfer}}[u^x_{f,j},t^x_{f,j}] = Z_{\text{Qfer}}[\tilde{u}^x_{f,j},t^x_{f,j}]\,,
    \end{equation}
where \eqref{eq:quartic_Q_action} implies
    \begin{equation}
        \tilde{u}^x_{f,j}= (u^x_{f,j})^{-1} \omega^{t^x_{f,j}}\,.
    \end{equation}
A common shift $t^x_{f,j}\mapsto t^x_{f,j}+a$ changes the target
charge by $\omega^a$ and leaves every $\kappa_j$ fixed. Define
$R_a$ to fix all generators except the last primed one on each row:
\begin{equation*}
\begin{aligned}
 R_a(\gamma'_{L_x,j})&=\omega^a\gamma'_{L_x,j},\\
 \mathsf S_{\omega^a\xi}&=\mathsf S_\xi\circ R_a .
\end{aligned}
\end{equation*}
The phases cancel between adjacent rows in $B_{L_x,j}$ and $C_j$.
Thus $R_a$ is an internal symmetry. On $p_{i,j}=X_{i,j}$,
$\mathsf S_\xi$ produces a horizontal link, whereas full subsystem
KW duality $\mathcal D$ produces a plaquette.

\subsubsection{Bosonic interpretation: gauging the row symmetries}
\label{sec:quartic_rowkw}

The clock interactions~\eqref{eq:quartic_bosonic_terms} suggest
gauging only the rows. For bosonic row twists $t_j$, define
\begin{equation}\label{eq:row_bond}
 b_{i,j}(t):=Z_{i,j}Z^\dagger_{i+1,j}\quad(i<L_x),\qquad b_{L_x,j}(t):=\omega^{-t_j}Z_{L_x,j}Z^\dagger_{1,j},
\end{equation}
so that $b_{L_x,j}(t)=Z_{L_x,j}Z^\dagger_{L_x+1,j}$ for the row twist $t_j$, and $W_{i+\frac12,j+\frac12}=b_{i,j}b^\dagger_{i,j+1}$.

Identify each dual link $(i+\frac12,j)$ with $(i+1,j)$. The product
of one-dimensional KW maps from $t$ to $\tilde t$ has kernel
\begin{equation}\label{eq:row_kw}
\begin{aligned}
 \overline{\mathcal N}_{\mathrm{row}}(t\to\tilde t)\,|\{s\}\rangle&=\frac{1}{N^{L_xL_y/2}}\sum_{\{s'\}}\omega^{\phi(s,s')}|\{s'\}\rangle,\\
 \phi(s,s')&=\sum_{j=1}^{L_y}\Big[\sum_{i=1}^{L_x}s_{i,j}\big(s'_{i+1,j}-s'_{i,j}\big)-t_j\,s'_{1,j}\Big],
\end{aligned}
\end{equation}
with $s'_{L_x+1,j}=s'_{1,j}+\tilde t_j$. The coefficients of
$s_{i,j}$ and $s'_{i+1,j}$ in the bulk are $s'_{i+1,j}-s'_{i,j}$
and $s_{i,j}-s_{i+1,j}$. At the seam the coefficients of $s_{L_x,j}$
and $s'_{1,j}$ are $s'_{1,j}+\tilde t_j-s'_{L_x,j}$ and
$s_{L_x,j}-s_{1,j}-t_j$. Hence
\begin{equation}\label{eq:row_kw_intertwining}
 \overline{\mathcal N}_{\mathrm{row}}\,X_{i,j}=b_{i,j}(\tilde t)^\dagger\,\overline{\mathcal N}_{\mathrm{row}},\qquad
 \overline{\mathcal N}_{\mathrm{row}}\,b_{i,j}(t)=X^\dagger_{i+1,j}\,\overline{\mathcal N}_{\mathrm{row}},
\end{equation}
where $X_{L_x+1,j}=X_{1,j}$. Taking row products gives the charge
selection rules. Between configurations $r$ and $s$, the sum
over $s'$ in the adjoint product enforces
$s_{i,j}-r_{i,j}=m_j$ with weight $\omega^{m_j\tilde t_j}$ per row.
Thus
\begin{equation}\label{eq:row_kw_selection}
 \overline{\mathcal N}_{\mathrm{row}}U^x_j=\omega^{\tilde t_j}\,\overline{\mathcal N}_{\mathrm{row}},\qquad
 U^x_j\,\overline{\mathcal N}_{\mathrm{row}}=\omega^{t_j}\,\overline{\mathcal N}_{\mathrm{row}},\qquad
 \overline{\mathcal N}_{\mathrm{row}}^\dagger\overline{\mathcal N}_{\mathrm{row}}=N^{L_y}\prod_{j=1}^{L_y}P_{u^x_j=\omega^{\tilde t_j}} .
\end{equation}
Only the sector $u^x_j=\omega^{\tilde t_j}$ survives, with output
charge $\omega^{t_j}$. By~\eqref{eq:row_kw_intertwining},
$b_{i,j}b_{i,j+1}^\dagger$ maps to $X_{i+1,j}^\dagger X_{i+1,j+1}$
and $X_{i,j}^\dagger X_{i,j+1}$ maps to a plaquette. Hence
\begin{equation}\label{eq:row_kw_hamiltonian}
 \overline{\mathcal N}_{\mathrm{row}}\,H_{\mathrm{QClock}}(t;J,h)=H_{\mathrm{QClock}}(\tilde t;h,J)\,\overline{\mathcal N}_{\mathrm{row}},
\end{equation}
where $J$ and $h$ multiply the plaquette and vertical terms.
At $J=h$ the couplings are self-dual. The image of $U_i^y$ is
$\prod_j b_{i,j}(\tilde t)^\dagger$, the link operator
$\widetilde Q^y_{f,i+\frac12}$ in the matched sector.

The parafermions generate the full matrix algebra, so a unitary
$U_\xi$, unique up to phase, implements
$\mathsf S_\xi(\mathcal O)=U_\xi\mathcal O U_\xi^\dagger$.
At fixed parafermionic twists the bosonic seam depends on the row
charge. To include all sectors, define
\begin{equation*}
\begin{aligned}
 \bar b_{i,j}&=b_{i,j}(t) \qquad (i<L_x),\\
 \bar b_{L_x,j}&=\omega^{-t^x_{f,j}}Q^x_{f,j} Z_{L_x,j}Z_{1,j}^\dagger,\\
 \prod_i\bar b_{i,j}&=\omega^{-t^x_{f,j}}Q^x_{f,j}.
\end{aligned}
\end{equation*}
Then for every cyclic $i$,
\begin{equation}\label{eq:sxi_clock}
\begin{aligned}
 \mathsf S_\xi(X_{i,j})&=\bar b_{i,j}^\dagger,\\
 \mathsf S_\xi(\bar b_{i,j})&=X^\dagger_{i+1,j}.
\end{aligned}
\end{equation}
Indeed, for $i<L_x$, eqs.~\eqref{eq:klein_decomposition}
and~\eqref{eq:quartic_halfshift_map} give
\begin{equation*}
\begin{aligned}
 c^{-1}\gamma'^\dagger_{i,j}\gamma_{i+1,j}&=\bar b_{i,j}^\dagger,\\
 c^{-1}\gamma_{i+1,j}\gamma'^\dagger_{i+1,j}&=X^\dagger_{i+1,j}.
\end{aligned}
\end{equation*}
Equation~\eqref{eq:quartic_Q_action} exchanges $\prod_i X_{i,j}$
and $\prod_i\bar b_{i,j}^\dagger$. Dividing out the bulk factors
proves both seam relations.

On a source sector $\mathbf u=(\omega^{a_j})$ and its image
$\tilde u_j=\omega^{t^x_{f,j}-a_j}$, the bond $\bar b$ reduces to
$b(t)$ and $b(\tilde t)$, respectively, with
\begin{equation}\label{eq:sxi_twists}
 t_j=t^x_{f,j}-a_j,\qquad \tilde t_j=a_j.
\end{equation}
Thus $U_\xi$ obeys the row KW relations~\eqref{eq:row_kw_intertwining}
on this pair of sectors. The $X$'s and bonds generate the row-neutral
algebra, which acts irreducibly at fixed row charges. Hence
\begin{equation}\label{eq:sxi_row_kw}
 U_\xi P_{\mathbf u}=\lambda_{\mathbf u}\,N^{-L_y/2}\,\overline{\mathcal N}_{\mathrm{row}}(t\to\tilde t)\,P_{\mathbf u},\qquad |\lambda_{\mathbf u}|=1,
\end{equation}
where the normalization follows from eq.~\eqref{eq:row_kw_selection}.

\begin{figure}[htbp]
\centering
\begin{tikzcd}[column sep=8em,row sep=4em]
 \mathcal B/\mathbb Z_N^{\mathrm{sub}} \arrow[r,leftrightarrow,"\mathrm{FK}_x"] & \widetilde{\mathcal{PF}}\\
 \mathcal B \arrow[u,leftrightarrow,"\text{gauge rows and columns}"] \arrow[d,leftrightarrow,"\text{gauge rows}"'] \arrow[r,leftrightarrow,"\mathrm{FK}_x"] & \mathcal{PF} \arrow[u,leftrightarrow,"\mathcal D"'] \arrow[d,leftrightarrow,"\mathsf S_\xi"]\\
 \mathcal B/\mathbb Z_N^{\mathrm{rows}} \arrow[r,leftrightarrow,"\mathrm{FK}_x"] & \mathcal{PF}
\end{tikzcd}
\caption{Partial and full gauging of the subsystem symmetry and their parafermionic images. The plaquette clock model is self-dual under gauging rows and columns; the quartic model $H_{\mathrm{QClock}}$ is self-dual under gauging the rows. On the parafermionic side, gauging the rows becomes the automorphism $\mathsf S_\xi$.}
\label{fig:row_gauging_web}
\end{figure}
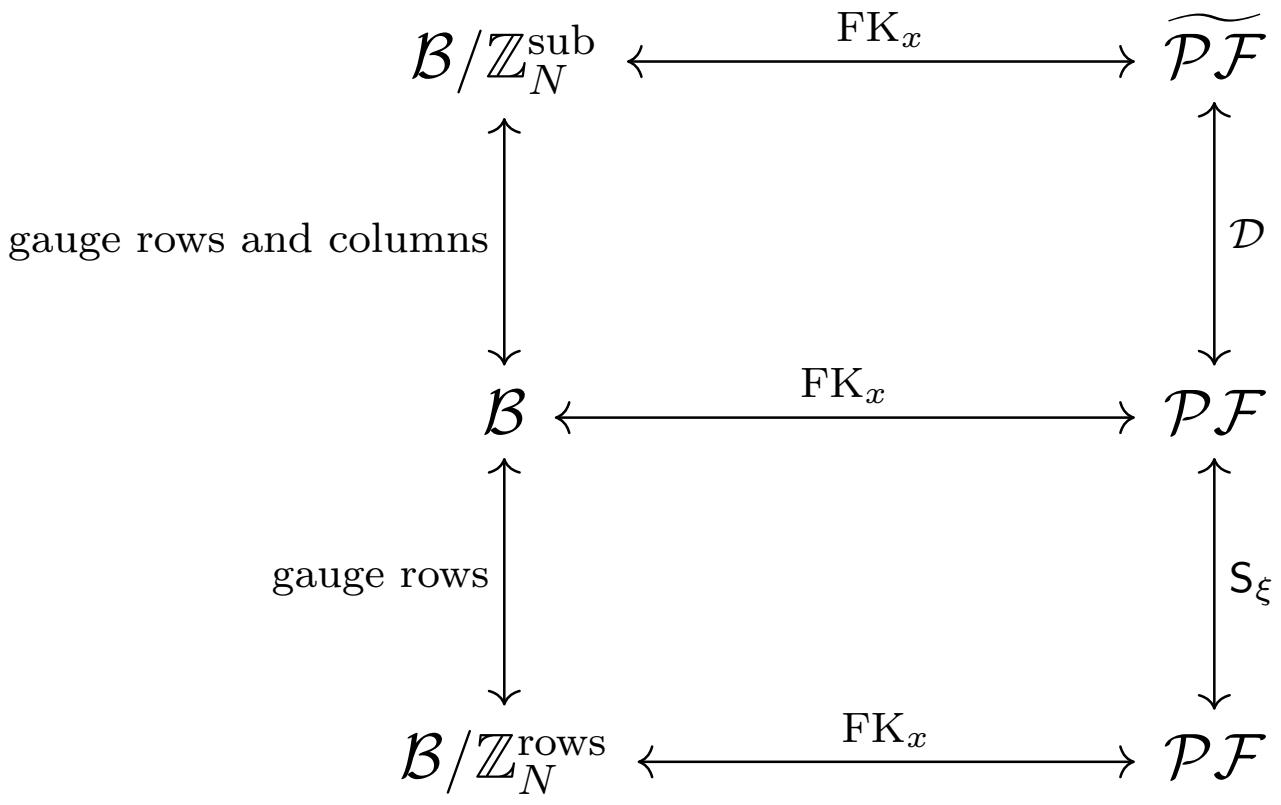

At fixed parafermionic twists, collecting all row sectors turns row
gauging into the automorphism $\mathsf S_\xi$. This extends the
one-dimensional KW half-translation~\cite{Fendley:2012vv,Seiberg2024}.
At fixed bosonic twists the projector in~\eqref{eq:row_kw_selection}
remains. Full KW also gauges the columns, which $\mathrm{FK}_x$
leaves bosonic, and gives the map $\mathcal D$ between lattices
shown in Figure~\ref{fig:row_gauging_web}.

\subsubsection{General vertical twists}
\label{sec:quartic_vertical}

A column twist multiplies a $y$-seam plaquette by
$\omega^{\mathfrak t^y_{i+\frac12}}$. Row gauging transfers this
phase to $X^\dagger_{i+1,L_y}X_{i+1,1}$, a twist by the dual column
symmetry $V_{i+1}=\prod_j Z_{i+1,j}$. To close the family under
gauging, allow both seam phases:
\begin{equation}\label{eq:H_Qfer_general}
 H_{\mathrm{Qfer}}(T,\Sigma)=-\sum_{j=1}^{L_y}\Big[\sum_{i=1}^{L_x-1}\omega^{T_i\delta_{j,L_y}}A_{i,j}
 +\sum_{i=1}^{L_x}\omega^{\Sigma_i\delta_{j,L_y}}B_{i,j}
 +\kappa_j\,\omega^{T_{L_x}\delta_{j,L_y}}C_j+\text{h.c.}\Big],
\end{equation}
with $T,\Sigma\in\mathbb Z_N^{L_x}$. The coefficients of the
automorphism use cyclic row labels,
\begin{equation*}
 \xi_{L_y+1}=\xi_1,\qquad
 \kappa_j=\omega^{-1}\xi_{j+1}/\xi_j .
\end{equation*}
For $\Sigma=0$, this is the $\mathrm{FK}_x$ image of
$H_{\mathrm{QClock}}$ in each matched sector, with $T_i=\mathfrak t^y_{i+\frac12}$
and $t_f^{xy}=t^{xy}=\sum_i T_i$. The geometric extension obeys
$t^x_{f,L_y+1}=t^x_{f,1}+t^{xy}$. In the corner exponent
of~\eqref{eq:H_Pfer_sector}, the extra winding cancels:
\begin{equation*}
\begin{aligned}
 &\mathfrak t^x_{f,L_y+\frac12}+T_{L_x}-t^{xy}-1\\
 &\qquad=t^x_{f,1}-t^x_{f,L_y}+T_{L_x}-1 .
\end{aligned}
\end{equation*}
This gives $\kappa_{L_y}\omega^{T_{L_x}}$. The other $y$-seam
plaquettes acquire $\omega^{T_i}$ and the vertical $X$ couplings
remain periodic. For general $\Sigma$, the exchanges
\eqref{eq:quartic_bulk_exchange} and~\eqref{eq:quartic_boundary_map}
carry the seam phases with their interaction terms, giving
\begin{equation}\label{eq:vertical_twist_map}
 \mathsf S_\xi\big(H_{\mathrm{Qfer}}(T,\Sigma)\big)=H_{\mathrm{Qfer}}(T',\Sigma'),\qquad
 T'_i=\Sigma_i,\qquad \Sigma'_i=T_{i-1},\qquad \Sigma'_1=T_{L_x}.
\end{equation}
The phases are fixed precisely when $T_i=\Sigma_i=\theta$ for
all $i$, so $t^{xy}=L_x\theta$. The original and dual column
symmetries then have equal, uniform twists.

\subsubsection{The square of \texorpdfstring{$\mathsf S_\xi$}{S}}
\label{sec:quartic_square}

Applying eq.~\eqref{eq:sxi_clock} twice gives a cyclic translation
on the row-neutral generators, including the seam:
\begin{equation}\label{eq:sxi_square_neutral}
\begin{aligned}
 \mathsf S_\xi^2(X_{i,j})&=X_{i+1,j},\\
 \mathsf S_\xi^2(\bar b_{i,j})&=\bar b_{i+1,j}.
\end{aligned}
\end{equation}
Charged operators retain a reference factor. Set
$a=\gamma_{1,j}$ and $p=p_{1,j}$. Since $\gamma'_{1,j}=c\,a p$
and $p a p^{-1}=\omega^{-1}a$,
\begin{equation*}
\begin{aligned}
 \mathsf S_\xi(a)&=c\,a^{-1}p,\\
 \mathsf S_\xi(a)^{-2}a^{-2}
   &=c^{-2}\omega^{-1}p^{-2}=p^{-2}.
\end{aligned}
\end{equation*}
Substitution into~\eqref{eq:quartic_halfshift_map} gives, for $i<L_x$,
\begin{equation}\label{eq:sxi_square_charged}
\begin{aligned}
 \mathsf S_\xi^2(\gamma_{i,j})&=p^{-2}\gamma_{i+1,j},\\
 \mathsf S_\xi^2(\gamma'_{i,j})&=p^{-2}\gamma'_{i+1,j}.
\end{aligned}
\end{equation}
At the seam,
\begin{equation}\label{eq:sxi_square_seam}
 \mathsf S_\xi^2(\gamma_{L_x,j})
   =\xi_j\mathsf S_\xi(a)^{-2}a^{-1}
   =\xi_j p^{-2}a .
\end{equation}
The primed relation follows from $\gamma'_{i,j}=c\,\gamma_{i,j}p_{i,j}$.
Since $\mathsf S_\xi^{2m}(p)=p_{1+m,j}$, one circuit picks up
each parity factor once and crosses the seam~\eqref{eq:operator_boundary} once:
\begin{equation}\label{eq:sxi_power_gamma}
\begin{aligned}
 \mathsf S_\xi^{2L_x}(\gamma_{i,j})
   &=\xi_j (Q^x_{f,j})^{-2}\gamma_{i,j}\\
   &=\omega^{t^x_{f,j}+1}\gamma_{i,j}(Q^x_{f,j})^{-2}.
\end{aligned}
\end{equation}
By~\eqref{eq:sxi_square_neutral}, $U_\xi^{2L_x}$ commutes with the
row-neutral algebra. Write its eigenvalue as $F(q)$ for
$Q^x_{f,j}=\omega^{q_j}$. Since $\gamma_{i,j}$ lowers $q_j$ by one,
\begin{equation*}
 \frac{F(q-e_j)}{F(q)}=\omega^{t^x_{f,j}+1-2q_j}.
\end{equation*}
The periodic solution, unique up to a common phase $\theta_0$, is
\begin{equation}\label{eq:sxi_power}
 U_\xi^{2L_x}=\theta_0\prod_{j=1}^{L_y}\omega^{q_j(q_j-t^x_{f,j})}.
\end{equation}
For fixed bosonic twists $t_j=t^x_{f,j}-q_j$ this is the character
$\prod_j(u^x_j)^{-t_j}$ up to phase. At fixed parafermionic twists
the exponent is quadratic in the charges. For $N=2$, $p^{-2}=1$ and
each row contributes its fermion parity for $t^x_{f,j}=0$ or the
identity for $t^x_{f,j}=1$, as in the Majorana chain~\cite{Seiberg2024}.

\subsection{Phases and consequences of the dualities}
\label{sec:phases}

Each KW map in Figure~\ref{fig:row_gauging_web} exchanges two limiting
phases of its model, so a single transition between them must lie at
the self-dual point. The two maps constrain this point in different
ways. Full KW exchanges charges and twists. In the plaquette clock
model it equates the lowest charged gap with the minimum cost of a
nonzero twist and, under the assumptions stated below, obstructs a
single invertible gapped phase at self-duality. Row KW acts on the row
charges at fixed twist. In the quartic model it pairs charge sectors
and leads to exact degeneracies. We take real, nonnegative couplings.

\subsubsection{Full KW duality and the plaquette clock model}
\label{sec:phases_full}

Let $J$ be the plaquette coupling and $f$ the on-site field ($h$ in
eq.~\eqref{eq:parafermion_KW_Hamiltonian}). The two solvable limits
respond oppositely to charges and twists. At $J=0$ and $f>0$, the
product state with $X_{i,j}=1$ at every site is the unique ground
state for every twist, while a nonzero charge costs at least
$2f[1-\cos(2\pi/N)]$. At $f=0$ and $J>0$, the untwisted ground states
satisfy $\Delta_x\Delta_y s=0$, i.e., $s_{i,j}=\alpha_j+\beta_i$. The
redundancy $(\alpha_j,\beta_i)\sim(\alpha_j+c,\beta_i-c)$ leaves
$N^{L_x+L_y-1}$ configurations, which form the orbit of $s=0$ under
$\prod_j(U^x_j)^{\alpha_j}\prod_i(U^y_i)^{\beta_i}$. A Fourier
transformation gives one ground state per allowed charge sector, with
column and row order detected by horizontal and vertical $ZZ^\dagger$
bonds, respectively. Here charges cost nothing, while a nonzero twist
frustrates at least one plaquette and costs at least
$2J[1-\cos(2\pi/N)]$.

The FK map carries both phases to the parafermion model, where we
count states at fixed para-spin structure. By
eqs.~\eqref{eq:sector_relations_2} and~\eqref{eq:Z_bos_parafermion},
the ground state at $J=0$ is unique and neutral for each structure. At
$f=0$, the ordered bosonic states at zero twist map to
$\mathfrak t^y_f=t_f^{xy}=0$ with
\begin{equation}\label{eq:pf_ordered_sectors}
  u^x_{f,j+1}=\omega^{\mathfrak t^x_{f,j+\frac12}}\,u^x_{f,j}.
\end{equation}
These ratios leave one row parity free, and the
constraint~\eqref{eq:parafermion_generator_constraint} then fixes one
column parity, leaving $N\cdot N^{L_x-1}=N^{L_x}$ ordered states. The
horizontal bond $\gamma'_{i,j}\gamma^\dagger_{i+1,j}$ detects column
order, and incompatible vertical or corner twists cost a nonzero
energy. With open ends along $x$ and unfrustrated $y$ boundary
conditions, $\gamma_{1,j}$ and $\gamma'_{L_x,j}$ commute with every
internal neutral row bond, and hence with $H_{\mathrm{Pfer}}$ at
$f=0$. One pair of end modes per row~\cite{Fendley:2012vv} and $L_x-1$
bond values shared by all rows give $N^{L_y}N^{L_x-1}$ ground states.

For the clock model on a torus, full KW duality exchanges $J$ and $f$,
and with them the two phases. If a single transition separates them,
it lies at $J=f$. There KW relates different sectors of the same
Hamiltonian, and the relation is exact on any finite torus. To write
it, let $q=\log_\omega\mathbf u$ and label each twist difference by its
lower index,
$\mathfrak t^x_j=t^x_{j+1}-t^x_j$, and similarly for columns. Let
$\mathscr S$ shift both profiles by one site,
$(\mathscr S q)^x_j=q^x_{j+1}$ and $(\mathscr S q)^y_i=q^y_{i+1}$. The
selection rule and the adjoint
fusion~\eqref{eq:same_lattice_adjoint_fusion} then give a unitary
equivalence between matched sectors at $J=f>0$,
\begin{equation}\label{eq:KW_charge_twist}
\begin{gathered}
 \operatorname{Spec}H_{\mathrm{PClock}}[q,\mathfrak t]
 =\operatorname{Spec}H_{\mathrm{PClock}}[q',\mathfrak t'],\\
 (q',\mathfrak t')=\mathsf K(q,\mathfrak t):=(-\mathfrak t,\mathscr S q).
\end{gathered}
\end{equation}
Charges and twists thus trade places. Two exchanges give
$\mathsf K^2(q,\mathfrak t)=(-\mathscr S q,-\mathscr S\mathfrak t)$, a
diagonal translation combined with charge conjugation. The KW operator
has the same square on the untwisted neutral sector
$\mathcal H_{(0,0)}$. There all $N^{L_x+L_y-1}$ symmetry operators in
the adjoint product act as the identity, so the normalized same-lattice
operator is unitary, and eqs.~\eqref{eq:3.42_Zn}
and~\eqref{eq:same_lattice_KW_square} give
\begin{equation}\label{eq:KW_neutral_square}
 \mathcal V :=
 N^{-(L_x+L_y-1)/2}
 \left.\overline{\mathcal N}^{\mathrm{sub}}_{0\to 0}
 \right|_{\mathcal H_{(0,0)}},
 \qquad \mathcal V^2=\mathcal C\,T_{xy}.
\end{equation}
As in the Ising chain~\cite{Seiberg2024,Seiberg:2024LSM}, the duality
is a square root of a lattice translation. Here it also involves charge
conjugation, which acts nontrivially for $N>2$. This square reappears
below as an obstruction to a gapped self-dual phase.

The exchange constrains both the energy and the charge of a twist. We
begin with the energy. In the $Z$ basis a twist changes only diagonal
terms, while single-site shifts connect all configurations with
nonpositive off-diagonal matrix elements. The Perron--Frobenius
theorem~\cite{Tasaki:2020book} therefore gives a unique positive ground
state for each twist, which is neutral because the row and column
symmetries permute the configurations. Let $E_{\min}(q,\mathfrak t)$
be the lowest energy in a sector and $E_{\mathrm{gs}}(\mathfrak t)$ its
minimum over $q$. At $J=f>0$, eq.~\eqref{eq:KW_charge_twist} gives
\begin{equation*}
 E_{\mathrm{gs}}(\mathfrak t)=E_{\min}(0,\mathfrak t)
 =E_{\min}(-\mathfrak t,0).
\end{equation*}
As $\mathfrak t$ runs over nonzero twists, $-\mathfrak t$ runs over
all nonzero charges, so the lowest charged gap on the untwisted torus
is
\begin{equation*}
 \Delta_{\mathrm{ch}}
 =\min_{\mathfrak t\ne0}
 \bigl[E_{\mathrm{gs}}(\mathfrak t)-E_{\mathrm{gs}}(0)\bigr].
\end{equation*}
If the cost of some nonzero twist tends to zero along a sequence of
growing tori, the untwisted gap closes along that sequence.
Equation~\eqref{eq:sector_relations_2} transfers the sector energies
to the matched parafermionic sectors.

This identity does not depend on which phase occurs at the self-dual
point. Whether a single gapped phase can occur there depends on the
charge that each twist carries in the infrared (IR). Following the
$N=2$ gauging test of ref.~\cite{Cao:2023doz}, consider a gapped
phase that preserves the subsystem symmetries. We assume that its
response to flat backgrounds is invertible, with one IR state of
charge $\varphi(\mathfrak t)$ for each allowed twist $\mathfrak t$, and
that KW gauging commutes with the IR limit once nonuniversal energy
factors are removed. The sector multiplicities then obey
\begin{equation*}
\begin{aligned}
 m(q,\mathfrak t)&:=\dim\mathcal H_{\mathrm{IR}}(q,\mathfrak t)
       =\delta_{q,\varphi(\mathfrak t)},\\
 m^\vee(-\mathfrak t,\mathscr S q)&=m(q,\mathfrak t).
\end{aligned}
\end{equation*}
Only neutral states map to zero twist, so the ground-state degeneracy
of the gauged theory in the untwisted sector is
\begin{equation}\label{eq:GSD_dual}
 \mathrm{GSD}_{\mathrm{IR}}^\vee
   =\sum_{q'}m^\vee(q',0)
   =\#\{\mathfrak t:\varphi(\mathfrak t)=0\}.
\end{equation}
At finite size this degeneracy can be split, since different twists
can have different energies.

This count probes only the untwisted sector, whereas self-duality
requires $m^\vee=m$ in every sector, i.e., a commuting diagram
\begin{equation*}
\begin{array}{ccc}
\mathfrak t &\xrightarrow{\quad\varphi\quad}& q=\varphi(\mathfrak t)\\[5pt]
\Big\downarrow\rlap{$\scriptstyle\,-1$} &&
\Big\downarrow\rlap{$\scriptstyle\,\mathscr S$}\\[5pt]
-\mathfrak t &\xleftarrow{\quad\varphi\quad}& \mathscr S\varphi(\mathfrak t)
\end{array}
\end{equation*}
The upper arrow is the response of the original phase. The vertical
arrows are the KW exchange~\eqref{eq:KW_charge_twist}, which turns the
twist $\mathfrak t$ into the charge $-\mathfrak t$ and the charge $q$
into the twist $\mathscr S q$. In a self-dual phase the gauged theory
has the same response $\varphi$, shown by the lower arrow, so
\begin{equation}\label{eq:selfdual_response}
 \varphi\bigl(\mathscr S\varphi(\mathfrak t)\bigr)
       =-\mathfrak t\qquad\text{for all }\mathfrak t .
\end{equation}
This condition is necessary for the phase to be self-dual and
sufficient for $m^\vee=m$. If it fails, KW maps the phase to a
different one. If it holds, $\varphi$ is injective, since twists with
the same charge have the same left-hand side, and hence bijective,
since both label sets have $N^{L_x+L_y-1}$ elements.

The plaquette clock model itself cannot pass this test. If the IR
state at each twist inherits the charge of the finite-volume ground
state, the Perron--Frobenius argument gives $\varphi=0$, which violates
eq.~\eqref{eq:selfdual_response} for every nonzero twist. The gauged
theory would have $\mathrm{GSD}_{\mathrm{IR}}^\vee=N^{L_x+L_y-1}$, one
state per charge as in the ordered limit, instead of a single ground
state, although KW maps the Hamiltonian at $J=f$ to itself. Under these
assumptions the model is not in a single invertible gapped phase at
$J=f$. The argument relies on nonpositive off-diagonal elements, which
a self-dual perturbation need not preserve. We therefore ask whether
any invertible response can satisfy eq.~\eqref{eq:selfdual_response}.

The natural candidates are subsystem SPT (SSPT)
phases~\cite{You:2018SSPT,Devakul:2018fhz}, which bind charges to
twists. Write $a_j=\mathfrak t^x_j$, $b_i=\mathfrak t^y_i$ and
$W_j=W^B_{t,x;j}$. For the strong representative in eq.~(4.10) of
ref.~\cite{Jia:2025sspt}, eq.~\eqref{eq:W_twist_relation} brings the
row contribution to the exponent of $\omega$ to the form
\begin{equation*}
 k\sum_j a_j(W_j+W_{j+1})=\sum_j W_j\,k(a_{j-1}+a_j),
\end{equation*}
and eq.~\eqref{eq:Z_bos_gauge} gives the charges
\begin{equation*}
 q^x_j=k(a_{j-1}+a_j),\qquad q^y_i=k(b_{i-1}+b_i).
\end{equation*}
A unit twist thus binds charge $k$ to each of the two adjacent rows or
columns, and both charge sums equal $2kt^{xy}$. With
$\varphi_k=k(1+\mathscr S^{-1})$ and $k\in\mathbb Z_N$,
eq.~\eqref{eq:selfdual_response} requires
\begin{equation*}
 \varphi_k\mathscr S\varphi_k
 = k^2(\mathscr S+2+\mathscr S^{-1})=-\mathrm{id}.
\end{equation*}
Apply this to a unit twist on one row bond and one column bond, which
eq.~\eqref{eq:bosonic_twist_sum} allows with $t^{xy}=1$. On a cycle of
length $L$ the two neighbors of the twisted bond coincide only for
$L=2$. Matching the coefficients on the twisted bond and on its
neighbors gives
\begin{equation*}
 2k^2=-1,\qquad
 \begin{cases}
   k^2=0,& L\ge3,\\
   2k^2=0,& L=2
 \end{cases}
 \quad(\bmod\,N).
\end{equation*}
These conditions are incompatible for all $N\ge2$ and $L_x,L_y\ge2$.

The ground-state count alone can miss this failure. For $N=3$, $k=1$
and two odd lengths, neutrality requires alternating signs around each
cycle, so only the zero twist is neutral and
$\mathrm{GSD}_{\mathrm{IR}}^\vee=1$, although
eq.~\eqref{eq:selfdual_response} fails. For $N=2$ and $k=1$, neutral
profiles are constant in each direction, and the equal-sum constraint
leaves four choices for two even lengths and two otherwise, as in
ref.~\cite{Cao:2023doz}.

The representative $\varphi_k$ is only one response in its strong
class. Stacking one-dimensional SPT chains preserves the
class~\cite{Devakul:2018fhz} but can redistribute the induced charge
$\delta q=\varphi(\mathfrak t)-\varphi(0)$. To find the general SSPT
response, consider one such weak layer, periodic along $x$ on a strip
of $w$ adjacent rows. Its $\mathbb Z_N^w$ row symmetry acts
projectively on the ends of a long
segment~\cite{Pollmann:2010,Chen:2011oned,Schuch:2011}, and the right
edge operators define an alternating pairing $\Omega$,
\begin{equation*}
 V_jV_l=\omega^{\Omega_{jl}}V_lV_j,\qquad
 \Omega^T=-\Omega,\quad \Omega_{jj}=0.
\end{equation*}
The individual row twists $t^x_j$ enter through the gluing operator
$V(t^x)=\prod_l V_l^{t^x_l}$~\cite{Zaletel:2014flux}. Commuting $V_j$
past this operator gives the change in row charge,
\begin{equation*}
 V_j V(t^x) V_j^{-1}=\omega^{\delta q^x_j} V(t^x),
 \qquad \delta q^x=\Omega t^x ,
\end{equation*}
and the corresponding discrete-torsion phase is
$\omega^{W^T\Omega t^x}$~\cite{Vafa:1986wx,Dijkgraaf:1989pz}.

The column symmetries constrain $\Omega$. Each acts on the strip
through one rung, $R_i=\prod_{j\in\mathrm{strip}}X_{i,j}$, and the
untwisted ground state obeys $R_i|\psi\rangle=\chi_i|\psi\rangle$. In an
injective matrix product state, the tensors on the complementary
segment span the full matrix space, so the same relation holds on the
rung tensor,
\begin{equation*}
 \sum_s(R_i)_{ps}A_i^s=\chi_i A_i^p .
\end{equation*}
This identity does not involve the boundary matrix, so the twisted
gluing by $V(t^x)$ leaves every column charge unchanged. Moreover, the
product of all row symmetries on a segment is a product of rungs and
acts by a phase. Its edge operators therefore commute with every $V_l$,
which gives
\begin{equation*}
 \mathbf 1^T\Omega=0,\qquad \Omega\mathbf 1=0 .
\end{equation*}
The induced charges thus sum to zero and depend only on the
differences $a_j=t^x_{j+1}-t^x_j$, with $t^x$ extended across the seam
by its twist. Two rows force $\Omega=0$, and three rows leave a single
level $\lambda\in\mathbb Z_N$,
\begin{equation}\label{eq:weak_layer_response}
 \begin{pmatrix}\delta q^x_{j-1}\\ \delta q^x_j\\ \delta q^x_{j+1}\end{pmatrix}
 =\lambda\begin{pmatrix}0&1&-1\\-1&0&1\\1&-1&0\end{pmatrix}
 \begin{pmatrix}t^x_{j-1}\\ t^x_j\\ t^x_{j+1}\end{pmatrix}
 =\lambda\begin{pmatrix}-a_j\\ a_{j-1}+a_j\\-a_{j-1}\end{pmatrix}.
\end{equation}
A chain along $y$ redistributes column charges in the same way, and
under stacking all contributions add. For $\mathbb Z_N$ subsystem
symmetry the strong classes form $\mathbb Z_N$, one for each level $k$,
and weak layers are trivial under strong
equivalence~\cite{Devakul:2018fhz}. Up to the constant $\varphi(0)$,
every SSPT response is therefore $\varphi_k$ plus a sum of such layer
terms.

Layers of bounded width cannot restore self-duality in the
thermodynamic limit, and the obstruction extends beyond SSPT phases.
We give three arguments. The first uses the SSPT form of the response
on a torus with an even side. The second uses only locality and holds
on any large torus. The third replaces locality by inversion symmetry,
again on a torus with an even side. The first two need no spatial
symmetry.

We begin with SSPT responses on a torus with an even side. For even
$L_y$, consider pure row twists $(a,b)=(Ds,0)$ with periodic $s=t^x$
and $(Ds)_j=s_{j+1}-s_j$. The strong contribution $k(s_{j+1}-s_{j-1})$
and the contribution of each horizontal layer are alternating pairings
of $s$. The response of a vertical strip is gauge invariant and can be
evaluated with the twist on a plaquette column $i_0$ outside the strip,
$B^{xy}_{i,j}=\delta_{i,i_0}(Ds)_j$, where the strip sees no background.
Hence
\begin{equation*}
 \delta q(Ds,0)=(\Omega s,0),\qquad
 \Omega\mathbf 1=0 ,
\end{equation*}
with $\Omega$ now the total alternating pairing. Modulo a prime
$p\mid N$, a common shift of $s$ changes neither $Ds$ nor $\Omega s$,
so $\Omega$ defines an alternating form on
$\mathbb Z_p^{L_y}/\langle\mathbf 1\rangle$. This space has odd
dimension $L_y-1$, while an alternating form has even rank, also for
$p=2$. Hence some nonconstant $z$ obeys $\Omega z=0\bmod p$. Lifting
$z$ to integers and setting $s=(N/p)z$ gives, modulo $N$,
\begin{equation*}
 Ds\ne0,\qquad \Omega s=0,\qquad
 \varphi(Ds,0)=\varphi(0).
\end{equation*}
Two different twists then carry the same charge, in conflict with
eq.~\eqref{eq:selfdual_response}. The same holds for even $L_x$. The
argument uses only the alternating form of the response, so it allows
nonuniform stacks and strips of any width.

The second argument needs only a local response and applies to large
tori of either parity. Assume that on flat backgrounds the normalized
IR partition function factors exactly into local phases,
\begin{equation*}
 Z_{\mathrm{IR}}[B^t,B^{xy}]
 =\prod_P e^{i\mathcal L_P[B^t,B^{xy}]} ,
\end{equation*}
where each patch $P$ has spatial diameter at most $r$ in lattice
units, independent of system size, and only the product must be gauge
invariant. This assumption concerns the IR response and is separate
from microscopic locality. Equation~(4.23) of
ref.~\cite{Furukawa:2026response} gives an example.

Locality makes the induced charges linear and finite-range. To see
this, take $L_x,L_y\ge2r+2$, so that both cycles admit separations
greater than $r$. For static
$B_{ij}=B^{xy}_{i,j}$, eq.~\eqref{eq:W_twist_relation} gives
\begin{equation*}
 a_j=\sum_i B_{ij},\qquad b_i=\sum_j B_{ij},\qquad
 \sum_j a_j=\sum_i b_i=t^{xy}.
\end{equation*}
These sums determine the spatial gauge class. If $\delta B$ has zero
row and column sums, then $g_{ij}=-\sum_{m<i,n<j}\delta B_{mn}$ is
periodic and $\delta B=-\Delta_x\Delta_y g$ by
eq.~\eqref{eq:B_spatial_gauge}. To measure the charge of row $j$,
insert $U_j^x$ on one time slice, i.e., set $B^t=e_j$, equal to one on
that row and slice and zero elsewhere. The background remains flat
since $\Delta_x e_j=0$. By eq.~\eqref{eq:Z_bos_gauge}, the single IR
state gives
\begin{equation*}
 F_j(B):=\frac{Z_{\mathrm{IR}}[e_j,B]\,Z_{\mathrm{IR}}[0,0]}
 {Z_{\mathrm{IR}}[0,B]\,Z_{\mathrm{IR}}[e_j,0]}
 =\omega^{\delta q^x_j}.
\end{equation*}
Patches away from the insertion cancel in this ratio, so $F_j$ depends
only on $B$ within distance $r$ of row $j$.

First, the row charge depends only on $a$. At fixed $a$, any allowed
change $b\to b'$ can be made on a row $j_*$ more than $r$ away from
$j$,
\begin{equation*}
 B_{i j_*}\ \longmapsto\ B_{i j_*}+b'_i-b_i,\qquad
 \sum_i(b'_i-b_i)=0 .
\end{equation*}
The zero sum preserves $a$, and the separation leaves $F_j$ unchanged,
so $F_j(B)=F_j(a)$ even when $t^{xy}\ne0$. Second, the induced charge is
additive. Since the row charge does not see the column profile, we can
place $a$ and $a'$ on columns more than $r$ apart,
\begin{equation*}
 B_{ij}=\delta_{i,i_1}a_j+\delta_{i,i_2}a'_j .
\end{equation*}
No patch meets both columns, so the normalized factors multiply,
\begin{equation*}
 F_j(a+a')=F_j(a)F_j(a'),\qquad
 \delta q^x_j(a+a')=\delta q^x_j(a)+\delta q^x_j(a').
\end{equation*}
Additivity gives $\mathbb Z_N$-linearity, and placing $a$ on a single
column shows that only entries within $r$ rows of $j$ contribute. With
the same argument for columns,
\begin{equation}\label{eq:local_twist_response}
 \delta q^x=\rho a,\qquad \delta q^y=\rho' b ,
\end{equation}
where both matrices have range at most $r$, with coefficients that may
still depend on position.

Self-duality now makes this response a square root of a translation.
Subtracting eq.~\eqref{eq:selfdual_response} at zero twist from the
same equation at $(a,b)$ cancels the constant charge $\varphi(0)$.
Since every $a$ admits a $b$ of equal sum, the full row space obeys
\begin{equation*}
 \rho\mathscr S\rho=-\mathrm{id},\qquad
 (\mathscr S\rho)^2=-\mathscr S .
\end{equation*}
One KW exchange thus acts on the difference of two row profiles by
$\mathscr S\rho$, and two exchanges by $-\mathscr S$, as in
$\mathsf K^2$. A linear map commutes with its square, so
$\mathscr S\rho$ commutes with $\mathscr S$, and
\begin{equation}\label{eq:half_translation}
 \rho\mathscr S=\mathscr S\rho,\qquad
 \rho^2=-\mathscr S^{-1}.
\end{equation}
Every row therefore follows the same rule, which applied twice shifts
the profile by one row and reverses its sign.

No finite-range response can do this on a large torus. Let $\ell\ge1$
bound the ranges of both $\rho$ and $\rho'$, independently of system
size. Write $\zeta$ for the shift by one row and encode the common row
coefficients in a polynomial,
\begin{equation*}
 \delta q^x_j=\sum_{n=-\ell}^{\ell}\rho_n a_{j+n},\qquad
 \rho(\zeta)=\sum_{n=-\ell}^{\ell}\rho_n \zeta^n .
\end{equation*}
Composition multiplies polynomials, so
eq.~\eqref{eq:half_translation} becomes
\begin{equation}\label{eq:polynomial_selfdual}
 \zeta\,\rho(\zeta)^2=-1\qquad\text{in }
 \mathbb Z_N[\zeta]/(\zeta^{L_y}-1).
\end{equation}
For $L_y\ge4\ell+1$, the exponents $1-2\ell,\ldots,1+2\ell$ include
zero and are distinct modulo $L_y$. No two powers can then cancel by
winding around the cycle, so the equality already holds for Laurent
polynomials,
\begin{equation}\label{eq:laurent_selfdual}
 \rho(\zeta)^2=-\zeta^{-1}.
\end{equation}
Reduce modulo a prime $p\mid N$ to avoid zero divisors. The right side
remains nonzero. If the lowest surviving term of $\rho$ is
$c\,\zeta^d$, then $\rho^2$ starts with $c^2\zeta^{2d}$, where
$c^2\ne0$ in $\mathbb Z_p$, and eq.~\eqref{eq:laurent_selfdual} would
require $2d=-1$. The same reasoning applies to columns. Hence a
response of the form~\eqref{eq:local_twist_response} with range at most
$\ell$ cannot be self-dual once either length reaches $4\ell+1$. This
includes every SSPT stack of bounded width, also on the odd tori left
open by the first argument.

This Lieb--Schultz--Mattis-type
obstruction~\cite{Lieb:1961,Oshikawa:2000,Hastings:2004} originates in
the translation in the square of the
duality~\cite{Seiberg2024,Seiberg:2024LSM}. The range bound is
essential. On an odd cycle of length $L$, if $c^2=-1\bmod N$, then
$\rho(\zeta)=c\,\zeta^{(L-1)/2}$ solves
eq.~\eqref{eq:polynomial_selfdual}, but it couples rows half a system
apart.

The third argument makes no assumption about the form of the response,
which may be nonlinear or mix rows and columns. Assume instead that the
phase preserves site-centered inversion
$\mathcal I:(i,j)\mapsto(-i,-j)$. Charges live on rows and twists on the
bonds between rows. Inversion reverses the winding,
$t^x_j\mapsto-t^x_{-j}$, so
\begin{equation*}
 (\mathcal I_{\mathrm{ch}}q)^x_j=q^x_{-j},\qquad
 (\mathcal I_{\mathrm{tw}}\mathfrak t)^x_j
 =-t^x_{-j-1}+t^x_{-j}=\mathfrak t^x_{-j-1},
\end{equation*}
and likewise for columns. Hence
$\mathcal I_{\mathrm{tw}}=\mathscr S\mathcal I_{\mathrm{ch}}$ is a
bond-centered inversion of the profiles, with
$\mathcal I_{\mathrm{ch}}\mathscr S\mathcal I_{\mathrm{ch}}=\mathscr S^{-1}$.
On sector labels, eq.~\eqref{eq:KW_charge_twist} gives
\begin{equation*}
 \mathsf K\mathcal I=\mathscr S\mathcal I\mathsf K,\qquad
 \mathcal I(q,\mathfrak t)=(\mathcal I_{\mathrm{ch}}q,
                            \mathcal I_{\mathrm{tw}}\mathfrak t),
\end{equation*}
where $\mathscr S$ shifts both labels. The extra shift reflects that KW
exchanges site and plaquette inversion centers.

Inversion symmetry requires
$\varphi\mathcal I_{\mathrm{tw}}=\mathcal I_{\mathrm{ch}}\varphi$. For a
uniform linear row response this reads $\rho_n=\rho_{-1-n}$. In general,
a bijective $\varphi$ that obeys it maps the inversion-fixed twists
one-to-one onto the inversion-fixed charges, so self-duality requires
\begin{equation*}
 |\operatorname{Fix}\mathcal I_{\mathrm{tw}}|
 =|\operatorname{Fix}\mathcal I_{\mathrm{ch}}| .
\end{equation*}
To count fixed profiles, give each inversion pair one value. An even
cycle has two fixed sites and no fixed bond, and an odd cycle has one
of each. For $L_x,L_y$ even, set $M=(L_x+L_y)/2$. The charges have
$M+2$ independent values, and the equal-sum constraint~\eqref{eq.2a}
removes one. The bonds form $M$ pairs. With $\nu_x$ and $\nu_y$ the sums
of one value per pair in the two directions, the twist
constraint~\eqref{eq:bosonic_twist_sum} reads
$2(\nu_x-\nu_y)=0\bmod N$ and leaves $\gcd(2,N)$ choices for the
difference. Hence
\begin{equation}\label{eq:LSM_condition}
 |\operatorname{Fix}\mathcal I_{\mathrm{ch}}|=N^{M+1},\qquad
 |\operatorname{Fix}\mathcal I_{\mathrm{tw}}|=\gcd(2,N)\,N^{M-1}.
\end{equation}
If one length is odd and the other even, the fixed site and the fixed
bond of the odd cycle each absorb one constraint,
\begin{equation*}
 |\operatorname{Fix}\mathcal I_{\mathrm{ch}}|=N^{(L_x+L_y+1)/2},\qquad
 |\operatorname{Fix}\mathcal I_{\mathrm{tw}}|=N^{(L_x+L_y-1)/2}.
\end{equation*}
The counts differ for every $N\ge2$ whenever a side is even, so no
inversion-symmetric response is self-dual on such a torus. For two odd
lengths both counts are $N^{(L_x+L_y)/2}$, and the argument is
inconclusive.

We can now return to the self-dual point. Under the IR assumptions, the
response of a single invertible gapped phase there cannot be of SSPT
form or inversion symmetric on a torus with an even side, and it cannot
have a fixed finite range on large tori of either parity. These
conclusions hold for any perturbation of
the clock model that preserves the corresponding assumptions and the
sector exchange~\eqref{eq:KW_charge_twist}. In particular, in the
thermodynamic limit along tori with an even side, no invertible gapped
phase can preserve the subsystem symmetries, KW duality and
site-centered inversion together. The remaining
possibilities include gaplessness, spontaneous symmetry breaking and a
non-invertible IR response. At a first-order transition, for example,
KW exchanges two coexisting phases and is broken spontaneously. For
$N=2$, the Xu--Moore model is dual to the orbital compass
model~\cite{Xu:2004selfduality,Nussinov:2005}, and the first-order
transition found in ref.~\cite{Orus:2009} is consistent with this
scenario.

\subsubsection{Row KW duality and the quartic model}
\label{sec:phases_row}

We now gauge only the rows. In the quartic model, $J$ multiplies the
plaquette term and $h$ the vertical parity coupling. At $h=0$ and
$J>0$ we recover the plaquette order of section~\ref{sec:phases_full},
with $N^{L_x}$ ground states at fixed untwisted para-spin structure. At
$J=0$ and $h>0$ the vertical couplings align the $X$ eigenvalues in
each column independently. With untwisted boundaries,
\begin{equation*}
 X_{i,j}=\omega^{c_i},\qquad c_i\in\mathbb Z_N,\qquad
 \dim\mathcal H_{\mathrm{gs}}=N^{L_x}.
\end{equation*}
These states diagonalize the row and column symmetries, and the dual
column symmetry $V_i=\prod_j Z_{i,j}$ rotates the order parameter
$X_{i,j}$.

Row gauging exchanges these two phases by
eq.~\eqref{eq:row_kw_hamiltonian}. In parafermionic variables,
$\mathsf S_\xi$ exchanges plaquettes with the vertical couplings
$p^\dagger_{i,j}p_{i,j+1}$ [eq.~\eqref{eq:quartic_bulk_exchange}].
Including the seam phases in eq.~\eqref{eq:vertical_twist_map}, the
transformation is
\begin{equation*}
 (J,h,T_i,\Sigma_i)
    \xrightarrow{\mathsf S_\xi}(h,J,\Sigma_i,T_{i-1}).
\end{equation*}
For $T_i=\Sigma_i=\theta$ on every column the boundary data are
invariant, and a single transition between the two phases must lie at
$J=h$. Unlike full KW, which exchanges charges with twists,
$\mathsf S_\xi$ is an automorphism of the parafermion algebra at fixed
parafermionic twists. At $J=h$ it is therefore an exact symmetry of the
finite system with these boundary data. Its consequences are exact
degeneracies and require no assumption about the IR.

At all couplings, a common shift of the row charges already preserves
the spectrum. The automorphism $R_a$ of section~\ref{sec:quartic} leaves
$H_{\mathrm{Qfer}}$ invariant and multiplies every $Q^x_{f,j}$ by
$\omega^a$, so a level in sector $q_f^x$ occurs in all $N$ sectors of
its orbit,
\begin{equation*}
 [q_f^x]=\{q_f^x+a\mathbf 1:a\in\mathbb Z_N\},\qquad
 q^x_{f,j}=\log_\omega u^x_{f,j},
\end{equation*}
and the full spectrum is at least $N$-fold degenerate. In clock
variables the same degeneracy follows from
$V_iU^x_j=\omega\,U^x_jV_i$.

At $J=h>0$ the duality can double this degeneracy. For the invariant
boundary data, eqs.~\eqref{eq:quartic_Q_action}
and~\eqref{eq:vertical_twist_map} extend the sector pairing in
eq.~\eqref{eq:Z_Qfer_selfdual} to these twists,
\begin{equation*}
 q_f^x\longmapsto t_f^x-q_f^x,\qquad
 [q_f^x]\longmapsto[t_f^x-q_f^x].
\end{equation*}
The two orbits coincide precisely when $2q^x_{f,j}-t^x_{f,j}$
is independent of $j$. Otherwise every level in either orbit
has at least $2N$ states in the full spectrum.

Finally, both dualities are square roots of lattice translations. On
row-neutral operators $\mathsf S_\xi^2$ translates by one column
[eq.~\eqref{eq:sxi_square_neutral}], generalizing the Majorana
half-translation~\cite{Seiberg2024,Seiberg:2024LSM}. On the untwisted
neutral sector of the plaquette clock model, full KW squares to a
diagonal translation combined with charge conjugation
[eq.~\eqref{eq:KW_neutral_square}].

\section{SymTFT and parafermionization}
\label{sec:SymTFT}

In this section, we describe parafermionization in the subsystem SymTFT on a discrete foliated torus. SymTFT provides a convenient framework for studying the symmetry aspects of a theory $\mathfrak{T}_{\mathscr{C}}$ with symmetry $\mathscr{C}$, including symmetry multiplets in the untwisted and twisted sectors, gauging $\mathscr{C}$ or one of its subsymmetries and classifying gapped phases. It represents $\mathfrak{T}_{\mathscr{C}}$ through a TFT in one higher spacetime dimension with two boundaries: a physical boundary, which encodes the local dynamics of the theory, and a topological symmetry boundary, which encodes the symmetry information. In particular, gauging in $\mathfrak{T}_{\mathscr{C}}$ is understood as changing the symmetry boundary while keeping the physical boundary fixed.

The SymTFT for subsystem symmetry has recently been studied and proposed to be described by foliated BF theory~\cite{Spieler:2023wkz,Ohmori:2022rzz,Cao:2023rrb}. We begin with a brief review of the SymTFT describing $(2+1)$-dimensional $\mathbb{Z}_N$ subsystem symmetry and illustrate the framework by explaining how to perform the Kramers--Wannier transformation. We then construct Fradkin--Kadanoff boundary states and show that their overlaps reproduce the lattice dual partition functions.

\subsection{SymTFT for \texorpdfstring{$(2+1)$d}{(2+1)d} Subsystem Symmetry}

We first review the SymTFT construction for a $(2+1)$d theory $\mathfrak{T}_{\textrm{sub}}$ with a $\mathbb{Z}_N$ subsystem symmetry living on $\mathcal{M}_3$ with coordinates $(x,y,t)$, and we choose $\tau$ as the bulk direction.
 The corresponding SymTFT is given by a 2-foliated BF theory
\begin{equation}\label{eq:foliatedBF}
    S_{\textrm{foliated BF}} = \frac{N}{2\pi}\int \Big[\, b \wedge dc + \sum_{k=1,2} \left(d B^k + b\right) \wedge C^k \wedge d x^k \Big]\,,
\end{equation}
where $b$ is a $2$-form, $c$, $B^k$, and $C^k$ are $1$-forms, and the 2-foliation lies along the $x$ and $y$ directions. The overall factor $N/2\pi$ multiplies all terms. It is more convenient to work with the dual $(3+1)$d exotic tensor gauge theory~\cite{Spieler:2023wkz,Ohmori:2022rzz,Seiberg:2020ZN3d}, in which the subsystem symmetry is more manifest.
 In terms of exotic tensor gauge theory, the action of the SymTFT for a $(2+1)$d $\mathbb{Z}_N$ subsystem symmetry is
\begin{equation}\label{eq:exotic}
    S_{\textrm{sub},\mathbb{Z}_N} = \frac{N}{2\pi} \int d^4x\left[-A^{\tau} (\partial_t \hat{A}^{xy} + \partial_x \partial_y \hat{A}^t) + A^t (\partial_{\tau} \hat{A}^{xy} + \partial_x \partial_y \hat{A}^{\tau}) + A^{xy} (\partial_{\tau} \hat{A}^t - \partial_t \hat{A}^{\tau}) \right]\,,
\end{equation}
with coordinates $(x,y,t,\tau)$, where $\tau$ is the bulk direction. Here $A = (A^{\tau}, A^t, A^{xy})$ and $\hat{A} = (\hat{A}^{\tau},\hat{A}^t,\hat{A}^{xy} )$ are electric and magnetic gauge fields. They should be distinguished from the classical parafermionic background
field denoted by the same symbol in section~\ref{sec:duality_2d}.

The gauge-invariant extended operators are constructed as follows. The Wilson line operators for $A^t,A^{\tau}$ and $\hat{A}^t,\hat{A}^{\tau}$ are
\begin{align}\label{Foliated-Theory-Line-Operators}
    \begin{split}
        W(C_{t,\tau}(x,y)) &= \exp\left(i \oint_{C_{t,\tau}(x,y)} A^{\tau} \, d\tau + A^t \, dt\right), \\
        \hat{W}(C_{t,\tau}(x,y)) &= \exp\left(i \oint_{C_{t,\tau}(x,y)} \hat{A}^{\tau} \, d\tau + \hat{A}^t \, dt\right),
    \end{split}
\end{align}
where $C_{t,\tau}(x,y)$ is a closed curve in the $t$–$\tau$ plane, localized at the spatial position $(x, y)$ in the ambient $(3+1)$d spacetime.
 They are topological along the $t$–$\tau$ plane but cannot move freely in the $x$ or $y$ directions. We also have strip operators for $A^{xy}$ extending along the $x$ or $y$ directions
\begin{align}\label{Foliated-Theory-Strip-Operators}
    \begin{split}
        W(x_1,x_2,C_{y,t,\tau}(x)) &= \exp\left(i\int_{x_1}^{x_2} dx \oint_{C_{y,t,\tau}(x)} A^{xy} \, dy - \partial_x A^{t} \, dt - \partial_x A^{\tau} \, d\tau \right), \\
        W(y_1,y_2,C_{x,t,\tau}(y)) &= \exp\left(i\int_{y_1}^{y_2} dy \oint_{C_{x,t,\tau}(y)} A^{xy} \, dx - \partial_y A^{t} \, dt - \partial_y A^{\tau} \, d\tau \right),
    \end{split}
\end{align}
and their magnetic counterparts $\hat{W}$ can be defined analogously using $\hat{A}$. Here, $C_{x,t,\tau}(y)$ denotes a curve in the $x$–$t$–$\tau$ plane at fixed $y$, while $C_{y,t,\tau}(x)$ lies in the $y$–$t$–$\tau$ plane at fixed $x$. These curves can be smoothly deformed within their respective planes but cannot move freely along the transverse $y$ or $x$ directions. From the expression, we see that the strip operators of $A^{xy}$ along the $x$ or $y$ direction can be deformed into a pair of line operators at fixed $y$ or $x$, respectively.

We can quantize the exotic tensor theory~\eqref{eq:exotic} by picking $\tau$ as the time direction with the Coulomb gauge $A^{\tau} = \hat{A}^{\tau}=0$. In the Coulomb gauge, the action~\eqref{eq:exotic} takes the form
\begin{equation}\label{Foliated-Theory-Action-Coulomb-Gauge}
    S_{\textrm{exotic}} = \frac{N}{2\pi} \int \left[A^{xy} (\partial_{\tau} \hat{A}^{t}) + A^t (\partial_{\tau} \hat{A}^{xy}) \right]\,,
\end{equation}
with the canonical commutation relations between the conjugate fields $A$ and $\hat{A}$
\begin{align}
    \left[ A^{xy} (x,y,t),\, \hat{A}^t (x',y',t') \right] &= -\frac{2\pi i}{N} \, \delta^3(x - x', y - y', t - t')\,, \\
    \left[ A^t(x,y,t),\, \hat{A}^{xy} (x',y',t') \right] &= -\frac{2\pi i}{N} \, \delta^3(x - x', y - y', t - t')\,.
\end{align}
The Gauss law constraints
\begin{equation}\label{Foliated-Theory-Gauss-Law}
    \partial_x \partial_y \hat{A}^{t} + \partial_t \hat{A}^{xy} = 0\,, \quad
    \partial_x \partial_y A^t + \partial_t A^{xy} = 0\,,
\end{equation}
impose a flatness condition on the gauge fields.

We put the theory on $\mathcal{M}_3 = T^2 \times S^1$, where $(x,y)$ parameterize the spatial torus $T^2$ and $t$ is the coordinate of the boundary time direction $S^1$. To match the lattice systems of the previous sections, we replace $T^2$ by the $L_x\times L_y$ lattice $\Lambda$ and use a lattice version of the SymTFT. Its electric gauge fields are $A^t$ at the sites and $A^{xy}$ on the plaquettes of $\Lambda$, with $\mathbb Z_N$ holonomies; these are the assignments of the background fields $B^t$ and $B^{xy}$ in section~\ref{sec:background_fields}. The magnetic fields $\hat A^t$ and $\hat A^{xy}$ live on the dual lattice in the same way. This is a BF-type theory for the $\mathbb Z_N$ tensor gauge fields of refs.~\cite{Seiberg:2020,Gorantla:2021villain} and their duals. The analysis below uses only three of its properties: the algebra~\eqref{Foliated-Theory-Operators-Albetra-Discrete-1}--\eqref{Foliated-Theory-Operators-Albetra-Discrete-2}, the gauge redundancy~\eqref{Foliated-Theory-Operators-electric-Gauge-Redundancy-electric}, and the constraint~\eqref{Foliated-Theory-Operators-electric-Constraints-electric}. All three hold exactly on the lattice, and none requires a continuum limit. We therefore take the lattice theory as the definition of the SymTFT on the discrete $\mathcal M_3$. The foliated BF theory~\eqref{eq:foliatedBF} and the exotic tensor gauge theory~\eqref{eq:exotic} are its continuum descriptions~\cite{Spieler:2023wkz,Ohmori:2022rzz,Cao:2023rrb}, and they serve to motivate the operators below.

The lattice counterparts of the operators \eqref{Foliated-Theory-Line-Operators} and \eqref{Foliated-Theory-Strip-Operators} are the electric line/strip operators generated by
\begin{align}\label{Foliated-Theory-Operators-electric}
    \begin{split}
        &W_t(x_i,y_j)=\exp\left(i\int dt A^t(x_i,y_j)\right)\,,\\
        &W(x_i,x_{i+1})=\exp\left(i\int_{x_i}^{x_{i+1}}dx\int dy A^{xy}\right)\,,\\
        &W(y_j,y_{j+1})=\exp\left(i\int_{y_j}^{y_{j+1}}dy\int dx A^{xy}\right)\,,
    \end{split}
\end{align}
and the magnetic line/strip operators generated by
\begin{align}\label{Foliated-Theory-Operators-magnetic}
    \begin{split}
        &\hat{W}_t(x_{i+\frac{1}{2}},y_{j+\frac{1}{2}})=\exp\left(i\int dt \hat{A}^{t}(x_{i+\frac{1}{2}},y_{j+\frac{1}{2}})\right)\,,\\
        &\hat{W}(x_{i-\frac{1}{2}},x_{i+\frac{1}{2}})=\exp\left(i\int_{x_{i-\frac{1}{2}}}^{x_{i+\frac{1}{2}}}dx\int dy \hat{A}^{xy}\right)\,,\\
        &\hat{W}(y_{j-\frac{1}{2}},y_{j+\frac{1}{2}})=\exp\left(i\int_{y_{j-\frac{1}{2}}}^{y_{j+\frac{1}{2}}}dy\int dx\hat{A}^{xy}\right)\,.
    \end{split}
\end{align}
They are $\mathbb Z_N$-valued operators 
\begin{equation}
    W^N = \hat{W}^N = 1\,,
\end{equation} 
and they satisfy the algebras
\begin{align}\label{Foliated-Theory-Operators-Albetra-Discrete-1}
    \begin{split}
    W(x_{i},x_{i+1}) \hat{W}_{t,y}(x_{i+\frac{1}{2}}) &= \omega \hat{W}_{t,y}(x_{i+\frac{1}{2}}) W(x_{i},x_{i+1})\,,\\
    W(y_{j},y_{j+1}) \hat{W}_{t,x}(y_{j+\frac{1}{2}}) &= \omega \hat{W}_{t,x}(y_{j+\frac{1}{2}}) W(y_{j},y_{j+1})\,,
    \end{split}
\end{align}
and
\begin{align}\label{Foliated-Theory-Operators-Albetra-Discrete-2}
    \begin{split}
    \hat{W}(x_{i-\frac{1}{2}},x_{i+\frac{1}{2}}) W_{t,y}(x_i) &= \omega^{-1} W_{t,y}(x_i) \hat{W}(x_{i-\frac{1}{2}},x_{i+\frac{1}{2}})\,,\\
    \hat{W}(y_{j-\frac{1}{2}},y_{j+\frac{1}{2}}) W_{t,x}(y_j) &= \omega^{-1} W_{t,x}(y_j) \hat{W}(y_{j-\frac{1}{2}},y_{j+\frac{1}{2}})\,, 
    \end{split}
\end{align}
where we have decomposed $W_t(x,y)=W_{t,y}(x)W_{t,x}(y)$ with the gauge redundancy
\begin{equation}\label{Foliated-Theory-Operators-electric-Gauge-Redundancy-electric}
    (W_{t,y}(x_i),W_{t,x}(y_j)) \sim (\omega W_{t,y}(x_i),\omega^{-1} W_{t,x}(y_j))\,.
\end{equation}
We also have the constraint
\begin{equation}\label{Foliated-Theory-Operators-electric-Constraints-electric}
    \prod_{i=1}^{L_x} W(x_i,x_{i+1})  = \prod_{j=1}^{L_y} W(y_j,y_{j+1})\,,
\end{equation}
since both of them are surface operators filling the whole spatial torus. The gauge redundancy and the constraint leave only $2(L_x+L_y-1)$ independent operators of each type. Similarly, there are $2(L_x+L_y-1)$ independent magnetic $\hat{W}$ operators on the dual lattice satisfying a similar decomposition, gauge redundancy, and constraint.

\subsection{Symmetry boundaries and Kramers--Wannier transformation}

\begin{figure}[!htbp]
    \begin{equation}
            \begin{gathered}
        \begin{tikzpicture}
            \node (v1) at (0.25,0.0625) {};
            \node (v2) at (0.75,0.125+0.0625) {};
            \node (v4) at (0.25,0.0625+3) {};
            \node (v3) at (0.75,0.125+0.0625+3) {};        \draw[opacity=0.25,fill=blue] (v1.center)--(v2.center)--(v3.center)--(v4.center)--(v1.center); 

            \node (u1) at (0,0.75) {};
            \node (u2) at (2,0.75+0.5) {};
            \node (u4) at (0,1.25) {};
            \node (u3) at (2,1.25+0.5) {};        \draw[opacity=0.25,fill=blue] (u1.center)--(u2.center)--(u3.center)--(u4.center)--(u1.center); 
            \draw[thick] (0,0)--(0,3);
            \draw[thick] (0.5,0.125)--(0.5,3+0.125);
            \draw[thick] (1,0.25)--(1,3.25);
            \draw[thick] (1.5,0.375)--(1.5,3.375);
            \draw[thick] (2,3.5)--(2,0.5);
            \draw[thick] (0,3)--(2,3.5);
            \draw[thick] (2,0.5)--(0,0);
            \draw[thick] (0,0.5)--(2,1);
            \draw[thick] (0,1)--(2,1.5);
            \draw[thick] (0,1.5)--(2,2);
            \draw[thick] (0,2)--(2,2.5);
            \draw[thick] (0,2.5)--(2,3);
            \draw[thick] (0,3)--(2,3.5);
            \filldraw[red] (1,1.75) circle (2pt); 
            \node at (1,-0.5) {$\mathcal{M}_{3}$};           
            \node at (3,1.75) {$\Leftrightarrow$};
        \end{tikzpicture}
    \end{gathered} \qquad
            \begin{gathered}
        \begin{tikzpicture}
            \node (v1) at (0.25,0.0625) {};
            \node (v2) at (0.75,0.125+0.0625) {};
            \node (v4) at (0.25,0.0625+3) {};
            \node (v3) at (0.75,0.125+0.0625+3) {};        \draw[opacity=0.25,fill=blue] (v1.center)--(v2.center)--(v3.center)--(v4.center)--(v1.center); 

            \node (u1) at (0,0.75) {};
            \node (u2) at (2,0.75+0.5) {};
            \node (u4) at (0,1.25) {};
            \node (u3) at (2,1.25+0.5) {};        \draw[opacity=0.25,fill=blue] (u1.center)--(u2.center)--(u3.center)--(u4.center)--(u1.center); 
            \draw[thick] (0,0)--(0,3);
            \draw[thick] (0.5,0.125)--(0.5,3+0.125);
            \draw[thick] (1,0.25)--(1,3.25);
            \draw[thick] (1.5,0.375)--(1.5,3.375);
            \draw[thick] (2,3.5)--(2,0.5);
            \draw[thick] (0,3)--(2,3.5);
            \draw[thick] (2,0.5)--(0,0);
            \draw[thick] (0,0.5)--(2,1);
            \draw[thick] (0,1)--(2,1.5);
            \draw[thick] (0,1.5)--(2,2);
            \draw[thick] (0,2)--(2,2.5);
            \draw[thick] (0,2.5)--(2,3);
            \draw[thick] (0,3)--(2,3.5);
            
            \draw[thick] (4,0)--(4,3);
            \draw[thick] (4.5,0.125)--(4.5,3+0.125);
            \draw[thick] (5,0.25)--(5,3.25);
            \draw[thick] (5.5,0.375)--(5.5,3.375);
            \draw[thick] (6,3.5)--(6,0.5);
            \draw[thick] (4,3)--(6,3.5);
            \draw[thick] (6,0.5)--(4,0);
            \draw[thick] (4,0.5)--(6,1);
            \draw[thick] (4,1)--(6,1.5);
            \draw[thick] (4,1.5)--(6,2);
            \draw[thick] (4,2)--(6,2.5);
            \draw[thick] (4,2.5)--(6,3);
            \draw[thick] (4,3)--(6,3.5);
            
            \draw[thick,dotted] (0,0)--(4,0);
            \draw[thick,dotted] (0,3)--(4,3);
            \draw[thick,dotted] (2,3.5)--(6,3.5);
            \draw[thick,dotted] (2,0.5)--(6,0.5);
            \draw[thick,red] (1,1.75)--(4,1.75);
            \draw[thick,red,dashed] (4,1.75)--(5,1.75);
            \filldraw[red] (1,1.75) circle (1.5pt);
            \filldraw[red] (5,1.75) circle (1.5pt); 
            \node at (1,-0.5) {$\mathcal{B}_{\textrm{top}}$};           
            \node at (5,-0.5) {$\mathcal{B}_{\textrm{phys}}$};
        \end{tikzpicture}
    \end{gathered}\nonumber 
    \end{equation}
    \caption{Illustration of the subsystem SymTFT construction.}
    \label{Fig-Subsystem-SymTFT}
\end{figure}
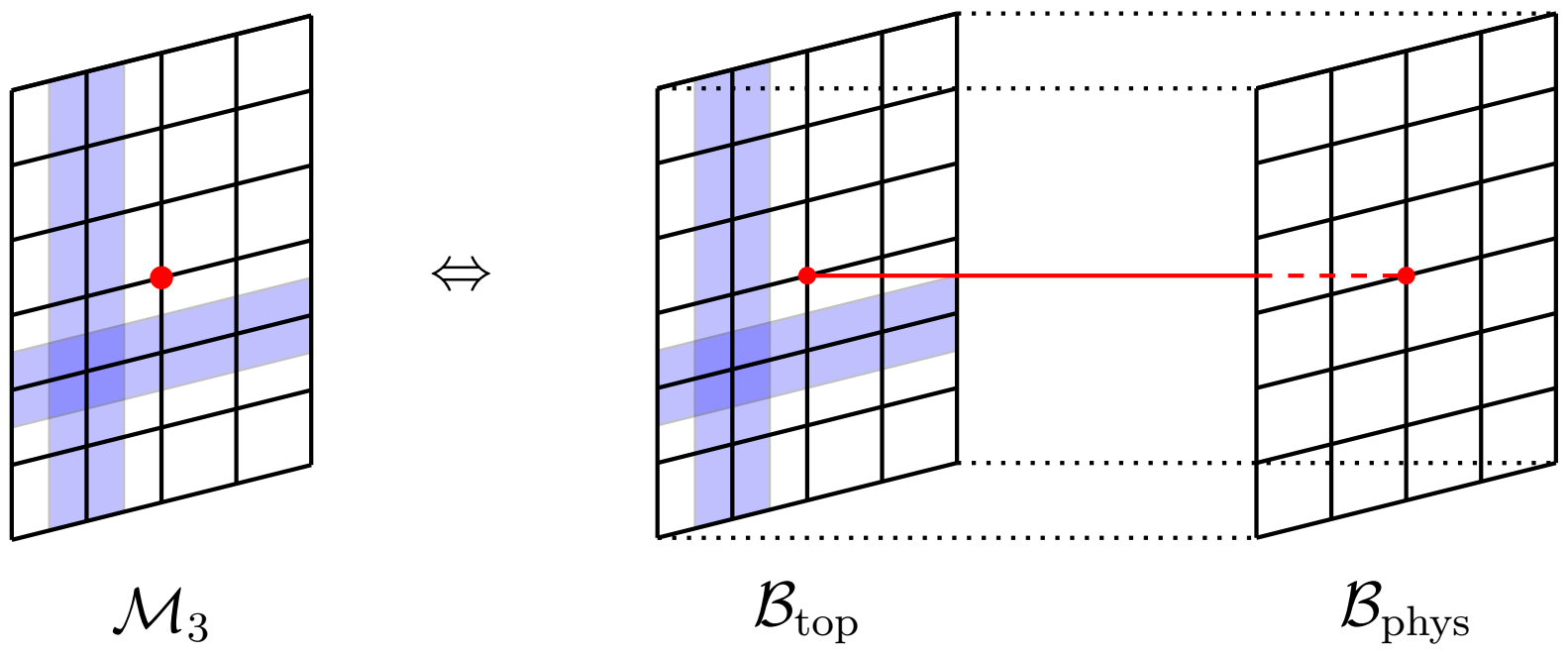

Given a $(2+1)$d theory $\mathfrak{T}_{\textrm{sub}}$ on $\mathcal{M}_3$ with coordinates $(x,y,t)$ and a $\mathbb{Z}_N$ subsystem symmetry along the $x$ and $y$ directions, we can expand it into a $(3+1)$d subsystem SymTFT formulated on $[0,1] \times \mathcal{M}_3$ with $\tau \in [0,1]$ the bulk direction, as illustrated in Figure~\ref{Fig-Subsystem-SymTFT}.
 The 2d lattice is $x$-$y$ plane, the bulk direction is $\tau$, and we omit the $t$ direction in the figure. The $\mathbb{Z}_N$ subsystem symmetry is encoded in the topological symmetry boundary $\mathcal{B}_{\textrm{sym}}=\{0\}\times \mathcal{M}_3$, and generated by the strip operators in the figure. The dynamical details are stored in the physical boundary $\mathcal{B}_{\textrm{phys}}=\{1\}\times \mathcal{M}_3$. A fracton operator at $(x_i,y_j)$ is represented as a line operator stretching between two boundaries.

The symmetry boundary $\mathcal{B}_{\textrm{sym}}$ is defined by specifying the collection of $W_{\tau}$ and $\hat{W}_{\tau}$ operators in the bulk that can simultaneously end on the boundaries. As mentioned at the beginning, fixing the physical boundary while changing the symmetry boundary corresponds to gauging the subsystem symmetry. In the following, we discuss three kinds of symmetry boundaries, which give the original theory, its Kramers--Wannier transform, and its Fradkin--Kadanoff transform.

\subsubsection*{Dirichlet boundary}
The Dirichlet boundary $\mathcal{B}_{\textrm{top}}$ is defined such that all $W_{\tau}$ operators can end on the boundary; we denote it by
    \begin{equation}
        \mathcal{L}_{\textrm{Dir}} = \bigoplus_{i,j} W_{\tau}(x_{i},y_{j})\,,
    \end{equation}
they give rise to the fracton degrees of freedom at each site $(x_i,y_j)$. By contrast, the $\hat{W}_{\tau}(x_{i+\frac{1}{2}},y_{j+\frac{1}{2}})$ line starting from the physical boundary must turn into a $\hat{W}_{t}(x_{i+\frac{1}{2}},y_{j+\frac{1}{2}})$ defect along the $t$-direction; these are the excitations in the twist sector.

Upon quantization on $T^3$, the Dirichlet boundary corresponds to a collection of boundary states
\begin{equation}\label{Dirichlet-state}
\ket{\mathbf{w}}:=\ket{w_{t,x;j},w_{t,y;i},w_{x;j+\frac12},w_{y;i+\frac12}}\,,
\end{equation}
where all components of the quartet $(w_{t,x;j},w_{t,y;i},w_{x;j+\frac12},w_{y;i+\frac12})$ are $\mathbb{Z}_N$-valued integers. The labels $\mathbf{w}$ encode the bosonic background holonomies
introduced in section~\ref{sec:duality_2d}. To be explicit, one has
    \begin{equation}\label{eq:symtft_w_identification}
        w_{t,x;j}=W^B_{t,x;j},
\quad
w_{t,y;i}=W^B_{t,y;i}\,,\quad w_{x;j+\frac12}
= W^B_{x;j}\,,\quad
w_{y;i+\frac12}= W^B_{y;i}\,.
    \end{equation}

They are subject to the gauge redundancy
\begin{equation}
    (w_{t,x;j},w_{t,y;i}) \sim (w_{t,x;j}+1,w_{t,y;i}-1)\,,\quad \forall(i,j)\,,
\end{equation}
and the constraint
    \begin{equation}
        \prod_{j=1}^{L_y}\omega^{w_{x;j+\frac12}}=\prod_{i=1}^{L_x}\omega^{w_{y;i+\frac{1}{2}}}\,.
    \end{equation}
The electric operators $W$ are diagonalized as\footnote{Notice that a single $W_{t,x}(y_j)$ or $W_{t,y}(x_i)$ operator is not gauge invariant individually. In \eqref{Dirichlet-algebra-1}, we present the eigenstates in a symmetric way for convenience. In practice, we should always apply the gauge-invariant combination of $W_{t,x}(y_j)$ and/or $W_{t,y}(x_i)$, like $W_t(x_i,y_j)\equiv W_{t,x}(y_j)W_{t,y}(x_i)$, to the state $|\mathbf{w}\rangle$. The same applies to the other boundary states discussed below. }
    \begin{equation}\label{Dirichlet-algebra-1}
        \left\{ \begin{array}{l}
            W_{t,x}(y_{j}) \ket{\mathbf{w}} = \omega^{w_{t,x;j}} \ket{\mathbf{w}}\\
            W_{t,y}(x_{i}) \ket{\mathbf{w}} = \omega^{w_{t,y;i}} \ket{\mathbf{w}}\\
            W(y_{j},y_{j+1}) \ket{\mathbf{w}} = \omega^{w_{x;j+\frac12}} \ket{\mathbf{w}}\\
            W(x_i,x_{i+1}) \ket{\mathbf{w}} = \omega^{w_{y;i+\frac12}} \ket{\mathbf{w}}
        \end{array}\right. .
    \end{equation}
The magnetic operators $\hat{W}$ shift the eigenvalues when acting on the state $\ket{\mathbf{w}}$
\begin{equation}\label{Dirichlet-algebra-2}
        \left\{ \begin{array}{l}
            \hat{W}(y_{j'-\frac{1}{2}},y_{j'+\frac{1}{2}})\ket{\mathbf{w}} = \ket{w_{t,x;j} + \delta_{j,j'},w_{t,y;i},w_{x;j+\frac12},w_{y;i+\frac12}}\\
            \hat{W}(x_{i'-\frac{1}{2}},x_{i'+\frac{1}{2}})\ket{\mathbf{w}} = \ket{w_{t,x;j},w_{t,y;i} + \delta_{i,i'},w_{x;j+\frac12},w_{y;i+\frac12}}\\            
            \hat{W}_{t,x}(y_{j'+\frac{1}{2}})\ket{\mathbf{w}} = \ket{w_{t,x;j},w_{t,y;i},w_{x;j+\frac12} + \delta_{j,j'},w_{y;i+\frac12}}\\
            \hat{W}_{t,y}(x_{i'+\frac{1}{2}})\ket{\mathbf{w}} = \ket{w_{t,x;j},w_{t,y;i},w_{x;j+\frac12},w_{y;i+\frac12} + \delta_{i,i'}}            
        \end{array} \right. \,.
\end{equation}
Therefore, they are the symmetry operators and defects of the $\mathbb{Z}_N$ subsystem symmetry on the Dirichlet boundary.

Given any $(2+1)$d theory $\mathfrak{T}_{\textrm{sub}}$ with a  subsystem $\mathbb{Z}_N$ symmetry, we can write down the dynamical boundary state as
    \begin{equation}\label{Foliated-Theory-Dynamical-Boundary-State}
        \langle \chi | = \sum_{\mathbf{w}\in M_{w}} Z_{\mathfrak{T}_{\textrm{sub}}}[\mathbf{w}] \langle\mathbf{w}|\,,
    \end{equation}
where the coefficient is the partition function of $\mathfrak{T}_{\textrm{sub}}$ on $\mathcal{M}_3$ coupled to the subsystem $\mathbb{Z}_N$ symmetry background $\mathbf{w}$. Choosing $|\mathbf{w}\rangle$ as the topological boundary state, one trivially has
    \begin{equation}
        Z_{\mathfrak{T}_{\textrm{sub}}}[\mathbf{w}] = \langle \chi | \mathbf{w} \rangle\,.
    \end{equation}

\subsubsection*{Neumann boundary}
The Neumann boundary is defined such that all $\hat{W}_{\tau}$ operators can end on the boundary. We denote this boundary operator algebra by
\begin{equation}
    \hat{\mathcal{L}}_{\textrm{Neu}} = \bigoplus_{i,j} \hat{W}_{\tau}(x_{i+\frac{1}{2}}, y_{j+\frac{1}{2}})\,.
\end{equation}
Recall that $\hat{W}_{\tau}$ gives the operators in the (neutral, twisted) sector of the Dirichlet boundary; therefore, when we switch the boundary from Dirichlet type to Neumann type, they become untwisted operators charged under the dual $\mathbb{Z}_N$ subsystem symmetry generated by strip operators of $W$.

One can consider a dual basis of states
\begin{equation}\label{Neumann-state}
    \ket{\hat{\mathbf{w}}} := \ket{\hat{w}_{t,x; j+\frac{1}{2}},\, \hat{w}_{t,y; i+\frac{1}{2}},\, \hat{w}_{x; j},\, \hat{w}_{y; i}}\,,
\end{equation}
with gauge redundancies and constraints analogous to those appearing in the Dirichlet boundary condition.
We label these states by the exponents of the inverse magnetic Wilson
eigenvalues. Thus the $\hat{W}$ operators are diagonalized as
    \begin{equation}\label{Neumann-algebra-1}
        \left\{ \begin{array}{l}
            \hat{W}_{t,x}(y_{j+\frac{1}{2}}) \ket{\hat{\mathbf{w}}} = \omega^{-\hat{w}_{t,x;j+\frac{1}{2}}} \ket{\hat{\mathbf{w}}}\\
            \hat{W}_{t,y}(x_{i+\frac{1}{2}}) \ket{\hat{\mathbf{w}}} = \omega^{-\hat{w}_{t,y;i+\frac{1}{2}}} \ket{\hat{\mathbf{w}}}\\
            \hat{W}(y_{j-\frac{1}{2}},y_{j+\frac{1}{2}}) \ket{\hat{\mathbf{w}}} = \omega^{-\hat{w}_{x;j}} \ket{\hat{\mathbf{w}}}\\
            \hat{W}(x_{i-\frac{1}{2}},x_{i+\frac{1}{2}}) \ket{\hat{\mathbf{w}}} = \omega^{-\hat{w}_{y;i}} \ket{\hat{\mathbf{w}}}
        \end{array}\right. .
    \end{equation}
The labels $\hat{\mathbf{w}}$ are defined on the dual lattice. With this
convention, both their temporal and spatial components are the negatives
of the corresponding normalized magnetic gauge-field holonomies.
When acting on the state $\ket{\hat{\mathbf{w}}}$, the electric operators $W$ shift the dual holonomies
    \begin{equation}\label{Neumann-algebra-2}
        \left\{ \begin{array}{l}
            W(y_{j'},y_{j'+1})\ket{\hat{\mathbf{w}}} = \ket{\hat{w}_{t,x;j+\frac{1}{2}} + \delta_{j,j'},\hat{w}_{t,y;i+\frac{1}{2}},\hat{w}_{x;j},\hat{w}_{y;i}}\\
            W(x_{i'},x_{i'+1})\ket{\hat{\mathbf{w}}} = \ket{\hat{w}_{t,x;j+\frac{1}{2}},\hat{w}_{t,y;i+\frac{1}{2}} + \delta_{i,i'},\hat{w}_{x;j},\hat{w}_{y;i}}\\            
            W_{t,x}(y_{j'})\ket{\hat{\mathbf{w}}} = \ket{\hat{w}_{t,x;j+\frac12}, \hat{w}_{t,y;i+\frac12},\hat{w}_{x;j} + \delta_{j,j'},\hat{w}_{y;i}}\\
            W_{t,y}(x_{i'})\ket{\hat{\mathbf{w}}} = \ket{\hat{w}_{t,x;j+\frac12}, \hat{w}_{t,y;i+\frac12},\hat{w}_{x;j},\hat{w}_{y;i}+ \delta_{i,i'}}            
        \end{array} \right. .
    \end{equation}
Therefore, the electric operators $W$ can be identified as the $\mathbb{Z}_N$ subsystem symmetry generators. 

The Neumann states are the discrete Fourier transform of the
Dirichlet states:
\begin{equation}\label{Dirichlet-Neumann-relation}
\begin{aligned}
\ket{\hat{\mathbf w}}
 &=\frac{1}{N^{L_x+L_y-1}}\sum_{\mathbf w\in M_w}
   \omega^{\Phi_x+\Phi_y}\ket{\mathbf w},\\
\Phi_x&=\sum_j\bigl(\hat w_{t,x;j+\frac12}w_{x;j+\frac12}
                   +\hat w_{x;j}w_{t,x;j}\bigr),\\
\Phi_y&=\sum_i\bigl(\hat w_{t,y;i+\frac12}w_{y;i+\frac12}
                   +\hat w_{y;i}w_{t,y;i}\bigr),
\end{aligned}
\end{equation}
where we introduce $M_{w} = \widehat{\mathcal{G}}_{\text{sub}}(\mathbf{w}_{\text{s}})\times \mathcal{G}_{\text{sub}}(\mathbf{w}_t)$ as the set of allowed $\mathbb{Z}_N$-valued vectors $\mathbf{w}$ satisfying the gauge redundancy and constraint
\begin{equation}\label{eq:symtft_Mw}
    M_{w} = \left\{\mathbf{w} \Big{|} \prod_{j=1}^{L_y}\omega^{w_{x;j+\frac12}}=\prod_{i=1}^{L_x}\omega^{w_{y;i+\frac{1}{2}}}\, ;  (w_{t,x;j},w_{t,y;i}) \sim (w_{t,x;j}+1,w_{t,y;i}-1) \right\}\,,
\end{equation}
where $\mathbf{w}_s=(w_x,w_y)$ and $\mathbf{w}_t=(w_{t,x},w_{t,y})$ are spatial and temporal holonomies, respectively. We will also define $M_{\hat{w}}$ as the set of $\mathbb{Z}_N$-valued vectors $\hat{\mathbf{w}}$ satisfying a similar gauge redundancy and constraint. Choosing the dual boundary state $|\hat{\mathbf{w}}\rangle$ as the symmetry boundary state, one reproduces the partition function of the dual theory 
\begin{equation}
Z_{\hat{\mathfrak{T}}_{\textrm{sub}}}(\hat{\mathbf{w}}) =\langle \chi  |\hat{\mathbf{w}}\rangle\,.
\end{equation}

With the sign convention for the magnetic Wilson eigenvalues in
eq.~\eqref{Neumann-algebra-1}, the dual twist differences of section~\ref{sec:KW_duality} are $\hat{\mathfrak t}_j^x=-\hat w_{x;j}$
and $\hat{\mathfrak t}_i^y=-\hat w_{y;i}$. Similarly, the dual row and column symmetry generators enter the trace with powers $-\hat w_{t,x;j+\frac12}$ and $-\hat w_{t,y;i+\frac12}$, respectively.

\subsection{Fradkin--Kadanoff boundary states}
\label{sec:symtft_FK}

From section~\ref{sec:duality_2d}, we have seen that the FK transformation relates the twist variables according to
    \begin{equation}
        \text{FK}_x\quad:\quad\omega^{s_{x;j+\frac{1}{2}}}=u^x_{j+1}\omega^{w_{x;j+\frac{1}{2}}}(u^x_j)^{-1}\,,\quad \omega^{s_{y,i+\frac{1}{2}}}=\omega^{w_{y;i+\frac{1}{2}}}\,,
    \end{equation}
and
    \begin{equation}
        \text{FK}_y\quad:\quad\omega^{s_{x;j+\frac{1}{2}}}=\omega^{w_{x;j+\frac{1}{2}}}\,,\quad \omega^{s_{y,i+\frac{1}{2}}}=u^y_{i+1}\omega^{w_{y;i+\frac{1}{2}}}(u^y_{i})^{-1}\,.
    \end{equation}
Focusing on the untwisted sector of the dual theory by setting $s_{x;j+\frac{1}{2}}=s_{y;i+\frac{1}{2}}=0$, we obtain the constraints
    \begin{equation}
        \text{FK}_x\quad:\quad u^x_{j+1}\omega^{w_{x;j+\frac{1}{2}}}(u^x_j)^{-1}=1\,,\quad \omega^{w_{y;i+\frac{1}{2}}}=1\,,
    \end{equation}
and
    \begin{equation}
        \text{FK}_y \quad : \quad \omega^{w_{x;j+\frac{1}{2}}}=1\,,\quad u^y_{i+1} \omega^{w_{y;i+\frac{1}{2}}} (u^y_i)^{-1} = 1\,,
    \end{equation}
where $(u^x,u^y)$ and $(w_{x},w_y)$ are the charge and twist labels for the original theory. 

Now consider a single fracton represented by $W_{\tau}(x_{i_0},y_{j_0})$ in the SymTFT picture at a given site $(x_{i_0},y_{j_0})$, which carries subsystem charge $u^x_{j_0}=u^y_{i_0}=\omega^{-1}$, where the $\mathbb{Z}_N$ charge can be read from \eqref{Foliated-Theory-Operators-Albetra-Discrete-1} and \eqref{Foliated-Theory-Operators-Albetra-Discrete-2} by switching $t$ to $\tau$. The constraints above then imply that, if such a fracton is indeed an excitation in the untwisted sector of the FK-dual theory, it must come from the twist sectors
    \begin{equation}
        \text{FK}_x\quad : \quad w_{x;j_0+\frac{1}{2}}=-1\,,\quad w_{x;j_0-\frac{1}{2}}=1\,,
    \end{equation}
for the $\text{FK}_x$ transformation and
    \begin{equation}
        \text{FK}_y\quad : \quad w_{y;i_0+\frac{1}{2}}=-1\,,\quad w_{y;i_0-\frac{1}{2}}=1\,,
    \end{equation}
for the $\text{FK}_y$ transformation. Recall that the $\hat{W}_{\tau}(x_{i+\frac{1}{2}},y_{j+\frac{1}{2}})$ generates the twist sector with label $w_{x;j+\frac{1}{2}}=w_{y;i+\frac{1}{2}}=1$. This suggests the following line combination for the $\text{FK}_x$ boundary state,
    \begin{equation}
        \mathcal{L}_{\text{FK}_x} =\bigoplus_{i,j} \hat{W}_{\tau}(x_{i+\frac{1}{2}},y_{j-\frac{1}{2}})W_{\tau}(x_i,y_j)\hat{W}^{-1}_{\tau}(x_{i+\frac{1}{2}},y_{j+\frac{1}{2}})\,,
    \end{equation}
which is actually independent of the label of $x$ in $\hat{W}_{\tau}$, since the $\hat{W}_{\tau}$ pair is topological along the $x$ direction, as discussed before. Similarly, we also expect
    \begin{equation}
        \mathcal{L}_{\text{FK}_y} =\bigoplus_{i,j} \hat{W}_{\tau}(x_{i-\frac{1}{2}},y_{j+\frac{1}{2}})W_{\tau}(x_i,y_j)\hat{W}^{-1}_{\tau}(x_{i+\frac{1}{2}},y_{j+\frac{1}{2}})\,,
    \end{equation}
for the $\text{FK}_y$ transformation. These dressed lines will enter the boundary-state construction on the discrete foliated $T^3$.

\subsubsection*{Fradkin--Kadanoff boundary along $x$ direction}

For the $\text{FK}_x$ boundary state, we use the dressed lines
    \begin{equation}
        \mathcal{L}_{\text{FK}_{x,k}} =\bigoplus_{i,j} \hat{W}^k_{\tau}(x_{i+\frac{1}{2}},y_{j-\frac{1}{2}})W_{\tau}(x_i,y_j)\hat{W}^{-k}_{\tau}(x_{i+\frac{1}{2}},y_{j+\frac{1}{2}})\,,
    \end{equation}
where each fracton $W_{\tau}(x_i,y_j)$ is sandwiched by a pair of nearby $\hat{W}^k_{\tau}(x_{i+\frac{1}{2}},y_{j-\frac{1}{2}})$ and $\hat{W}^{-k}_{\tau}(x_{i+\frac{1}{2}},y_{j+\frac{1}{2}})$ operators along the $y$ direction. Here $k$ satisfies $\gcd(k,N)=1$. We denote the corresponding boundary state by
    \begin{equation}
        |\mathbf{s}\rangle_{x,k} = | s_{t,x;j},s_{t,y;i},s_{x;j+\frac{1}{2}},s_{y;i+\frac{1}{2}}\rangle_{x,k}\,,
    \end{equation}
with the quartet $(s_{t,x;j},s_{t,y;i},s_{x;j+\frac{1}{2}},s_{y;i+\frac{1}{2}})$ the holonomies of the dual gauge fields in the parafermionic theory. They are related to the parafermionic background holonomies in
section~\ref{sec:duality_2d} by
\begin{equation}\label{eq:symtft_s_identification}
s_{t,x;j}=W^A_{t,x;j}\,,
\quad s_{t,y;i}=W^A_{t,y;i}\,,\quad
s_{x;j+\frac12}=W^A_{x;j}\,,\quad s_{y;i+\frac12}=W^A_{y;i}\,.
\end{equation}

Since all the line operators in $\mathcal{L}_{\text{FK}_{x,k}}$ are topological in the $\tau$--$t$ plane, they can be placed along the $t$ direction. The state $|\mathbf{s}\rangle_{x,k}$ must be an eigenstate of all operators in $\mathcal{L}_{\text{FK}_{x,k}}$ with $\tau$ replaced by $t$, namely,
    \begin{equation}\label{eq:symtft_FKx_lines}
        \hat{W}^k_{t,x}(y_{j-\frac{1}{2}})W_{t,x}(y_j)\hat{W}^{-k}_{t,x}(y_{j+\frac{1}{2}})|\mathbf{s}\rangle_{x,k} = \omega^{s_{t,x;j}}|\mathbf{s}\rangle_{x,k}\,,\quad W_{t,y}(x_i) |\mathbf{s}\rangle_{x,k} = \omega^{s_{t,y;i}}|\mathbf{s}\rangle_{x,k}\,.
    \end{equation}
Then we can choose a set of strip operators that commute with the line operators and form a maximal set of commuting operators. A minimal choice of strip operators is
    \begin{equation}
        \hat{W}^{-k}(y_{j-\frac{1}{2}},y_{j+\frac{1}{2}}) W(y_j,y_{j+1}) \hat{W}^k(y_{j+\frac{1}{2}},y_{j+\frac{3}{2}})\,,\quad W(x_{i},x_{i+1})\,,
    \end{equation}
for all $i,j$, so that $|\mathbf{s}\rangle_{x,k}$ are also eigenstates of
    \begin{equation}\label{eq:symtft_FKx_strips}
    \begin{gathered}
        \hat{W}^{-k}(y_{j-\frac{1}{2}},y_{j+\frac{1}{2}}) W(y_j,y_{j+1}) \hat{W}^k(y_{j+\frac{1}{2}},y_{j+\frac{3}{2}})|\mathbf{s}\rangle_{x,k}=\omega^{s_{x;j+\frac{1}{2}}}|\mathbf{s}\rangle_{x,k}\,,\\
        W(x_i,x_{i+1})|\mathbf{s}\rangle_{x,k}=\omega^{s_{y;i+\frac{1}{2}}}|\mathbf{s}\rangle_{x,k}\,.
    \end{gathered}
    \end{equation}

It is straightforward to check that the following expression for $|\mathbf{s}\rangle_{x,k}$

    \begin{equation}\label{eq:symtft_FKx_state}
        \begin{aligned}
        |\mathbf{s}\rangle_{x,k} &= \frac{1}{N^{L_x+L_y-1}} \sum_{\substack{\omega^{\mathbf{r}}\in \widehat{\mathcal{G}}_{\text{sub}}(\omega^{\mathbf{r}})\\ \mathbf{w}_t\in \mathcal{G}_{\text{sub}}(\mathbf{w}_t)}} \omega^{\sum_i k^{-1} r_i^y(s_{t,y;i}-w_{t,y;i})+\sum_j k^{-1} r^x_j(s_{t,x;j}-w_{t,x;j})}\\
        &\quad\times | w_{t,x;j},w_{t,y;i},w_{x;j+\frac{1}{2}},w_{y;i+\frac{1}{2}}\rangle .
        \end{aligned}
    \end{equation}
with 
    \begin{equation}
        w_{x;j+\frac{1}{2}}=s_{x;j+\frac{1}{2}}+r_j^x-r_{j+1}^x\,,\quad w_{y;i+\frac{1}{2}}=s_{y;i+\frac{1}{2}}\,,
    \end{equation}
satisfies all the eigenvalue equations above, where $\mathbf r$ is additive modulo $N$, and
$\omega^{\mathbf r}$ is understood componentwise. Here $k^{-1}$ denotes the inverse of $k$ modulo $N$. The coefficient uses the primitive root $\omega^{k^{-1}}$.
The lattice FK convention used in section~\ref{sec:duality_2d} corresponds to $k=1$.

\paragraph{Joint eigenspaces on the foliated torus.}
The dressed lines and strips in
eqs.~\eqref{eq:symtft_FKx_lines} and~\eqref{eq:symtft_FKx_strips}
commute. By eqs.~\eqref{Foliated-Theory-Operators-Albetra-Discrete-1}
and~\eqref{Foliated-Theory-Operators-Albetra-Discrete-2}, the column strip
meets magnetic line factors with opposite powers $k$ and $-k$, so their
phases cancel. For the dressed row strip at $j'$ and the line at $j$,
the electric strip gives
$\omega^{k(\delta_{j',j-1}-\delta_{j',j})}$ and the magnetic strips give
the inverse phase. The line labels have the same temporal gauge quotient
as in the Dirichlet basis. The strip dressings cancel in the cyclic product,
preserving the spatial constraint.

Magnetic strips shift the temporal labels, and magnetic lines shift the
spatial labels. The dressings are magnetic and commute with these shifts,
so the shifts still act transitively on the allowed labels, as in the
Dirichlet basis. All labels therefore occur with equal multiplicity. There
are $N^{2(L_x+L_y-1)}$ such labels, equal to the dimension of the
Dirichlet basis on the discrete foliated $T^3$, eq.~\eqref{eq:symtft_Mw}.
Each joint eigenspace is one-dimensional and is spanned by the state in
eq.~\eqref{eq:symtft_FKx_state}. The same argument gives the
$\mathrm{FK}_y$ basis after exchanging $x$ and $y$.

The $\mathrm{FK}_{x,k}$ boundary amplitude is the overlap
    \begin{equation}
        Z_{\mathfrak{T}_{\text{FK}_{x,k}}}(\mathbf{s}) = \langle  \chi|\mathbf{s} \rangle_{x,k}\,.
    \end{equation}

\paragraph{Comparison with the lattice duality.} We now show that the boundary with $k=1$ reproduces the lattice parafermionization of section~\ref{sec:duality_2d}. By eq.~\eqref{Foliated-Theory-Dynamical-Boundary-State}, $\langle\chi|\mathbf w\rangle$ is the bosonic partition function $Z_{\mathrm{bos}}(b^t,b^{xy})$ in the background $b$ whose holonomies are identified with $\mathbf w$ as in eq.~\eqref{eq:symtft_w_identification}. Setting $u^x_j:=\omega^{r^x_j}$ and $u^y_i:=\omega^{r^y_i}$, we obtain
\begin{equation}\label{eq:symtft_FK_overlap}
 \langle\chi|\mathbf s\rangle_{x,1}
 =\frac{1}{N^{L_x+L_y-1}}
 \sum_{\substack{\mathbf u\in\widehat{\mathcal G}_{\mathrm{sub}}\\ \mathbf w_t\in\mathcal G_{\mathrm{sub}}}}
 \left(\prod_{i=1}^{L_x}(u^y_i)^{s_{t,y;i}-w_{t,y;i}}\right)
 \left(\prod_{j=1}^{L_y}(u^x_j)^{s_{t,x;j}-w_{t,x;j}}\right)
 Z_{\mathrm{bos}}(b^t,b^{xy}),
\end{equation}
where the spatial labels of $\mathbf w$ are fixed by
\begin{equation*}
 \omega^{s_{x;j+\frac12}}=u^x_{j+1}\,\omega^{w_{x;j+\frac12}}\,(u^x_j)^{-1},
 \qquad
 \omega^{s_{y;i+\frac12}}=\omega^{w_{y;i+\frac12}} .
\end{equation*}
With $\mathbf s$ identified with the parafermionic holonomies of $A$ as in eq.~\eqref{eq:symtft_s_identification}, these are precisely the spatial sector maps~\eqref{eq:boson-parafermion-sector-map}. The condition $\omega^{\mathbf r}\in\widehat{\mathcal G}_{\mathrm{sub}}$ is the global relation $\prod_ju^x_j=\prod_iu^y_i$. It makes the summand invariant under the uniform shift $(w_{t,x;j},w_{t,y;i})\to(w_{t,x;j}+1,w_{t,y;i}-1)$, so by eq.~\eqref{eq:redundant_fourier_measure} the normalized sum over $\mathcal G_{\mathrm{sub}}$ equals $N^{-(L_x+L_y)}$ times the unrestricted sum over $\mathbb Z_N^{L_y}\times\mathbb Z_N^{L_x}$. Equation~\eqref{eq:symtft_FK_overlap} is therefore the third line of eq.~\eqref{eq:Z_fer_gauge_expansion}. The derivation of section~\ref{sec:duality_2d} then gives
\begin{equation}\label{eq:symtft_FK_result}
 \langle\chi|\mathbf s\rangle_{x,1}
 =Z_{\mathrm{fer}}(A^t,A^{xy})
 =\frac{1}{N^{L_y}}\sum_{b\in\mathcal B_A^{\rm cov}}
 \omega^{\operatorname{Arf}_{L_x,L_y}(A-b)}\,
 Z_{\mathrm{bos}}(b^t,b^{xy}),
\end{equation}
which is eq.~\eqref{eq:boson_parafermion_duality_compact}, including its summation domain and normalization. The Arf-type kernel arises because the boundary state depends on $\mathbf r$ both through the character and through the shifted spatial labels of $\mathbf w$.

\paragraph{Para-spin data on the foliated torus.}
Equation~\eqref{eq:symtft_s_identification} identifies $\mathbf s$ with
the holonomies of the parafermionic background. These are the para-spin
data for the boundary states on this foliated torus, and they enter the
overlap~\eqref{eq:symtft_FK_result} through the quadratic Arf-type kernel.
Row by row, the magnetically dressed electric line is analogous to the
dyon $em^k$ in $(2+1)$d $\mathbb Z_N$ gauge theory, which at $N=2$ is
the fermion $em$~\cite{Yao:2020dqx,Duan:2023ZN}. The boundary-state
construction uses the joint eigenspaces at fixed para-spin data.
Bosonic condensation of terminating lines would additionally require
trivial self-statistics.

\subsubsection*{Fradkin--Kadanoff boundary along $y$ direction}
For the $\text{FK}_y$ boundary state, we use the dressed lines
    \begin{equation}
        \mathcal{L}_{\text{FK}_{y,k}} =\bigoplus_{i,j} \hat{W}^k_{\tau}(x_{i-\frac{1}{2}},y_{j+\frac{1}{2}})W_{\tau}(x_i,y_j)\hat{W}^{-k}_{\tau}(x_{i+\frac{1}{2}},y_{j+\frac{1}{2}})\,,
    \end{equation}
where each fracton $W_{\tau}(x_i,y_j)$ is sandwiched by a pair of nearby $\hat{W}^k_{\tau}(x_{i-\frac{1}{2}},y_{j+\frac{1}{2}})$ and $\hat{W}^{-k}_{\tau}(x_{i+\frac{1}{2}},y_{j+\frac{1}{2}})$ operators separated along the $x$ direction. We denote the corresponding boundary state by
    \begin{equation}
        |\mathbf{s}\rangle_{y,k} = | s_{t,x;j},s_{t,y;i},s_{x;j+\frac{1}{2}},s_{y;i+\frac{1}{2}}\rangle_{y,k}\,.
    \end{equation}
Instead of eq.~\eqref{eq:symtft_FKx_lines}, it satisfies
    \begin{equation}
        W_{t,x}(y_j)|\mathbf{s}\rangle_{y,k} = \omega^{s_{t,x;j}}|\mathbf{s}\rangle_{y,k}\,,\quad \hat{W}_{t,y}^k(x_{i-\frac{1}{2}})W_{t,y}(x_i)\hat{W}_{t,y}^{-k}(x_{i+\frac{1}{2}}) |\mathbf{s}\rangle_{y,k} = \omega^{s_{t,y;i}}|\mathbf{s}\rangle_{y,k}\,.
    \end{equation}
We complete the set of operators by adding a minimal choice of strip operators given by
    \begin{equation}
         W(y_j,y_{j+1})\,,\quad \hat{W}^{-k}(x_{i-\frac{1}{2}},x_{i+\frac{1}{2}})W(x_{i},x_{i+1})\hat{W}^{k}(x_{i+\frac{1}{2}},x_{i+\frac{3}{2}})\,,
    \end{equation}
for all $i,j$, so that $|\mathbf{s}\rangle_{y,k}$ are also eigenstates of
    \begin{equation}
    \begin{gathered}
        W(y_j,y_{j+1})|\mathbf{s}\rangle_{y,k}=\omega^{s_{x;j+\frac{1}{2}}}|\mathbf{s}\rangle_{y,k}\,,\\
        \hat{W}^{-k}(x_{i-\frac{1}{2}},x_{i+\frac{1}{2}})W(x_{i},x_{i+1})\hat{W}^{k}(x_{i+\frac{1}{2}},x_{i+\frac{3}{2}})|\mathbf{s}\rangle_{y,k}=\omega^{s_{y;i+\frac{1}{2}}}|\mathbf{s}\rangle_{y,k}\,.
    \end{gathered}
    \end{equation}

One can check that the analogous expression for $|\mathbf{s}\rangle_{y,k}$

    \begin{equation}
        \begin{aligned}
        |\mathbf{s}\rangle_{y,k} &= \frac{1}{N^{L_x+L_y-1}} \sum_{\substack{\omega^{\mathbf{r}}\in \widehat{\mathcal{G}}_{\text{sub}}(\omega^{\mathbf{r}})\\ \mathbf{w}_t\in \mathcal{G}_{\text{sub}}(\mathbf{w}_t)}} \omega^{\sum_i k^{-1} r_i^y(s_{t,y;i}-w_{t,y;i})+\sum_j k^{-1} r^x_j(s_{t,x;j}-w_{t,x;j})}\\
        &\quad\times | w_{t,x;j},w_{t,y;i},w_{x;j+\frac{1}{2}},w_{y;i+\frac{1}{2}}\rangle .
        \end{aligned}
    \end{equation}
with 
    \begin{equation}
        w_{x;j+\frac{1}{2}}=s_{x;j+\frac{1}{2}}\,,\quad w_{y;i+\frac{1}{2}}=s_{y;i+\frac{1}{2}}+r^y_i-r^y_{i+1}\,,
    \end{equation}
satisfies all the eigenvalue equations above. The $\mathrm{FK}_{y,k}$ boundary amplitude is the overlap
    \begin{equation}
        Z_{\mathfrak{T}_{\text{FK}_{y,k}}}(\mathbf{s}) = \langle \chi | \mathbf{s}\rangle_{y,k}\,.
    \end{equation}
Exchanging $x$ and $y$ in the lattice comparison gives the $\mathrm{FK}_y$
partition function at $k=1$. The para-spin data label the states in the
same way.

\acknowledgments

J.H.J. thanks the members of the Department of Physics at Xiamen University for helpful discussions. J.H.J. also thanks Yang Qi and Tian Yuan for valuable discussions and suggestions. J.C. is supported by the Fujian Provincial Natural Science Foundation of China (Grant No.~2025J01004) and the National Natural Science Foundation of China (Grant No.~12247103). Q.J. is supported by National Research Foundation of Korea (NRF) Grant No. RS-2024-00405629 and Jang Young-Sil Fellow Program at the Korea Advanced Institute of Science and Technology. The authors also acknowledge the use of AI-assisted tools for language editing and preliminary brainstorming; all scientific claims and derivations were independently checked by the authors.

\appendix

\section{Sector--gauge Fourier transform}
\label{app:fourier}

This appendix derives the Fourier-transform relations~\eqref{eq:Z_bos_relation_forward}--\eqref{eq:Z_bos_relation_inverse}. They connect the sector-resolved partition function $Z_{\mathrm{bos}}[\mathbf{u},\mathbf{t}]$ to the gauge-coupled partition function $Z_{\mathrm{bos}}(B^t,B^{xy})$.

\paragraph{Forward direction.} Projection onto an allowed symmetry sector $\mathbf{u}\in\widehat{\mathcal{G}}_{\mathrm{sub}}$ implements a discrete Fourier transform over $\mathbb{Z}_N$. Expanding the projectors in $Z_{\mathrm{bos}}[\mathbf{u},\mathbf{t}]$ identifies the powers of the symmetry generators with the time-direction holonomies $W_{t,y;i}^B$ and $W_{t,x;j}^B$. The corresponding multiplicative eigenvalue factors $(u_i^y)^{-W_{t,y;i}^B}$ and $(u_j^x)^{-W_{t,x;j}^B}$ then factor out of the trace:
\begin{equation}
  \begin{aligned}
   Z_{\mathrm{bos}}[\mathbf{u}, \mathbf{t}] &= \operatorname{Tr}_{\mathcal{H}_{\mathbf{t}}} \left[ \left( \prod_{i=1}^{L_x}P_{i}^y \right) \left( \prod_{j=1}^{L_y}P_{j}^x \right) e^{-\beta H_{\mathrm{bos}}} \right] \\
   &= \frac{1}{N^{L_{x}+L_{y}}} \sum_{W_t^B\in\mathbb{Z}_N^{L_y}\times\mathbb{Z}_N^{L_x}} \\
   &\quad \times \operatorname{Tr}_{\mathcal{H}_{\mathbf{t}}}\left[ \left(\prod_{i=1}^{L_{x}}\left((u_{i}^{y})^{-1} U_{i}^{y}\right)^{W_{t, y ; i}^{B}}\right)\left(\prod_{j=1}^{L_{y}}\left((u_{j}^{x})^{-1} U_{j}^{x}\right)^{W_{t, x ; j}^{B}}\right) e^{-\beta H_{\mathrm{bos}}} \right] \\
   &= \frac{1}{N^{L_{x}+L_{y}}} \sum_{W_t^B\in\mathbb{Z}_N^{L_y}\times\mathbb{Z}_N^{L_x}} \left(\prod_{i=1}^{L_{x}}\left(u_{i}^{y}\right)^{-W_{t, y ; i}^{B}}\right)\left(\prod_{j=1}^{L_{y}}\left(u_{j}^{x}\right)^{-W_{t, x ; j}^{B}}\right) Z_{\mathrm{bos}}\left(B^{t}, B^{xy}\right).
  \end{aligned}
\end{equation}
The displayed sum retains all $L_x+L_y$ holonomy labels. The uniform shift~\eqref{eq:W_shift} produces $N$ identical terms because both the trace and the character are invariant when eq.~\eqref{eq:G_sub_dual} holds. Dividing by $N^{L_x+L_y}$ is therefore identical to the standard normalized sum over the $N^{L_x+L_y-1}$ elements of $\mathcal{G}_{\mathrm{sub}}$, as stated in eq.~\eqref{eq:redundant_fourier_measure}.

\paragraph{Inverse direction.} Conversely, summing over all allowed symmetry sectors resolves the identity. Here ``allowed'' means that every component belongs to $\mu_N$ and that the global constraint in eq.~\eqref{eq:G_sub_dual} is satisfied. Inserting this resolution into $Z_{\mathrm{bos}}(B^t,B^{xy})$ and using the spectral decomposition $U^W=\sum_u u^W P_u$ replaces each symmetry operator by its eigenvalue in the corresponding projected sector and recovers $Z_{\mathrm{bos}}[\mathbf{u},\mathbf{t}]$:
\begin{equation}
  \begin{aligned}
   Z_{\mathrm{bos}}(B^{t}, B^{xy}) &= \operatorname{Tr}_{\mathcal{H}_{\mathbf{t}}}\left[ \left(\prod_{i=1}^{L_{x}}(U_{i}^{y})^{W_{t, y ; i}^{B}}\right)\left(\prod_{j=1}^{L_{y}}(U_{j}^{x})^{W_{t, x ; j}^{B}}\right) e^{-\beta H_{\mathrm{bos}}} \right] \\
   &= \sum_{\mathbf{u}\in\widehat{\mathcal{G}}_{\mathrm{sub}}} \operatorname{Tr}_{\mathcal{H}_{\mathbf{t}}} \left[ \left( \prod_{i=1}^{L_{x}}(u_{i}^{y})^{W_{t, y ; i}^{B}} \left[ \frac{1}{N} \sum_{k_{i}=0}^{N-1} ((u_{i}^{y})^{-1} U_{i}^{y})^{k_{i}} \right] \right) \right. \\
   &\quad \times \left. \left( \prod_{j=1}^{L_{y}}(u_{j}^{x})^{W_{t, x ; j}^{B}} \left[ \frac{1}{N} \sum_{m_{j}=0}^{N-1} ((u_{j}^{x})^{-1} U_{j}^{x})^{m_{j}} \right] \right) e^{-\beta H_{\mathrm{bos}}} \right] \\
   &=\sum_{\mathbf{u}\in\widehat{\mathcal{G}}_{\mathrm{sub}}} \operatorname{Tr}_{\mathcal{H}_{\mathbf{t}}}\left[ \left(\prod_{i=1}^{L_{x}}(u_{i}^{y})^{W_{t, y ; i}^{B}} P_i^y \right) \left(\prod_{j=1}^{L_{y}}(u_{j}^{x})^{W_{t, x ; j}^{B}} P^x_j \right) e^{-\beta H_{\mathrm{bos}}} \right] \\
   &= \sum_{\mathbf{u}\in\widehat{\mathcal{G}}_{\mathrm{sub}}}\left(\prod_{i=1}^{L_{x}}(u_{i}^{y})^{W_{t, y ; i}^{B}}\right)\left(\prod_{j=1}^{L_{y}}(u_{j}^{x})^{W_{t, x ; j}^{B}}\right) Z_{\mathrm{bos}}[\mathbf{u}, \mathbf{t}].
  \end{aligned}
\end{equation}
The same Fourier transform applies to the parafermionic partition functions and gives eqs.~\eqref{eq:Z_fer_relation_forward}--\eqref{eq:Z_fer_relation_inverse} under $u\to u_f$ and $B\to A$.

\section{KW self-fusion with twisted boundary conditions}
\label{app:twisted_kw_square}

Write $a_j=t^x_j$, $b_i=t^y_i$, $c=t^{xy}$, with primes for
the intermediate twists. Let $F_{\mathbf t}(s)$ and $B_{\mathbf t}(s)$
be the forward and backward mixed differences
$\Delta_x^+\Delta_y^+\tilde s$ and $\Delta_x^-\Delta_y^-\tilde s$,
respectively. We use $\Delta_x^+\tilde s_{ij}=\tilde s_{i+1,j}-\tilde s_{ij}$
and $\Delta_x^-\tilde s_{ij}=\tilde s_{ij}-\tilde s_{i-1,j}$, and likewise
in $y$. All inner products below sum over the fundamental cell, and phases
are taken modulo $N$.

For the exponent $E_{\mathbf t,\mathbf t'}(s,p)$ of the kernel
in eq.~\eqref{eq:3.42_Zn}, shift the output indices into the fundamental
cell using the primed boundary conditions. The terms from the shift
combine with $C_{\mathrm{bdy}}$ to give
\begin{equation*}
\begin{aligned}
 E_{\mathbf t,\mathbf t'}(s,p)
 &= \langle F_{\mathbf t}(s),p\rangle
    -\sum_j a'_j\Delta_y^+\tilde s_{L_x+1,j}-\sum_i b'_i\Delta_x^+\tilde s_{i,L_y+1}
    +c'\tilde s_{L_x+1,L_y+1}\\
 &= \langle F_{\mathbf t}(s),p\rangle
    +\langle B_{\mathbf t'}(0),s\rangle
    +k(\mathbf t,\mathbf t').
\end{aligned}
\end{equation*}
The last line uses summation by parts on the periodic part of $s$.
The constant is the exponent at $s=p=0$ in the fundamental cell:
\begin{equation*}
\begin{aligned}
 k(\mathbf t,\mathbf t')
 &= \sum_j a_j(a'_j-a'_{j-1})+\sum_i b_i(b'_i-b'_{i-1})-c(a'_{L_y}+b'_{L_x}-c')
    -a'_{L_y}b_1-b'_{L_x}a_1.
\end{aligned}
\end{equation*}
Indices outside the fundamental cell are extended with the cocycle of the corresponding twist, $a_{j+L_y}=a_j+c$ and $b_{i+L_x}=b_i+c$ (and likewise with primes); in particular, the index $0$ in these differences uses the primed cocycle, and $a_{L_y+1}$, $b_{L_x+1}$ below denote $a_1+c$, $b_1+c$.

In the product of kernels, the coefficient of the intermediate
spin $p_{ij}$ is the $(i,j)$ component of
$F_{\mathbf t}(s)+B_{\mathbf t''}(r)$, where $r$ is the final
configuration. Character orthogonality gives the condition that this
coefficient vanish, and the $N^{L_xL_y}$ factor cancels the two kernel
normalizations. For the representative in
eq.~\eqref{eq:same_lattice_KW_square_twisted},
$B_{\mathbf t''}(-T_{\mathbf t}s)=-F_{\mathbf t}(s)$.
The difference of two solutions is periodic with zero mixed difference.
Thus the final configuration is $r=-T_{\mathbf t}(s+m)$
with $m_{ij}=m_i^y+m_j^x$.

Using $F_{\mathbf t'}(0)_{i-1,j-1}=B_{\mathbf t'}(0)_{ij}$,
the exponent on this support is
\begin{equation*}
\begin{aligned}
 -\langle B_{\mathbf t'}(0),m\rangle
   +k(\mathbf t,\mathbf t')+k(\mathbf t',\mathbf t'')-\langle F_{\mathbf t'}(0),T_{\mathbf t}0\rangle.
\end{aligned}
\end{equation*}
The row and column sums of $B_{\mathbf t'}(0)$ are the primed twist
differences. The first term therefore gives the grid weight, with each
distinct shift counted once. To evaluate the last term, the translated
zero configuration has seam values
\begin{equation*}
 (T_{\mathbf t}0)_{ij}
 =\delta_{i,L_x}a_{j+1}+\delta_{j,L_y}b_{i+1}
  -c\,\delta_{i,L_x}\delta_{j,L_y}.
\end{equation*}
Inserting these values and the target representative gives
\begin{equation*}
\begin{aligned}
 k(\mathbf t',\mathbf t'')-
 \langle F_{\mathbf t'}(0),T_{\mathbf t}0\rangle
 &=a'_{L_y}b_1+b'_{L_x}a_1.
\end{aligned}
\end{equation*}
This cancels the last two terms in $k(\mathbf t,\mathbf t')$.
The two remaining sums in $k$ give the character of the source twists
on the grid support. The corner term $-c(a'_{L_y}+b'_{L_x}-c')$
gives the overall phase in eq.~\eqref{eq:same_lattice_KW_square_twisted}.

\bibliographystyle{JHEP}
\newpage
\bibliography{biblio}

\end{document}